\documentclass{article} % For LaTeX2e
\usepackage{iclr2026_conference,times}

\usepackage{amsmath,amsfonts,bm}

\def\eqref#1{equation~\ref{#1}}
\def\1{\bm{1}}

\def\vl{{\bm{l}}}

\def\vx{{\bm{x}}}
\def\vy{{\bm{y}}}

\DeclareMathAlphabet{\mathsfit}{\encodingdefault}{\sfdefault}{m}{sl}
\SetMathAlphabet{\mathsfit}{bold}{\encodingdefault}{\sfdefault}{bx}{n}

\usepackage{hyperref}
\usepackage{url}
\usepackage{graphicx}
\usepackage{tikz}
\usepackage{booktabs}
\usepackage{multirow}
\usepackage{amsmath,amssymb}

\newcommand{\rev}[1]{#1}
\newcommand{\idgt}{\mathcal{L}_{\mathrm{id}}}
\newcommand{\Lidrec}{\mathcal{L}_{\mathrm{rec}}}
\newcommand{\Lidcon}{\mathcal{L}_{\mathrm{con}}}
\newcommand{\Ftr}{F_{\mathrm{train}}}
\newcommand{\vxh}{\hat{\vx}}          % reconstruction (non-scalar): bold
\newcommand{\vlT}{{\vl_{T}}}          % transmitted latent
\newcommand{\scellw}{0.083\textwidth}   % teaser cell width (11 method columns)
\newcommand{\scell}[3]{\shortstack{\includegraphics[width=\scellw]{figs/samples/#1_#2.png}\\[-1.5pt]\makebox[\scellw][c]{\fontsize{4}{4.4}\selectfont #3\strut}}}
\newcommand{\shd}[1]{\makebox[\scellw][c]{\fontsize{4.6}{5}\selectfont #1}}
\title{Preserving Identity: A Near-Free Lunch in Ultra-Low-Rate Face Compression}

\author{Jooyoung Lee$^{1}$ \quad Yeongwoong Kim$^{2}$ \quad Seong-Jun Bae$^{1}$ \quad Jungwon Kang$^{1}$ \\
$^{1}$Electronics and Telecommunications Research Institute, Republic of Korea \\
$^{2}$Kyung Hee University, Republic of Korea \\
$^{1}$\texttt{\{leejy1003, sjbae, jungwon\}@etri.re.kr} \quad $^{2}$\texttt{duddnd7575@khu.ac.kr}}

\iclrfinalcopy

\begin{document}

\maketitle
% arXiv version: the paper is accepted but not yet published, and \lhead is set inside
% \@maketitle, so override it here rather than in iclr2026_conference.sty (which the
% camera-ready still needs to read "Published").
\lhead{Accepted as a conference paper at ICLR 2027}

\vspace{-0.3cm}
\begin{abstract}
% Problem -> Method -> Result -> Mechanism -> Generality (with 1--2 headline numbers).
\vspace{-0.2cm}
Generative codecs enable image compression at ultra-low
bitrates, but on faces they exhibit \emph{identity drift}: the reconstruction is
perceptually plausible yet depicts a \emph{different person}, a failure that
standard fidelity/perceptual metrics do not capture. We build a face codec \rev{on a generative compression architecture whose decoder is a one-step diffusion model}.
To this, we add an \rev{\emph{identity loss} supervised by a frozen recognition network} at training time. On a
\emph{rate--distortion} basis -- with actual
entropy-coded bitstreams -- the loss yields a large identity gain (measured by
\emph{held-out} recognition networks) at an almost negligible cost on every other
axis: a \emph{near-free lunch}. On FFHQ, the same codec without the identity loss needs
$50.9\%$ more bitrate to match our identity, while the BD-rate on
all distortion, perceptual, and distributional metrics stays within $\pm5\%$;
recent generative codecs need $116$--\rev{$260$}$\%$ more bitrate for our identity. Controlled experiments show the gain is \emph{identity-specific structural
alignment} (drift suppression) rather than generic feature regularization
or high-frequency hallucination. The identity gain transfers across codecs and datasets, and the codec
extends to a single resolution-agnostic model that keeps its identity lead on in-the-wild unaligned
faces, and to face-video compression --- a near-free route to identity-faithful face compression.
Our code will be released at \url{https://github.com/JooyoungLeeETRI/IdentiCodec}.
\vspace{-0.2cm}
\end{abstract}

% =========================================================================
\section{Introduction}
\label{sec:intro}

\begin{figure}[t]
\centering
% ---- qualitative: 2 samples x 6 methods (native 512^2 reconstructions) ----
\setlength{\tabcolsep}{0.4pt}\renewcommand{\arraystretch}{1}%
\begin{tabular}{@{}c ccccccccccc@{}}
 & \shd{Original} & \shd{AEIC-ME} & \shd{OneDC} & \shd{MS-ILLM} & \shd{VTM} & \shd{DiffC} & \shd{GLC} & \shd{RDVQ} & \shd{DiT-IC} & \shd{Ours ($\lambda_{\mathrm{id}}{=}0$)} & \shd{\textbf{Ours}} \\
\raisebox{20pt}{\rotatebox[origin=c]{90}{\scriptsize (a)}} &
\scell{u1}{gt}{\vphantom{.0 / .0}} &
\scell{u1}{aeic}{.0056 / .44} & \scell{u1}{onedc}{.0034 / .27} &
\scell{u1}{msillm}{.0039 / .31} & \scell{u1}{vtm}{.0043 / .12} &
\scell{u1}{diffc}{.0034 / .42} &
\scell{u1}{glc}{.0242 \textbf{(7.1x)} / .84} &
\scell{u1}{rdvq}{.0113 \textbf{(3.3x)} / .65} &
\scell{u1}{ditic}{.0101 \textbf{(3.0x)} / .56} &
\scell{u1}{vanilla}{.0034 / .34} &
\scell{u1}{ours}{\textbf{.0034 / .74}} \\[1pt]
\raisebox{20pt}{\rotatebox[origin=c]{90}{\scriptsize (b)}} &
\scell{u2}{gt}{\vphantom{.0 / .0}} &
\scell{u2}{aeic}{.0056 / .32} & \scell{u2}{onedc}{.0034 / .03} &
\scell{u2}{msillm}{.0044 / .21} & \scell{u2}{vtm}{.0056 / .13} &
\scell{u2}{diffc}{.0046 / .19} &
\scell{u2}{glc}{.0242 \textbf{(5.4x)} / .77} &
\scell{u2}{rdvq}{.0113 \textbf{(2.5x)} / .54} &
\scell{u2}{ditic}{.0099 \textbf{(2.2x)} / .50} &
\scell{u2}{vanilla}{.0041 / .35} &
\scell{u2}{ours}{\textbf{.0045 / .56}} \\
\end{tabular}
% \vspace{-1pt}
% ---- BD-rate radars: (left) vs competitors 250%; (right) id-loss ablation 100% ----
\begin{minipage}[t]{0.46\textwidth}\centering
\includegraphics[width=\linewidth, trim=20 100 10 130, clip]{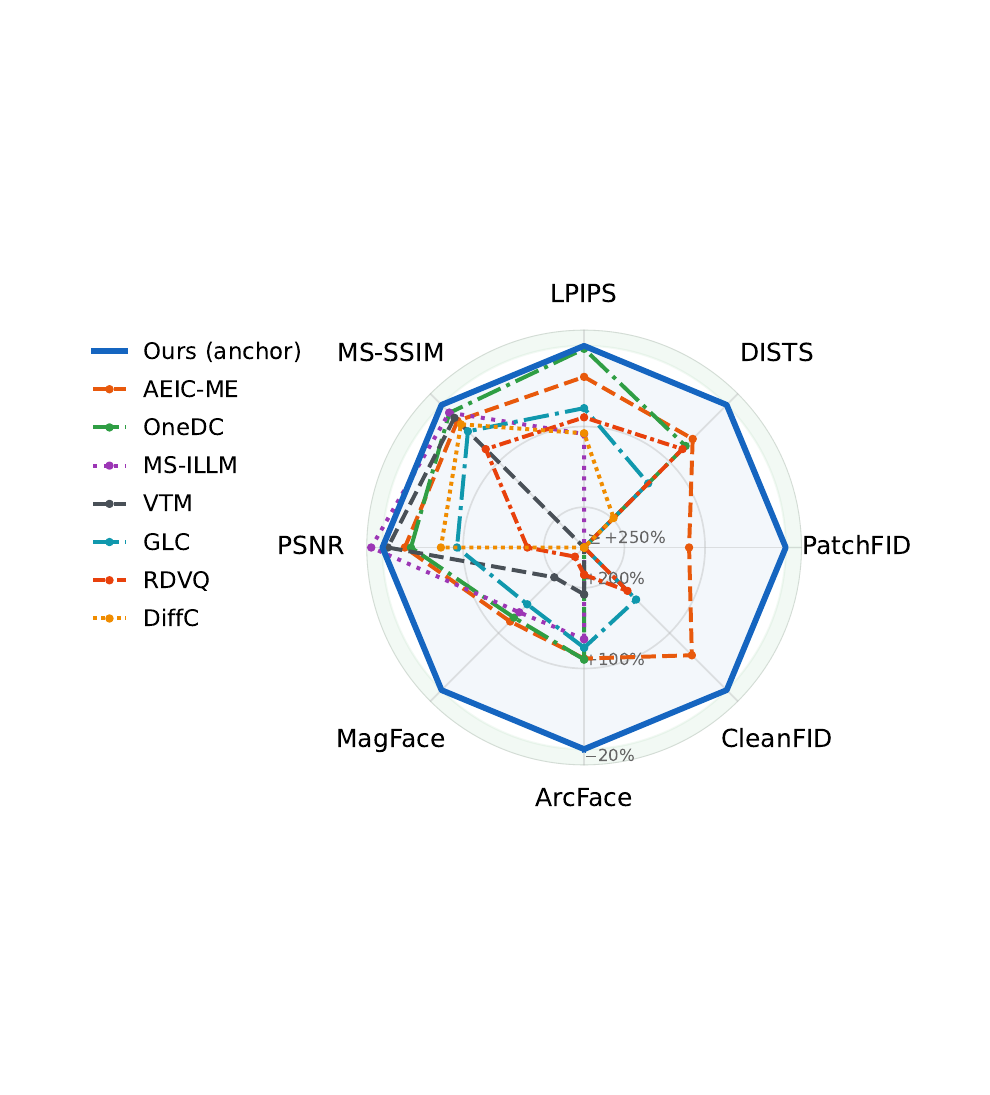}\\[-2pt]
{\vspace{-0.5cm}\footnotesize \hspace*{4em}(c) BD-rate vs.\ competitors}
\end{minipage}
\vspace{-0.2cm}
\begin{minipage}[t]{0.46\textwidth}\centering
\includegraphics[width=\linewidth, trim=10 100 20 130, clip]{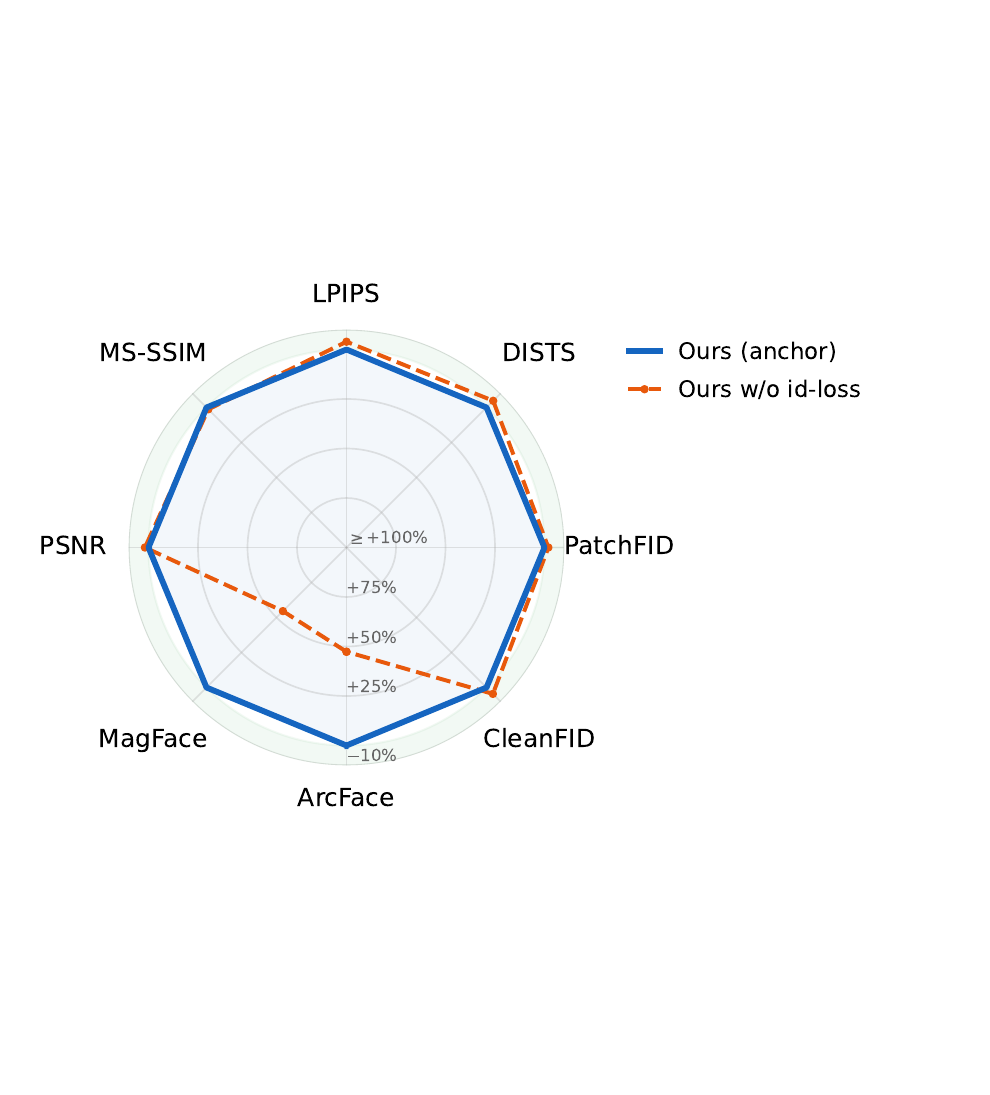}\\[-2pt]
{\vspace{-0.5cm}\footnotesize (d) effect of the identity loss\hspace*{5.5em}}
\end{minipage}
\vspace{-0.2cm}
\caption{\textbf{Identity drift at extreme-low bitrate, and a rate--distortion near-free lunch.}
\emph{(a,b)} Two subjects at comparable extreme-low bitrates (\emph{bpp/MagFace}):
competitors degrade (VTM, MS-ILLM, DiffC) or reconstruct
the \emph{wrong identity} (OneDC, AEIC-ME); ours
without the loss ($\lambda_{\mathrm{id}}{=}0$) drifts the same way, and the loss corrects it.
GLC, RDVQ, and DiT-IC cannot reach this bitrate, so they are shown at their lowest rate with its
exact multiple of ours marked (e.g.\ GLC needs $5$--$7\times$).
% OneDC's rate
% ladder is sparse below $0.01$\,bpp: its next operating point ($0.0106$\,bpp,
% $2.3\times$ ours) still attains a \emph{lower} test-set held-out identity than ours at
% $0.0045$\,bpp ($0.550$ vs.\ $0.586$ ArcFace), so its lower bitrate here does not
% explain the drift.
\emph{(c)} BD-rate radar, our model as the anchor: a competitor \emph{inside} the ring
needs more bitrate to match our quality (Table~\ref{tab:bdrate}). \emph{(d)} The same for our codec \emph{without} the identity loss
(zoomed to $\!+100\%$).
% : the loss costs only a few percent on the distortion/perceptual axes -- the dashed curve's slight excursions outside the ring -- yet lifts the frontier almost entirely through identity. 
}
\vspace{-0.3cm}
\label{fig:teaser}
\end{figure}

Neural image codecs with generative decoders now operate at \emph{extreme-low}
bitrates -- well below $0.01$ bits per pixel -- by letting a strong generative prior
synthesize plausible detail that a handful of transmitted bits can only loosely
constrain \citep{mentzer2020hific,muckley2023msillm,careil2024perco}. On faces,
however, this synthesis has a failure mode that ordinary compression metrics do not
surface: the decoder confidently reconstructs a \emph{different person}. The output
is sharp, realistic, and in-distribution, yet its \emph{identity} has drifted from
the source. We call this \textbf{identity drift}, and at the bitrates where
generative face codecs are most attractive it is severe -- at $\sim\!0.004$\,bpp a
reconstruction can look excellent while a face-recognition network no longer matches
it to the original (Fig.~\ref{fig:teaser}).
This goes unnoticed because the metrics used to certify low-rate reconstructions are
\emph{identity-blind}. Distortion (PSNR) rewards pixel-closeness to the reference, while perceptual (LPIPS
\citep{zhang2018lpips}, DISTS \citep{ding2022dists}) and distributional (FID
\citep{heusel2017fid}) scores reward a realistic, well-aligned face -- yet none of them
constrains \emph{who} it depicts; a plausible but wrong face is, by these measures, a good
reconstruction. Yet for the applications that motivate ultra-low-rate face
coding -- video calls, avatars, archival -- identity is exactly the content that must
survive: a distinct quality axis that must be optimized and measured explicitly.

We do so with a simple change to training -- a face \textbf{identity loss} that
penalizes the cosine distance between the reconstruction and the source in the
embedding space of a frozen face-recognition network -- and call the resulting codec
\textbf{IdentiCodec}. 
% It is a training-time objective only: no identity code is transmitted, so it adds nothing at inference.
Identity losses are established in face restoration and generation~\citep{wang2021gfpgan,zhou2022codeformer},
and have been added to face codecs before~\citep{chen2019semfid,xiao2022ipr,wang2025switchable}.
\rev{We claim no novelty for either component in isolation --- the identity loss and the one-step
diffusion decoder are both adopted from prior work; what is new is the rate--distortion finding,
its cause, and its generality.}
What is new in our study, to our knowledge, is threefold.
\begin{itemize}
\setlength{\itemsep}{2pt}\setlength{\parskip}{0pt}\setlength{\topsep}{3pt}
\item \textbf{Contribution~1.} We are the first
to show that \emph{at ultra-low bitrates} an identity loss becomes a
\emph{near-free lunch} -- large identity gains at negligible cost to rate, distortion, and perceptual
quality -- whereas prior work at higher rates reports it as a
trade-off~\citep{chen2019semfid,xiao2022ipr}.
\item \textbf{Contribution~2.} We are the first to analyze \emph{why} \rev{the trade-off is so weak in this
regime}, with controlled experiments (wrong-identity/random-network\rev{/non-identity feature loss}, spatial, and spectral) that
attribute the gain to identity-specific structural alignment.
\item \rev{\textbf{Contribution~3.} The resulting
codec sets a new operating point for face compression at extreme-low rate. At matched identity the
closest published competitor --- even after we finetune it on our own FFHQ training data --- needs
$+72.6\%$ more bitrate, and the remaining ones need more than twice ($+116\%$ to $+260\%$), while
our reconstructions simultaneously lead on the perceptual and distributional axes
(Table~\ref{tab:bdrate}).}
\end{itemize}

\rev{\textbf{Scope of Contribution~1.} We measure this in the rate range and on the systems we
study, so the contrast with higher-rate reports differs in system as well as in rate; within our
range the cost shows no tendency to grow (Sec.~\ref{sec:exp-main},
Table~\ref{tab:isobpp-global}), and we do not claim to have located a transition
(Sec.~\ref{sec:limits}).}

As Fig.~\ref{fig:teaser} shows, at a comparable extreme-low bitrate our model
preserves identity (measured with recognition networks \emph{held out} from
training) where every competing codec drifts or degrades. The
trade-off one would expect -- spend substantial rate or fidelity to gain
identity -- essentially never materializes: measured by all-metric BD-rate on actual
bitstreams, identity is restored almost for free, at negligible cost on every other
axis (quantified in Sec.~\ref{sec:exp-main}). \textit{Why does preserving identity come so cheap?} A controlled analysis
attributes the gain to \emph{identity-specific structural alignment}: at
extreme-low rate the bitstream underdetermines facial geometry, and because identity \emph{is}
that geometry, pulling it back to the correct person corrects pixel- and structure-level
errors as a by-product. Finally, both the objective and the codec generalize: the identity loss
transplants onto other codecs, and our codec extends to a multi-resolution model and to a generative face-video compression pipeline.

% =========================================================================
\section{Related Work}
\label{sec:related}

\textbf{Neural and generative image compression.}
Learned image compression optimizes a rate--distortion objective end to
end \citep{balle2017endtoend,balle2018variational,minnen2018joint,lee2019context}, and at extreme-low rate
pairs it with generative (GAN or diffusion) decoders that restore realism: adversarial
codecs \citep{mentzer2020hific,muckley2023msillm}, diffusion codecs \citep{yang2023lossy,careil2024perco},
one-step or latent variants \citep{xue2025onedc,jia2024generative,jiang2026rdvq}, and single-step diffusion
decoders specialized for compression \citep{chen2025sodec,jia2025cod,li2024diffeic,vonderfecht2025diffc};
our base codec builds on a latent-diffusion backbone \citep{rombach2022ldm}. Exploiting the
rate--distortion--perception trade-off~\citep{blau2018perception,blau2019rethinking}, these look realistic at
low rate but do not target face \emph{identity}: at extreme-low rate they can render a convincing
\emph{different person} -- the distinct axis we address.

\textbf{Face-specific image and video compression.}
For \emph{images}, face codecs bring in deep and generative priors -- GAN-inversion onto a face
manifold \citep{yang2023nimc}, StyleGAN~\citep{karras2019stylegan} priors \citep{mao2024scalable},
token codebooks \citep{wang2025switchable}, and Stable-Diffusion priors \citep{zhou2025fasdiff}.
Closest to us, some already add a face-recognition-embedding loss \citep{chen2019semfid,xiao2022ipr},
but with a different aim and finding: they optimize downstream \emph{recognition accuracy} at higher
rates, where the identity term is a genuine cost (\emph{lower} PSNR, \emph{higher} rate), whereas we find
it near-free at ultra-low rate and analyze its cause; \citet{yang2023nimc,mao2024scalable} instead target
\emph{scalable} human--machine coding. None releases code or weights at our operating point, so -- as
\citet{zhou2025fasdiff} does -- we benchmark against the reproducible generative codecs of
Sec.~\ref{sec:exp-setup}; our identity objective is orthogonal and transfers onto any of them.
For \emph{video}, generative face video coding (GFVC) transmits one intra key frame plus compact
motion/keypoint parameters and animates it at the
decoder \citep{siarohin2019fomm,wang2021facevid2vid,chen2022cfte,konuko2021dac,chen2023gfvcreview,chen2024gfvcsei}.
The key frame -- the only image-compressed component -- upper-bounds clip identity yet is usually coded by
a conventional intra coder such as VVC \citep{bross2021overview}; we replace only that key-frame codec with
our identity-aware one (Sec.~\ref{sec:ext-gfvc}), leaving the animation backbone untouched.

\textbf{Face recognition and identity-preserving generation.}
Angular-margin losses \citep{deng2019arcface,huang2020curricularface,meng2021magface}
learn discriminative face embeddings whose cosine similarity is the standard identity measure, and
identity-embedding losses built on them are routine in blind face restoration and
synthesis \citep{wang2021gfpgan,zhou2022codeformer}, where they steer a generator that sees the full
(degraded) input. Compression differs: quality is bought with \emph{transmitted bits}, so the added
objective competes with the rate term and reshapes rate allocation -- whether identity can improve while
\emph{barely} paying rate or fidelity (our near-free-lunch question) has no restoration equivalent; our
contribution is that question's rate--distortion answer and mechanism, not the loss itself.

\begin{figure}[t]
\centering
\includegraphics[width=0.65\linewidth, trim=0 0 0 30, clip]{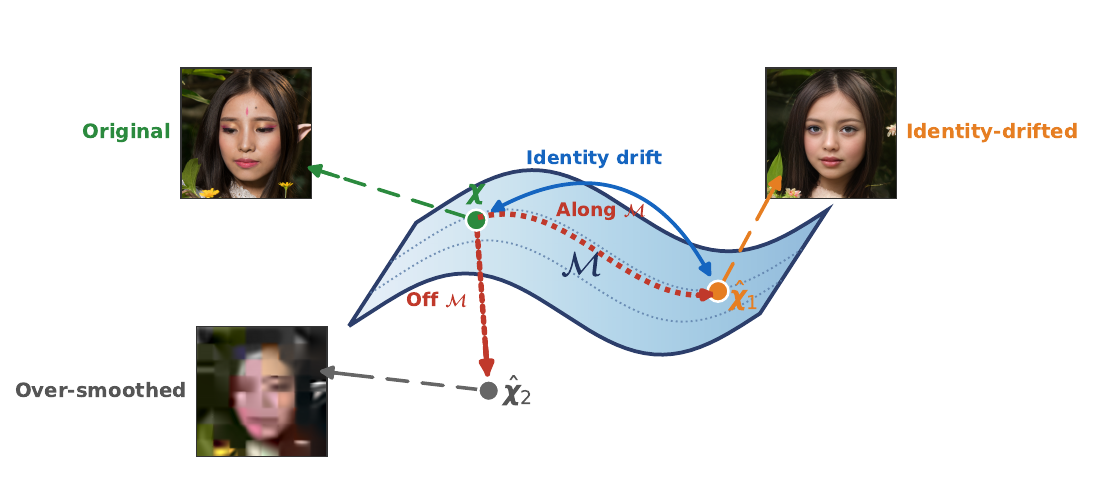}
\vspace{-0.3cm}
\caption{\textbf{Two failure modes on the face manifold
$\mathcal{M}$.} \textbf{Identity drift} moves \emph{along} $\mathcal{M}$ to a sharp
but wrong-identity $\hat{\vx}_1$ (OneDC, held-out MagFace $0.13$);
\textbf{over-smoothing} leaves $\mathcal{M}$ toward a blurry $\hat{\vx}_2$
(VTM, MagFace $0.08$). The drift (blue; Eq.~\ref{eq:drift}) is our identity loss directly minimizes.}
\vspace{-0.3cm}
\label{fig:drift}
\end{figure}

% =========================================================================
\section{Method}
\label{sec:method}

Our IdentiCodec is a face codec obtained by
adding a single identity term to the training objective of a strong extreme-low-rate
image codec. We first formalize the problem we target and the identity loss that suppresses it,
then argue it needs no side channel, and finally describe the base codec.

\label{sec:method-prelim}
\noindent\textbf{Identity drift and the training objective.}\enspace
% An extreme-low-bitrate face codec maps an input face $\vx$ to a bitstream of a few
% thousandths of a bit per pixel and back to a reconstruction $\vxh$. At these rates
In extreme-low-bitrate codecs,
the compressed bitstream underdetermines the image, and the generative decoder must
\emph{synthesize} much of the missing detail. On faces, this produces a failure that
distortion and perceptual metrics do not penalize, which we call \textbf{identity
drift}: the decoder yields a sharp, realistic, in-distribution face whose
\emph{identity} differs from the source. We quantify it with a face-recognition
network $F_{\mathrm{eval}}$,
\begin{equation}
\mathrm{drift}(\vx,\vxh) = 1 - \cos\!\big(F_{\mathrm{eval}}(\vxh),\, F_{\mathrm{eval}}(\vx)\big),
\label{eq:drift}
\end{equation}
the cosine distance between the reconstructed and original identities (larger is
worse), where $\vx$, $\vxh$, $F_{\mathrm{eval}}$ are an input face, its reconstruction, and a recognition network held out from training
(Sec.~\ref{sec:exp-setup}), respectively. Drift differs from \emph{over-smoothing} -- the
classical distortion of low-rate coding -- and the two are geometric \emph{complements} on the face manifold.
% :
% minimizing distortion under a tight rate budget drives the reconstruction toward the
% conditional mean -- a blurry, \emph{ambiguous} face (nobody in particular) that leaves
% the natural-face manifold $\mathcal{M}$ and is therefore penalized by perceptual and
% distributional metrics. 
Drift is precisely the failure a generative decoder introduces
in \emph{escaping} over-smoothing: it resamples a sharp, on-manifold face that these
same metrics reward even when it depicts the \emph{wrong person}
(Fig.~\ref{fig:drift}). The two are thus orthogonal ways to lose identity --
off-manifold blur versus on-manifold identity error.

To suppress this drift, we turn it into an explicit training target: we minimize the drift of
Eq.~\ref{eq:drift}, now on the frozen \emph{training} network $\Ftr$
(CurricularFace~\citep{huang2020curricularface} IR-101). This training-network drift is our identity
loss $\idgt = \mathrm{drift}(\vx,\vxh)$, added to the base codec's rate--distortion objective
$\mathcal{L}_{\mathrm{base}}$ (\textbf{Base codec architecture} below; full form in Appendix~\ref{app:grid})
with weight $\lambda_{\mathrm{id}}$: $\mathcal{L} = \mathcal{L}_{\mathrm{base}} + \lambda_{\mathrm{id}}\,\idgt$.
As a training loss, it adds no parameters and leaves inference
unchanged.

% Second, the loss acts on the reconstruction
% $\vxh$, so it constrains \emph{what the decoder synthesizes} -- exactly the degrees
% of freedom left undetermined at extreme-low rate -- rather than explicitly adding information to
% the bitstream. 

\label{sec:method-noside}
\noindent\textbf{A loss, not a side channel.}\enspace
One might go further and, \emph{on top of} the loss, also \emph{transmit} the identity: compress
$\Ftr(\vx)$, send it as side information, and inject it into the decoder. We find this addition a
poor trade. Even with a strong learned injector (a cross-attention identity adapter on every U-Net
block), transmitting the identity barely moves quality beyond the loss alone: the BD-rate gain of
this side-channel model over the loss-only model is under $1\%$ on each of ArcFace, PSNR,
and LPIPS (Appendix~\ref{app:sideinfo}).
For that marginal gain, the
channel adds an identity compressor/decompressor, a cross-attention
block at every U-Net layer, and a face-recognition network on the encoder side
--- together $+7.9\%$ latency and $+7.6\%$ FLOPs over the base codec. The benefit is therefore
better obtained from the training \emph{objective} than from transmitted bits (full analysis in
Appendix~\ref{app:sideinfo}).

\label{sec:method-base}
\noindent\textbf{Base codec architecture.}\enspace
Our codec builds on the AEIC~\citep{zhang2025ultra} framework, itself a one-step codec,
\rev{and keeps its architecture unchanged, down to the $153.95$M trainable parameters. What
differs is the diffusion backbone \emph{weights}: we load
Stable-Diffusion-2.1-base~\citep{rombach2022ldm} rather than the distilled SD-Turbo, because
OSDFace~\citep{wang2025osdface} showed this backbone supports one-step face generation. We
specialise it for compression by training a LoRA~\citep{hu2022lora} on the UNet and its
input/output convolutions with the backbone frozen, while the encoder and entropy model train end
to end (Appendix~\ref{app:arch}). We claim no architectural novelty here; what this configuration
contributes is empirical --- even without the identity loss ($\lambda_{\mathrm{id}}{=}0$) it already
leads all published competitors (Sec.~\ref{sec:exp-main}).} This identity-free configuration is our ablation anchor, written
\textbf{Ours ($\lambda_{\mathrm{id}}{=}0$)} throughout.

% (Implementation and training details -- the lambda_rate x lambda_id grid and the
%  30k-step finetuning recipe -- are given in the experimental setup, Sec.~\ref{sec:exp-setup}.)

% \subsection{Resolution-agnostic operation (conditional)}
% ResolutionFiLM (zero-init) + multi-resolution training; see Sec.~6.2 if included.

% =========================================================================
\section{Experiments}
\label{sec:exp}

\subsection{Setup}
\label{sec:exp-setup}

\textbf{Datasets.} We train and test on FFHQ \citep{karras2019stylegan} at $512^2$
($66{,}500$ training / $3{,}500$ held-out test images) and evaluate cross-dataset on a
fixed $2{,}824$-image CelebA-HQ \citep{karras2018progressive} test set at $512^2$ that
the model never sees during training (split details in Appendix~\ref{app:grid}).
\textbf{Metrics.} We report four families: distortion (PSNR, MS-SSIM
\citep{wang2003msssim}), perceptual (LPIPS \citep{zhang2018lpips}, DISTS
\citep{ding2022dists}), distributional -- \emph{CleanFID} \citep{parmar2022cleanfid} on
full images (set-level realism, resizing-artifact-free) and \emph{PatchFID} over
$256^2$ half-overlapping patches \citep{mentzer2020hific} (more sensitive to local
texture) -- and, as the axis of interest, \emph{identity}: the cosine similarity between
reconstruction and source in a recognition network's embedding space. To rule out
circularity, the identity loss uses only CurricularFace~\citep{huang2020curricularface} ($\Ftr$) while \rev{the reported identity numbers use} the \emph{held-out} networks ArcFace \citep{deng2019arcface} and
MagFace \citep{meng2021magface} \rev{--- their mean for the FFHQ and CelebA-HQ results, ArcFace alone
for the in-the-wild appendices ---} the two most standard held-out recognizers in face-identity
evaluation (their mean, unless noted). Full curves are summarized
by BD-rate \citep{bjontegaard2001calculation}: the average extra bitrate a method needs
to match a reference at equal quality (negative is better); unless noted, the reference
is our model.
\textbf{Competitors.} MS-ILLM \citep{muckley2023msillm}, RDVQ \citep{jiang2026rdvq},
OneDC \citep{xue2025onedc}, GLC \citep{jia2024generative}, DiT-IC \citep{shi2026ditic}, VTM
\citep{bross2021overview} (all-intra), the released AEIC-ME \citep{zhang2025ultra}, and
our own codec at $\lambda_{\mathrm{id}}{=}0$ (Sec.~\ref{sec:method-base}), at matched extreme-low rates.
We could \emph{not} include any \emph{face-specific} codec: to our knowledge none releases inference
code or trained weights runnable at our extreme-low-rate operating point (Sec.~\ref{sec:related}), so
--- as in prior face-codec evaluations --- the comparison is necessarily limited to these
reproducible general and generative codecs. As the closest available stand-in for a
purpose-built face codec, we \emph{finetune every learned competitor that we can}
on the same FFHQ face data --- which also removes any training-domain confound ---
and report it alongside the released model (MS-ILLM and RDVQ);
GLC, OneDC, and VTM cannot be retrained -- no training code, missing auxiliary
networks, and no trainable parameters, respectively. Exact models, bitrate accounting,
and reproduction commands are in Appendix~\ref{app:competitors}.
\textbf{Training configuration.} We first pretrain an \emph{identity-agnostic} base codec that all operating points share; each is then finetuned from the shared model for $30$k steps over the grid
$\lambda_{\mathrm{rate}}\in\{2,4,8,16,32\}$ --- the rate--distortion weight that sets the operating
point, with larger $\lambda_{\mathrm{rate}}$ spending fewer bits (roughly $0.035$ down to
$0.0045$\,bpp) --- $\times$ $\lambda_{\mathrm{id}}\in\{0,0.05,0.1,0.2\}$, where
$\lambda_{\mathrm{id}}{=}0$ is the anchor, and identity enters only through this finetuning loss.
% $\Ftr(\vx)$ is precomputed and cached, so each step adds one embedding pass. 
More details on implementation/training are provided in Appendix~\ref{app:grid}.

\subsection{Results}
\label{sec:exp-main}

\begin{figure}[t]
\centering
\includegraphics[width=0.8\textwidth]{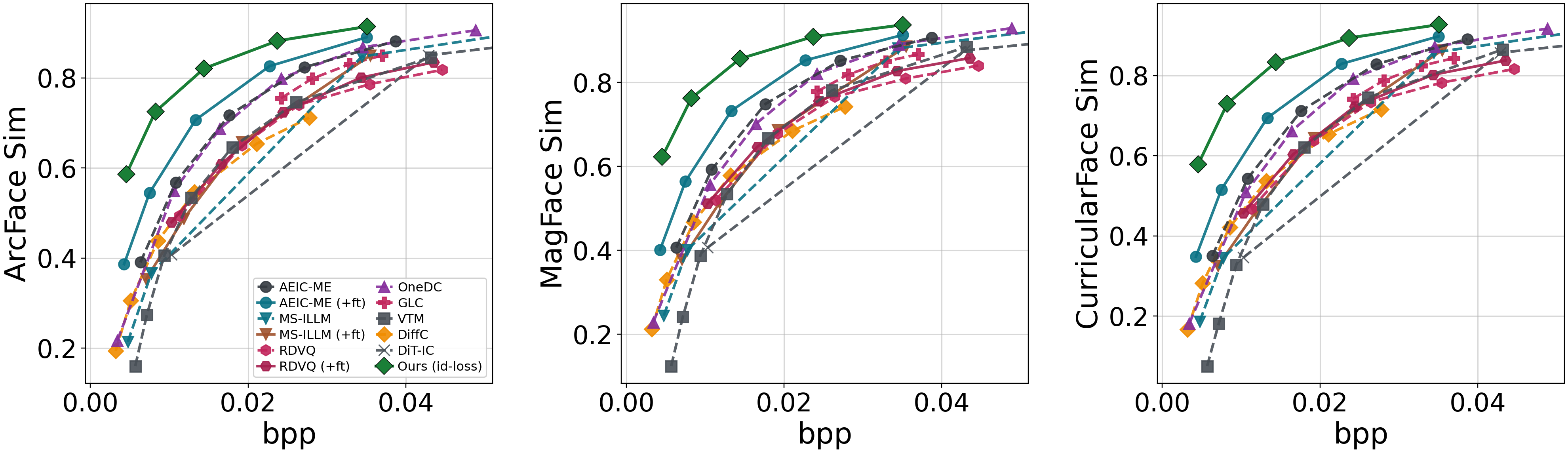}
\vspace{-0.3cm}
\caption{\textbf{Identity rate--distortion vs.\ competitors on FFHQ.} Cosine similarity
vs. rate on the two \emph{held-out} networks (ArcFace, MagFace) and, for reference, the
training network (CurricularFace, excluded from reported numbers); ours ($\lambda_{\mathrm{id}}{=}0.05$)
vs.\ competitors (finetuned solid, public dashed). Full nine-metric RD and the identity-weight sweep are
in App.~\ref{app:ffhq_rd},~\ref{app:ablation_rd}; GLC's bitrate is an estimate.}
\label{fig:rd-id}
\vspace{-0.3cm}
\end{figure}

\textbf{Against external codecs.} Our codec dominates prior work on identity at matched rate
(Fig.~\ref{fig:rd-id}): competitors need $116\%$--\rev{$260\%$} more bitrate to match it, and several
never reach our perceptual/distributional quality at any rate (``--'' in Table~\ref{tab:bdrate}).
MS-ILLM's~\citep{muckley2023msillm} higher PSNR ($-13.9\%$) is the lone exception -- regression
toward the conditional mean, the \emph{over-smoothing} corner opposite to identity drift
(Sec.~\ref{sec:method-prelim}). Finetuning competitors on our FFHQ data does not close the identity
gap (MS-ILLM and RDVQ~\citep{jiang2026rdvq} still $\gtrsim\!184\%$); even AEIC-ME~\citep{zhang2025ultra},
which shares our entropy backbone, needs $+16.6\%$ more bitrate than our identity-loss-free
Ours ($\lambda_{\mathrm{id}}{=}0$) -- a controlled gap (same FFHQ data, no identity loss) that isolates
our base construction \rev{(the one-step Stable-Diffusion-2.1 decoder). That construction}, not the training
data, also drives our distributional lead: FFHQ-finetuning never improves a competitor's FID (unchanged
for MS-ILLM, worse for RDVQ and AEIC-ME; Table~\ref{tab:bdrate}). Both sources hold independently of the
training data -- Ours ($\lambda_{\mathrm{id}}{=}0$) already beats every competitor and the identity loss
widens the lead nearly for free -- with Appendix~\ref{app:basecodec} separating the two.
Beyond the identity axis emphasized here, the full nine-metric rate--distortion curves
(App.~\ref{app:ffhq_rd}, Fig.~\ref{fig:rd}), the per-operating-point and iso-bpp breakdowns
(App.~\ref{app:grid}, Table~\ref{tab:grid}; \rev{App.~\ref{app:mech}, Table~\ref{tab:isobpp-global}}), and encode/decode latency and
model size (App.~\ref{app:complexity}) are reported in the appendix.

\textbf{A rate--distortion near-free lunch.} That advantage comes from the identity loss, and it is
nearly free. Across the operating range the loss substantially lifts recognition-space fidelity: at the extreme-low rate ($\lambda_{\mathrm{rate}}{=}32$;
$0.004$--$0.005$\,bpp) ArcFace~\citep{deng2019arcface} similarity rises from $0.44$ ($\lambda_{\mathrm{id}}{=}0$) to $0.59$ ($\lambda_{\mathrm{id}}{=}0.05$) and MagFace~\citep{meng2021magface} from $0.45$ to
$0.62$; at $\sim\!0.008$\,bpp the two climb to $0.73$ and $0.76$ (from $0.59$ and $0.61$), and the
gap persists at every rate (Appendix~\ref{app:ablation_rd}, Fig.~\ref{fig:ablation_rd}). Yet it costs almost nothing elsewhere: with our model as
the BD-rate anchor (Table~\ref{tab:bdrate}), the same codec trained \emph{without} the loss ($\lambda_{\mathrm{id}}{=}0$) needs
$50.9\%$ more bitrate to match our identity, while on every distortion, perceptual, and
distributional metric the difference stays within $\pm5\%$ ($1.3\%$ in our favor on
MS-SSIM~\citep{wang2003msssim} to $4.8\%$ against us on DISTS~\citep{ding2022dists}) -- an order of
magnitude below the identity gap. 
% At each fixed operating point it is even simpler: adding the loss improves \emph{every} metric outright at a $2$--$11\%$ rate premium (Appendix~\ref{app:grid}, Table~\ref{tab:grid}). 
Identity is thus restored nearly for free (Sec.~\ref{sec:mechanism} explains why).
\rev{Nor does it weaken as the rate rises. At matched bitrate
(Table~\ref{tab:isobpp-global}) the cost is smaller at the top of the measured range than at the
bottom on all four axes and all three identity weights, though adjacent steps can tick back up: the
PSNR cost falls from $0.07$/$0.20$/$0.37$\,dB at $\lambda_{\mathrm{rate}}{=}32$ to
$0.00$/$0.01$/$0.04$\,dB at $\lambda_{\mathrm{rate}}{=}4$ --- the highest rate the anchor curve
still permits matching --- with perceptual and distributional costs under $3.3\%$. Rates far above
this range are untested, so we claim nothing about where the usual trade-off reasserts itself.}

\textbf{Verification, not just mean cosine.} A standard $1{:}1$ verification protocol on the
held-out ArcFace confirms the gain is operational, not cosmetic. Sweeping the impostor-acceptance
threshold (genuine $=$ reconstruction vs.\ its own source, impostor $=$ all cross pairs), the loss
lifts the genuine-match rate most where it matters --- at extreme-low rate and strict operating
points: at $\lambda_{\mathrm{rate}}{=}32$ the true-positive rate (TPR; genuine acceptance) at a
false-positive rate (FPR; impostor acceptance) of $10^{-5}$ rises from $0.60$ ($\lambda_{\mathrm{id}}{=}0$) to $0.86$. The generative competitors collapse there
(OneDC~\citep{xue2025onedc} and MS-ILLM~\citep{muckley2023msillm} fall to $0.07$--$0.18$ at matched
bitrate), rendering convincing but wrong identities, so that mean cosine alone understates how much
the loss recovers at the operating points a recognizer actually uses (App.~\ref{app:verification}).

\textbf{Generality.} The identity gain is not a property of one codec, dataset, or population.
\textbf{(i) Cross-dataset:} the effect is not a property of the training
distribution. On CelebA-HQ, which the model never sees, the identity gain reproduces: at
$\sim\!0.004$\,bpp ArcFace~\citep{deng2019arcface} improves from $0.37$ to $0.53$ and MagFace~\citep{meng2021magface} from
$0.38$ to $0.55$ ($\lambda_{\mathrm{id}}{=}0$ vs.\ ours), with the same ordering at higher rates.
Our codec also still dominates every external competitor on this held-out set, leading on
identity by a wide margin while staying competitive-to-best on the other metrics; the full
rate--distortion comparison is in Appendix~\ref{app:celebahq_rd}, with qualitative
reconstructions in Appendix~\ref{app:qual}.
\textbf{(ii) Across codecs:} the identity gain also transfers beyond our codec: the \emph{same} objective helps other architectures. We transplant
the \emph{same} loss ($\lambda_{\mathrm{id}}{=}0.1$) into two structurally different learned codecs and
finetune each on FFHQ with the loss on versus off: MS-ILLM \citep{muckley2023msillm}, a
GAN codec, and RDVQ \citep{jiang2026rdvq}, a vector-quantized codec -- neither of which
shares our diffusion decoder. In each case we change nothing but the objective: no
architecture, entropy-model, or training-hyperparameter edits, only the identity term added
to the codec's existing loss. Each codec trained with our loss is scored by all-metric
BD-rate against its own id-\emph{off} anchor. Adding the loss yields a large
identity improvement -- the id-loss model reaches a given identity level with $17.4\%$
(MS-ILLM) to $39.8\%$ (RDVQ) \emph{fewer} bits -- while every other metric moves only modestly,
spanning $10.5\%$ better to $5.5\%$ worse in BD-rate, and on several (e.g.\ PatchFID for both codecs) the id-loss \emph{also} helps.
Crucially, the effect does \emph{not} require a generative decoder: we obtain the same behavior on
HPCM~\citep{li2025hpcm}, a purely MSE\,$+$\,rate-optimized (non-generative) LIC codec whose objective
contains no perceptual or adversarial term. At matched identity gain
($\lambda_{\mathrm{id}}{=}0.003$, so the identity improvement is comparable in size to ours rather than
over-pushed), the loss stays on the id-\emph{off} rate--distortion frontier
($-29.4\%$ identity BD-rate at $+1.5\%$ PSNR, $+0.4\%$ MS-SSIM, $+1.3\%$ LPIPS) \emph{and} improves
every distributional/perceptual metric (DISTS $-7.6\%$, PatchFID $-24.2\%$, CleanFID $-8.4\%$),
the gains being largest at the lowest rates. So the near-free behavior is not specific to a generative
decoder, and on a distortion-optimized codec the identity term additionally acts as a mild realism regularizer.
The full BD-rate table (Table~\ref{tab:generality}, three codecs) and per-metric RD curves are in
Appendix~\ref{app:generality}.
\textbf{(iii) Across gender, age, and skin-tone:} the gain is also uniform across demographic subgroups.
Stratifying the full FFHQ test set by gender, age, and skin tone (ITA), the held-out identity gain
stays within $0.005$ of the overall $+0.093$ (MagFace) for every subgroup, and the loss does not
amplify pre-existing between-subgroup identity gaps (App.~\ref{app:fairness}).

\begin{table}[t]
\centering
\caption{\textbf{All-metric BD-rate ($\%$) with our model as the anchor}, over the full FFHQ
test set on entropy-coded bitstreams. ``--'' $=$ never reaches our quality at any tested rate;
Identity is the mean over the two \emph{held-out} networks (ArcFace, MagFace); \textbf{best}/\underline{second}
per column marked. ``$+$FFHQ-ft'' rows are AEIC-ME, MS-ILLM, and RDVQ retrained on our FFHQ data.}
\label{tab:bdrate}
% \small
\scriptsize
\setlength{\tabcolsep}{4.5pt}
\vspace{5pt}
\begin{tabular}{@{}lrrrrrrr@{}}
\toprule
Method & Identity & PSNR & MS-SSIM & LPIPS & DISTS & PatchFID & CleanFID \\
\midrule
Ours (anchor)        & $\boldsymbol{0.0}$ & $0.0$ & $\boldsymbol{0.0}$ & \underline{$0.0$} & \underline{$0.0$} & \underline{$0.0$} & \underline{$0.0$} \\
\midrule
Ours ($\lambda_{\mathrm{id}}{=}0$) & \underline{$50.9$} & $-1.8$ & \underline{$1.3$} & $\boldsymbol{-3.9}$ & $\boldsymbol{-4.8}$ & $\boldsymbol{-2.0}$ & $\boldsymbol{-4.6}$ \\
\midrule
AEIC-ME & $116.3$ & $27.8$ & $27.9$ & $38.5$ & $59.6$ & $119.9$ & $61.1$ \\
\quad+FFHQ-ft & $72.6$ & $2.2$ & $-0.2$ & $34.3$ & $106.1$ & -- & $523.3$ \\
OneDC   & $119.0$ & $35.3$ & $13.9$ & $3.7$ & $72.1$ & -- & $285.1$ \\
MS-ILLM & $136.4$ & $\boldsymbol{-13.9}$ & $13.5$ & $109.3$ & $338.3$ & -- & $370.4$ \\
\quad+FFHQ-ft & $184.0$ & \underline{$-8.4$} & $21.8$ & $90.2$ & $372.8$ & -- & $369.4$ \\
VTM     & $195.1$ & $6.7$ & $22.7$ & -- & -- & -- & -- \\
GLC     & $137.7$ & $92.4$ & $46.3$ & $77.2$ & $137.6$ & -- & $158.7$ \\
RDVQ    & $225.0$ & $179.7$ & $77.5$ & $88.6$ & $77.4$ & $500.5$ & $174.0$ \\
\quad+FFHQ-ft & $207.5$ & $138.4$ & $58.0$ & $60.1$ & $56.7$ & $811.5$ & $222.3$ \\
DiffC   & $259.6$ & $72.5$ & $34.1$ & $108.4$ & $198.3$ & -- & -- \\
\bottomrule
\end{tabular}
\vspace{3pt}
\parbox{0.99\linewidth}{\scriptsize\textit{Lower is better.}\ \ \textbf{DiT-IC} (not tabulated): discrete quality levels give a single point in our rate range, so no reliable BD-rate; on the RD curves (Fig.~\ref{fig:rd-id}) its identity is $0.41$ vs.\ $0.78$ at ${\approx}0.01$\,bpp ($\approx\!2$--$3\times$ the bitrate to match).}
\vspace{-0.3cm}
\end{table}

\textbf{Identity-weight ablation.} The identity weight $\lambda_{\mathrm{id}}$ is a dial on this trade, swept against Ours ($\lambda_{\mathrm{id}}{=}0$) as the anchor. At our default $\lambda_{\mathrm{id}}{=}0.05$ the identity
BD-rate gain is $-33.7\%$ (equivalently, $\lambda_{\mathrm{id}}{=}0$ needs $+50.9\%$ more rate, the reverse-anchor figure reported in Table~\ref{tab:bdrate}) while every other axis stays within $-1.3\%$ (MS-SSIM~\citep{wang2003msssim}, a gain)
to $+5.0\%$ (DISTS~\citep{ding2022dists}) -- the near-free operating point. Increasing the weight gains more
identity ($-44.7\%$ at $0.1$, $-53.8\%$ at $0.2$) at a progressively larger cost on the
perceptual and distributional axes (up to $+16\%$ at $0.2$), so the lunch is only
near-free while the weight stays small (See Appendix~\ref{app:ablation_rd},
Table~\ref{tab:ablation}). \rev{Measuring each operating point at matched
bitrate instead gives the same picture (Table~\ref{tab:isobpp-global}).} Even at these higher weights, though, the trade stays
favorable when identity is the priority: the identity BD-rate improves by up to $53.8\%$ against
a perceptual/distributional penalty of at most $\approx\!16\%$, so the identity gain outweighs
the cost roughly threefold and the loss remains worthwhile well beyond the near-free regime. We
default to $\lambda_{\mathrm{id}}{=}0.05$ simply because it is where the penalty is negligible.

\textbf{Complexity and identity efficiency.} The identity edge does not come at a complexity cost.
As a \emph{one-step} decoder, our codec sidesteps the sampling overhead of multi-step diffusion
codecs: at $512^2$ its decode is a single U-Net forward ($168$~ms), whereas DiffEIC~\citep{li2024diffeic}
($50$-step) and DiffC~\citep{vonderfecht2025diffc} ($27$--$50$ U-Net forward passes) take $7.1$~s and
$\approx\!1$~s -- $6$--$43\times$ slower. Among \emph{one-step} diffusion codecs it also sits on the
best identity-versus-complexity frontier: at matched rate it attains far higher identity than
OneDC~\citep{xue2025onedc} while decoding $3\times$ faster and encoding ${\sim}10\times$ faster.
Finally, the identity loss is training-only, so it adds \emph{zero} inference cost: our model is the
very same network as its identity-off anchor (Ours, $\lambda_{\mathrm{id}}{=}0$) -- identical
parameters and latency -- yet gains $+0.11$ ArcFace at a matched ultra-low bitrate. Full latency/size measurements, the
identity-versus-complexity plot, and protocol are in Appendix~\ref{app:complexity}.

\begin{figure}[t]
\centering
\includegraphics[width=0.9\textwidth, trim=0 10 0 81, clip]{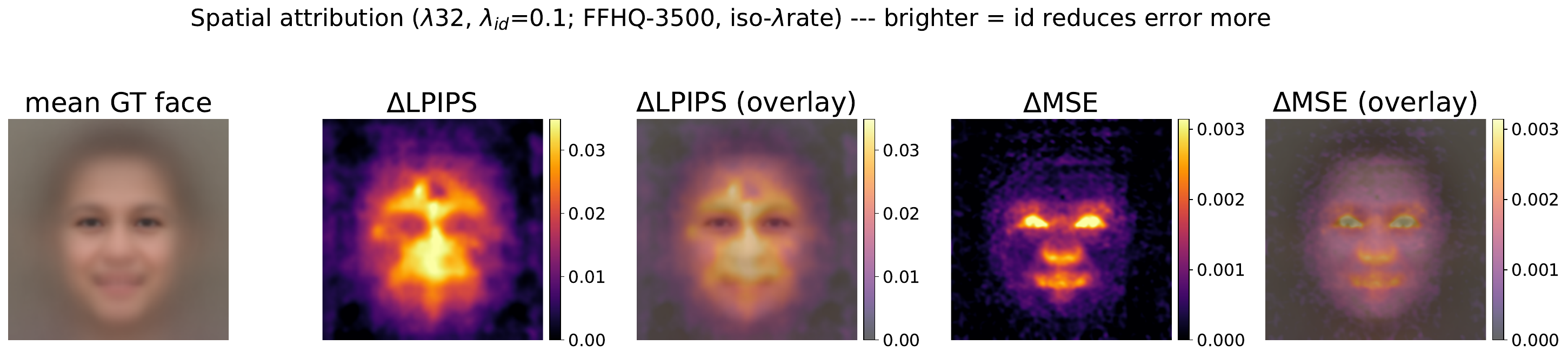}
\vspace{-0.3cm}
\caption{\textbf{Spatial attribution} ($\lambda_{\mathrm{rate}}{=}32$, $\lambda_{\mathrm{id}}{=}0.1$; FFHQ-3500,
iso-$\lambda_{\mathrm{rate}}$). Per-pixel improvement (anchor$-$id), averaged over the aligned test
set; brighter means the identity loss reduces error more.}
\label{fig:spatial}
\vspace{-0.4cm}
\end{figure}

\begin{table}[t]
\centering
\caption{\textbf{Quality improvement by super-region} ($\lambda_{\mathrm{rate}}{=}32$,
$\lambda_{\mathrm{id}}{=}0.1$; FFHQ).
Change from adding the identity loss, per super-region grouped by identity discriminativeness.}
\label{tab:superregion}
% \small
\scriptsize
\setlength{\tabcolsep}{7pt}
\begin{tabular}{@{}lccc@{}}
\toprule
Super-region & Pixel frac. & $\Delta$PSNR (dB)$\uparrow$ & $\Delta$LPIPS$\downarrow$ \\
\midrule
Inner identity (eyes/brows/nose/mouth) & \rev{$4.7\%$} & $\mathbf{+1.64}$ & $\mathbf{-0.029}$ \\
Face skin & $23.1\%$ & $+1.08$ & $-0.021$ \\
\rev{Periphery (ears/hair/neck/clothing/glasses)} & \rev{$43.8\%$} & $+0.14$ & $-0.008$ \\
Background & $28.4\%$ & $+0.04$ & $-0.005$ \\
\bottomrule
\end{tabular}
\vspace{-0.3cm}
\end{table}
% =========================================================================
\section{Why Is Identity Nearly Free?}
\label{sec:mechanism}
The near-free gain of Sec.~\ref{sec:exp-main} poses a puzzle: raising recognition-space similarity
would ordinarily trade against pixels, yet the identity loss lifts identity and fidelity
\emph{together}. \rev{The comparison is at equal rate weight $\lambda_{\mathrm{rate}}$, where the identity-loss
model spends somewhat more bits; at matched bitrate the non-identity metrics instead carry a small
cost (Table~\ref{tab:isobpp-global}). What the analyses below establish is \emph{where} the
improvement lands: on identity-bearing regions and low frequencies.} We attribute this to \textbf{identity-specific structural alignment}: because identity
\emph{is} facial geometry, aligning a reconstruction to the correct person \emph{is} an act of
structural correction, so the fidelity that identity would otherwise cost is recovered by the same
alignment. We run the analyses below at $\lambda_{\mathrm{id}}{=}0.1$ --- above our $0.05$ default, where
the improvement in the other metrics is easiest to see --- in the $\lambda_{\mathrm{rate}}{=}32$
extreme-low-rate cell where drift is largest. Two controls guard against reading the weight into the
result. The effect is not a $\lambda_{\mathrm{id}}{=}0.1$ artifact: Appendix~\ref{app:mech} reproduces all
three tests at the $0.05$ default with the same trends. Nor is it the small extra rate the loss spends:
matching the $\lambda_{\mathrm{id}}{=}0$ anchor to the identity-loss model's \emph{own} bitrate still
leaves a $+0.13$ ($\lambda_{\mathrm{id}}{=}0.05$)--$+0.19$ ($0.1$) \rev{held-out mean}
gain, so the extra $10$--$22\%$ rate accounts for only \rev{$17$--$23\%$} of the improvement and the mechanism
carries the rest (Appendix~\ref{app:mech}). The mechanism makes three predictions, each of which could
have failed: the gain should (i) \emph{concentrate on identity-bearing facial regions}; (ii) be
\emph{low/mid-frequency structural correction}, not high-frequency synthesis; and (iii) be \emph{bound to
identity correctness}, vanishing under a wrong or meaningless target. All three hold:

\noindent\textbf{Test~1 --- spatial attribution (where the fidelity gain lands).}\enspace
If the fidelity gain is structural alignment to identity, it should concentrate on the geometry that
\emph{carries} identity rather than spread uniformly. We parse each ground-truth face into four
super-regions ordered by identity discriminativeness --- \emph{inner identity} (eyes/nose/mouth),
\emph{face skin}, \emph{periphery} (ears/hair/neck/clothing), \emph{background} --- and measure the change
from adding the loss (id\,$-$\,anchor, matched $\lambda_{\mathrm{rate}}$) in LPIPS~\citep{zhang2018lpips}
and PSNR per region over the $3{,}500$-image test set (Fig.~\ref{fig:spatial}; per-region breakdown in
Appendix~\ref{app:mech}, Fig.~\ref{fig:region}). The improvement forms a clean \emph{monotone gradient
ordered by identity content} (Table~\ref{tab:superregion}): largest on inner-identity regions and falling
off through face skin and periphery to background, with the nose alone gaining $+2.2$\,dB --- inner-identity
regions improve ${\sim}6\times$ more than background in LPIPS and ${\sim}40\times$ in PSNR. This confirms
prediction~(i): the fidelity gain is reallocated to identity-defining regions, not spread uniformly.

\begin{figure}[t]
\centering
\includegraphics[width=0.8\textwidth]{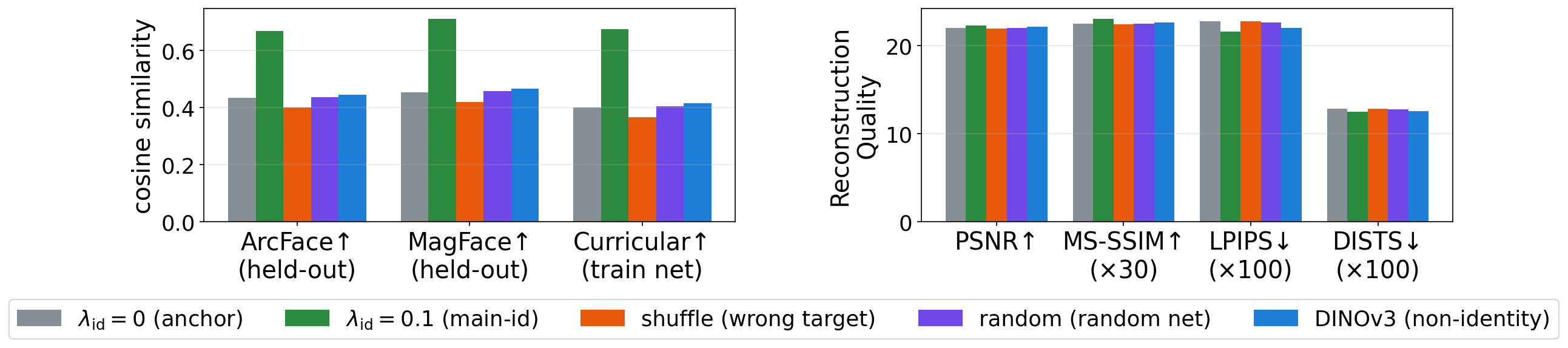}
\vspace{-0.4cm}
\caption{\textbf{Identity-specificity control} ($\lambda_{\mathrm{rate}}{=}32$, $\lambda_{\mathrm{id}}{=}0.1$; FFHQ, \rev{equal rate weight $\lambda_{\mathrm{rate}}$, not equal bitrate; see Table~\ref{tab:isobpp-global}}). Held-out identity (left) and reconstruction quality (right) for the correct-identity loss (\emph{main-id}) against the wrong-target (\emph{shuffle}), random-network (\emph{random}) \rev{and matched non-identity feature-loss (\emph{DINOv3}, $w{=}0.1$)} controls and Ours ($\lambda_{\mathrm{id}}{=}0$). \rev{Only \emph{main-id} moves identity; the DINOv3 control improves the perceptual axes while leaving identity at the anchor.}}
\label{fig:specificity}
\vspace{-0.3cm}
\end{figure}

\noindent\textbf{Test~2 --- frequency analysis (structural, not synthesized).}\enspace
Prediction~(ii) concerns the \emph{kind} of correction: structural alignment should reduce error at
low/mid spatial frequencies (where facial geometry lives), whereas a mechanism working by
\emph{synthesizing} high-frequency detail would instead cut high-frequency error. Over the
test set the radially-averaged error-energy reduction is overwhelmingly
low/mid-frequency, $-36.2\%$ (low) and $-15.7\%$ (mid) versus $+0.4\%$
(high), out of $-23.6\%$ total (Fig.~\ref{fig:freq}, Appendix~\ref{app:mech}), confirming prediction~(ii).

\noindent\textbf{Test~3 --- the specificity control (is the gain bound to identity?).}\enspace
The analyses above characterize the gain; this test pins down its cause by intervention.
Prediction~(iii) is that the whole effect --- the identity gain \emph{and} the fidelity moving with it ---
is driven by identity \emph{content}: break its meaning and both should vanish. We retrain the
$\lambda_{\mathrm{rate}}{=}32,\lambda_{\mathrm{id}}{=}0.1$ model with \rev{three} controls that break it while
holding all else fixed: \emph{shuffle} (the same CurricularFace~\citep{huang2020curricularface} network,
\emph{wrong} per-image target)\rev{,} \emph{random} (a randomly-initialized, meaningless feature space,
correct pairing)\rev{, and \emph{DINOv3} --- same loss form, same aligned region, correct pairing,
but supervised by a strong self-supervised backbone~\citep{simeoni2025dinov3} never trained to
discriminate identity, at the same three weights as $\lambda_{\mathrm{id}}$. The last separates
identity-specific supervision from a generically useful pretrained feature loss.} The result is unambiguous (Fig.~\ref{fig:specificity}): with the correct target the loss
lifts identity and reconstruction quality \emph{together} (main-id beats the anchor in both panels), while
\rev{all three} controls reproduce \emph{neither} --- identity falls back to the anchor (shuffle $\Delta{-}0.035$,
random $\Delta{+}0.003$\rev{, DINOv3 $\Delta{+}0.012$}
over ArcFace~\citep{deng2019arcface} and MagFace~\citep{meng2021magface}) and the
quality edge disappears with it. \rev{DINOv3 is no strawman: it improves the perceptual and distributional axes over the anchor
(LPIPS $-0.007$, DISTS $-0.003$, CleanFID $-0.38$ at $w{=}0.1$; $-0.64$ at $w{=}0.2$, beating the
identity loss distributionally), yet moves held-out identity by $+0.012$ against $+0.245$ --- and
four times the weight does not close that gap, while at matched bitrate the residual vanishes
(Table~\ref{tab:isobpp}). A useful pretrained feature constraint is not enough; the supervision has
to carry identity.} Identity and fidelity thus improve as \emph{one} identity-driven effect,
appearing only for a correct target --- exactly as expected if aligning identity \emph{is} correcting
structure. \rev{These three tests do not, however, exclude every account of the remaining and much
smaller perceptual movement.}
% This also rules out the
% skeptical reading that $\idgt$ is a generic feature-matching regularizer~\citep{salimans2016improved,wang2018pix2pixhd}:
% that channel was already available to every model through the base DISTS~\citep{ding2022dists}/CLIP
% terms, so the controls toggle only identity \emph{content}.

\textbf{Corollary: distributional quality follows.} The loss also improves the distributional metrics at
each operating point (PatchFID $2.89\!\to\!2.68$, CleanFID $9.07\!\to\!8.78$ at
$\lambda_{\mathrm{rate}}{=}32$; Appendix~\ref{app:grid}, Table~\ref{tab:grid}), but only faintly relative
to the identity gain --- an \emph{emergent} consequence of per-image structural correction, not a
set-level pull toward the manifold (quantified in Appendix~\ref{app:mech}).

% =========================================================================
\section{Extensions}
\label{sec:ext}
\label{sec:ext-gfvc}
% Independent of the core (Secs.~\ref{sec:exp}--\ref{sec:mechanism}); each toggleable.

\textbf{Resolution-agnostic operation.} A single multi-resolution finetune that injects the input
resolution into a zero-initialised per-block \emph{resolution FiLM} (App.~\ref{app:multires}) spans the
whole $256$--$1024$ range at \emph{no} transmitted cost, replacing a family of per-resolution codecs. On
the full $3{,}500$-image test set at practical bitrate it \emph{matches} dedicated single-resolution
codecs at the $512$ anchor (PSNR within ${\sim}0.3$~dB) and \emph{beats} them on every metric at $256$
and $1024$, with the identity lead over external codecs holding at all resolutions. The identity loss
stays \emph{near-free} here too: versus the same model without it ($\lambda_{\mathrm{id}}{=}0$), held-out
identity rises (up to ${\sim}0.15$ ArcFace, largest at low rate) while PSNR stays within $0.2$~dB and the
other metrics track the id-off model. Resolution conditioning adds only $5.2$M parameters ($0.47\%$) and
a few milliseconds of latency (App.~\ref{app:complexity}).

\textbf{\rev{In-the-wild photographs.}} The same model with \emph{no} in-the-wild finetuning transfers
to unconstrained web photographs. We evaluate on $3{,}619$ single-face Flickr crops (Flickr-2W, causally
independent of FFHQ, \emph{zero} shared photo-ids) at their \emph{native} $256$--$1024$ resolution: a
genuinely large-face, unaligned regime, unlike the small aligned crops of CPLFW/CFP. On
orig-vs-reconstruction ArcFace identity our codec leads every baseline at matched bitrate: with our model
as the BD-rate anchor, OneDC needs $32.3\%$ more bits to match our identity (norm\_crop; $19.7\%$ under a
fixed-landmark crop), AEIC-ME $40$--$54\%$, and VTM, MS-ILLM, GLC further behind. The identity loss
secures this lead --- the same model without it ($\lambda_{\mathrm{id}}{=}0$) needs $22.7\%$ more bits, yet
still beats every competitor --- and the advantage is largest exactly where faces are large and unaligned,
with side-view cases holding identity while OneDC drifts to a different person. Full curves and
qualitative examples are in Appendix~\ref{app:inthewild}.
\rev{The loss keeps paying off on small faces: on CPLFW and CFP (median $54$ and $134$ native
pixels against $274$ on FFHQ), matching our identity costs the $\lambda_{\mathrm{id}}{=}0$ model
$12.9\%$/$18.0\%$ and AEIC-ME --- whose encoder and entropy model we share ---
$47.3\%$/$40.3\%$ more bitrate (App.~\ref{app:smallface}). Photographs with \emph{several} faces
behave the same way: over $500$ Flickr-2W images holding $2$--$5$ faces ($1{,}670$ faces, five
operating points), the two cost $20.5\%$ and $32.4\%$ on identity averaged over all faces, for a
PSNR and LPIPS cost within $2\%$ (App.~\ref{app:multiface}).}

\begin{figure}[t]
\centering
\includegraphics[width=0.7\textwidth]{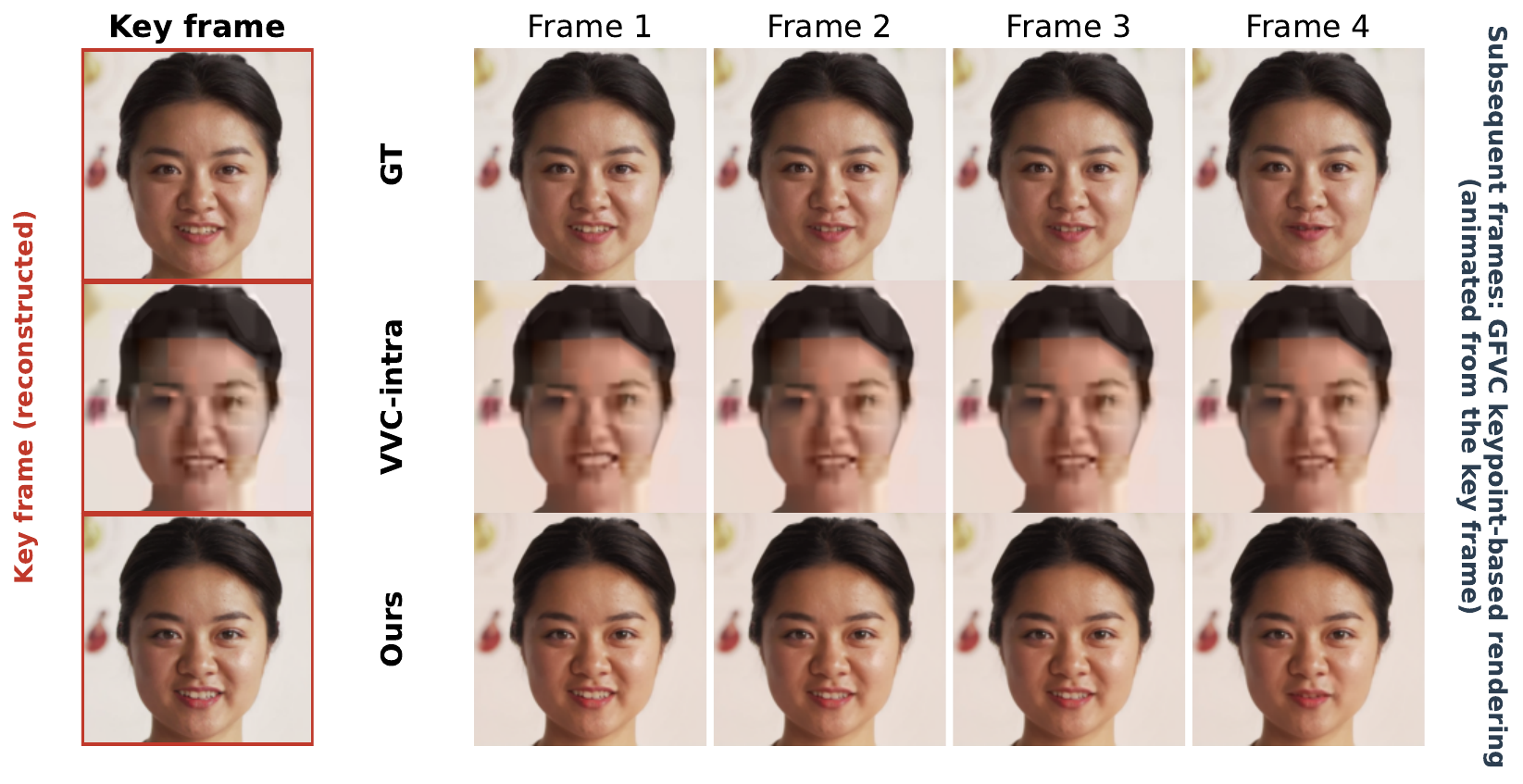}
\vspace{-0.4cm}
\caption{\textbf{GFVC key-frame replacement} (ClassC\_002, official JVET CTC).
Only the key frame is compressed -- by VVC-intra (middle), by our IdentiCodec (bottom); the remaining frames are GFVC
keypoint-based renderings animated from it. VVC-intra vs.\ our key frame scores ArcFace $0.36$\,/\,PatchFID $239$@$1.63$~kbps vs.\ ArcFace $0.74$\,/\,PatchFID $37$@$1.80$~kbps.
Shown at $256{\times}256$.}
\label{fig:gfvc}
\vspace{-0.2cm}
\end{figure}

\textbf{Face video via GFVC (intra replacement).} Replacing only the key-frame codec --- leaving the
animation backbone (FOMM \citep{siarohin2019fomm}, an official JVET GFVC CTC anchor) untouched --- carries
our identity-aware intra coding into generative face video. The key frame is the sole image-compressed
component of a GFVC clip, so its identity and texture propagate to every keypoint-rendered frame
(Fig.~\ref{fig:gfvc}): the VVC-intra key frame collapses into blocking and a wrong identity, whereas ours
preserves both. Aggregated over the $33$ CTC sequences (pooled RD, VVC-intra QP\,$\{22,32,42,52\}$ anchor),
the swap saves about $72\%$ (LPIPS~\citep{zhang2018lpips}), $79\%$ (DISTS~\citep{ding2022dists}), and $78\%$
(PatchFID~\citep{mentzer2020hific}) of the \emph{total} video bitrate at matched perceptual quality
(BD-rate). PSNR is essentially unchanged ($\approx\!18$~dB) --- as in Sec.~\ref{sec:mechanism}, the gain is
perceptual and identity, which PSNR does not register. Full curves over all $33$ sequences and two further
qualitative sequences are in Appendix~\ref{app:gfvc}.

% =========================================================================
\section{Limitations}
\label{sec:limits}
\begingroup\setlength{\parskip}{1pt}
\textbf{Residual identity drift.} The identity loss reduces but does not \emph{eliminate} drift: at the extreme-low rate the hardest
cases --- unusual expression, lighting, or heavy accessories --- still reconstruct as a perceptually
plausible yet subtly \emph{different} person (Appendix~\ref{app:limits}, Fig.~\ref{fig:failure-grid});
even there the loss usually improves over the loss-free model, but a residual identity gap remains.

\textbf{Outside the face.} Our identity objective supervises the \emph{face}; everything else --- background, hair accessories,
clothing --- is still synthesized by the generative decoder at a few thousandths of a bit per pixel and
can be re-synthesized with altered content (Fig.~\ref{fig:limits}(a), Appendix~\ref{app:limits}: the cap
logo becomes a different emblem while the face identity is preserved). This is generic to generative
codecs at extreme-low rate, not an artifact of our loss: over the pure-background region our
rate--distortion deviation is \emph{lower} than AEIC-ME~\citep{zhang2025ultra}/RDVQ~\citep{jiang2026rdvq},
on par with OneDC~\citep{xue2025onedc}, and essentially identical with and without the identity loss
(App.~\ref{app:limits}, Fig.~\ref{fig:bg-rd}) --- so the objective adds no non-face hallucination of its own. The codec is thus
identity-faithful but not pixel-faithful outside the face; region-aware supervision or rate allocation is
a natural next step.

\rev{\textbf{Scope of the near-free finding.} We establish it in the range we measure (roughly
$0.004$--$0.03$\,bpp) on the codecs we train. Prior reports of a genuine identity--fidelity
trade-off come from \emph{other} systems at higher rates, so the difference is not a rate effect
alone; separating the two would need one codec swept far beyond these rates.}

\rev{\textbf{One alignable face.} The identity term is defined on a single aligned crop and is
sensitive to that alignment, so the method targets inputs with one dominant, alignable face, as does
our in-the-wild benchmark. Group photographs still benefit --- the gain reaches the unsupervised
faces (App.~\ref{app:multiface}) --- but less so than the dominant one ($+16.9\%$ vs $+26.5\%$
BD-rate), those faces being the smaller ones. We also never allocate bits per face, which a scene
with one face that matters more would require.}

\rev{\textbf{Small faces narrow the margin.} Our lead over the field is widest on large unaligned
faces and shrinks as the face does: on the small aligned crops of CPLFW and CFP the strongest
competitor, OneDC, is effectively tied with us (rate-matched held-out identity differences of
$-0.016$ to $+0.032$, with the curves crossing at the ends of the ladder), even though the identity
loss itself still helps there (App.~\ref{app:smallface}). Below some face size the reconstruction
simply has too few pixels to carry identity, and we have not located that point.}

\rev{\textbf{Images without faces.} Outside faces the specialisation has a price: on Kodak natural
images our codec needs $14$--$35\%$ more rate than the natural-image AEIC-ME baseline at equal
quality, of which the identity loss accounts for only $0.3$--$2.5\%$ (App.~\ref{app:natural}) --- the
cost is that of learning a face distribution, not of the identity objective.}

\textbf{Face video.} In the face-video extension (Sec.~\ref{sec:ext-gfvc}) our contribution is the intra
\emph{key frame} only: the remaining frames come from the animation backbone's keypoint warping, which
can distort the face under large pose or expression change (App.~\ref{app:limits}, Fig.~\ref{fig:limits}(b)) --- a limitation of
the GFVC backbone, not our codec. An \emph{identity-conditioned backbone} that conditions inter-frame
synthesis on the key-frame identity is a promising fix.
\endgroup

% \textbf{Where the method wins.} Finally, as the mechanism analysis shows
% (Sec.~\ref{sec:mechanism}), the improvement is concentrated in identity; the distributional and
% perceptual gains, while real, are comparatively small -- identity is where an ArcFace-aware objective
% helps most.

% =========================================================================
\section{Conclusion}
\label{sec:conclusion}
We presented a diffusion-based face codec for extreme-low-bitrate compression that leads all published
competitors on identity, and showed that its key ingredient --- \rev{a single identity loss on a frozen recognition network},
added to the training objective and not transmitted as a side channel --- restores identity nearly for
free: it brings a large identity advantage while every other quality axis moves by at most a
few percent of rate, and improves every metric outright at each operating point. The loss targets
\emph{identity drift} --- an on-manifold resampling to a sharp, realistic, but \emph{wrong} person ---
the failure mode that distortion and perceptual metrics do not penalize at extreme-low-bitrate face
compression. The gain transfers across codecs (MS-ILLM~\citep{muckley2023msillm}, RDVQ~\citep{jiang2026rdvq}, HPCM~\citep{li2025hpcm}, OneDC~\citep{xue2025onedc}), to an unseen dataset (CelebA-HQ), and to face video, where
replacing only the GFVC key-frame codec propagates the identity gain through the entire clip. A
controlled mechanism analysis attributes the gain to identity-specific \emph{structural}
alignment rather than generic deep-feature regularization: it collapses under wrong-identity and
random-network controls, localizes to inner-face regions, and lives in low/mid frequencies rather
than high-frequency synthesis. Because the objective is a drop-in loss that needs no architectural
change, side information, or extra rate, it is a simple and broadly applicable route to making
face codecs identity-faithful.

% ---- ICLR required statements -------------------------------------------
\newpage
\section*{AI Use Statement}
We used generative AI tools (large language model assistants) in this work. The first table lists every
task for which the ICLR 2027 AI policy requires disclosure; the second covers tasks with recommended
disclosure.

\begin{center}\scriptsize
\setlength{\tabcolsep}{5pt}
\begin{tabular}{@{}p{6.3cm}lp{5.6cm}@{}}
\toprule
Task with required disclosure & Used & Scope \\
\midrule
Generate synthetic data sets & No & --- \\
Help develop theoretical models or conceptual frameworks & No & the method (Sec.~\ref{sec:method}) and its mechanism analysis (Sec.~\ref{sec:mechanism}) are the authors' own \\
Formulate mathematical claims & No & --- \\
Provide critical ingredients for proving mathematical claims & No & --- \\
Assist in the writing of proofs & No & --- \\
Propose or refine hypotheses & No & the near-free hypothesis and the structural-alignment mechanism were designed by the authors \\
Design or provide feedback on research methodology or experiments & Yes (limited) & feedback on the evaluation and analysis protocols of Appendices~\ref{app:competitors}, \ref{app:mech}, \ref{app:multires}, \ref{app:inthewild} \\
Implement methods & No & the codec (diffusion-prior decoder, identity loss, training recipe) was designed and implemented by the authors; AI assisted only with code under their direction (second table) \\
Assist with translation & No & --- \\
Clean and reformat dataset & Yes (limited) & data-preparation scripts (constructing the CelebA-HQ and in-the-wild test sets, format conversion) under the authors' direction \\
Support qualitative and thematic data analysis & No (N/A) & --- \\
Interpret results & Yes (limited) & assisted the authors in reading intermediate results; all conclusions were drawn and verified by the authors \\
\bottomrule
\end{tabular}
\end{center}

\begin{center}\scriptsize
\setlength{\tabcolsep}{5pt}
\begin{tabular}{@{}p{6.3cm}lp{5.6cm}@{}}
\toprule
Task with recommended disclosure & Used & Scope \\
\midrule
Formulate questions for surveys or interviews & No & --- \\
Create or modify scientific figures or images & Yes & plotting scripts for result figures, under the authors' specification \\
Suggest experimental parameters & No & the rate/identity-weight grid was set by the authors \\
Create or edit software code & Yes & evaluation, analysis, and training-orchestration scripts; edits to training code under the authors' direction \\
Creation of artifacts & No & --- \\
Draft parts of a research paper & Yes & drafts of text passages, later revised by the authors \\
Transcribe recordings of research material & No (N/A) & --- \\
Summarize or analyse existing literature & Yes (limited) & summaries of the closest related methods for the availability audit (App.~\ref{app:competitors}) \\
Discover research topics or identify gaps & No & --- \\
Brainstorming & Yes & discussion of analysis options with the authors \\
Sourcing/searching for information & Yes & verifying availability, step counts, and settings of related methods \\
Edit a research paper to improve readability & Yes & condensing and copy-editing \\
Identify relevant literature & No & --- \\
Format references & No & --- \\
Suggest a structure for a research paper & Yes (limited) & placement of individual paragraphs and figures \\
Propose a title or keywords for a research paper & No & --- \\
\bottomrule
\end{tabular}
\end{center}

\noindent We have reviewed all AI-assisted work: all code was reviewed and tested by the authors,
every reported number was produced by the described pipelines on the stated data, and all
AI-drafted text was checked against the experiments and the cited sources. We take responsibility
for the final content of this work, including text, claims, and artifacts produced with the aid
of generative AI.

\section*{Reproducibility Statement}
Every result in the paper is reproducible from public data and the released code. The training
recipe is specified in Sec.~\ref{sec:exp-setup}: we train the encoder and entropy model end to
end and, on the decoder side, finetune only a low-rank adapter on the UNet with its input/output
convolutions, \rev{keeping the Stable-Diffusion backbone and the VAE frozen}, for $30$k steps at each operating point over the two-dimensional
grid $\lambda_{\mathrm{rate}}\in\{2,4,8,16,32\}\times\lambda_{\mathrm{id}}\in\{0,0.05,0.1,0.2\}$;
the full hyperparameters (optimizer, learning-rate schedule, batch size, LoRA~\citep{hu2022lora} rank,
initialization) are in Appendix~\ref{app:grid} (Table~\ref{tab:hparams}), whose
Table~\ref{tab:grid} also lists the complete per-model configuration and metrics for all $20$ models. The identity objective uses the frozen training
network $\Ftr$ (CurricularFace~\citep{huang2020curricularface} IR-101), fed a fixed $0.75$ center crop resized to $112\times112$
with $\Ftr(\vx)$ precomputed and cached; identity is \emph{evaluated} only on the disjoint
held-out networks ArcFace~\citep{deng2019arcface} (InsightFace \texttt{w600k}) and MagFace~\citep{meng2021magface}, so no reported identity number
sees its supervising network. Datasets and splits are as in Sec.~\ref{sec:exp-setup}: FFHQ-aligned $512^2$ with a
seeded $95/5$ shuffle into $66{,}500$ training and $3{,}500$ held-out test images (the same
split for pretraining and finetuning), and a deterministic $2{,}824$-image CelebA-HQ
cross-dataset test set (all $2{,}000$ validation images plus the first $824$ training
images, matching the official test-partition size). All methods are scored by one shared evaluation pipeline over the same
nine metrics, and BD-rate is the Bjøntegaard integral on the $\log$-bitrate axis; the exact
competitor models, bitrate sources, and reproduction commands are documented in
Appendix~\ref{app:competitors} (Table~\ref{tab:recipes}). Our model, training, and evaluation code
(the nine-metric scorer and the held-out ArcFace/MagFace/CurricularFace evaluation), the pretraining
and identity-finetuning configurations, and the five pretrained checkpoints (each with a SHA-256
manifest) will be released at \url{https://github.com/JooyoungLeeETRI/IdentiCodec}, together with the
figure-plotting scripts and the per-grid-cell configurations.

\section*{Ethics Statement}
Face-identity reconstruction is inherently dual-use. The ability to preserve recognizable identity
at extreme-low bitrate benefits bandwidth-constrained telepresence, archival, and accessibility,
but the same fidelity could aid surveillance or, if misapplied to a generative decoder, the
synthesis of misleading imagery. Our method restores the identity of the \emph{source} subject
being compressed rather than impersonating others, and it adds no identity side channel; still, we
note that any high-fidelity face codec carries misuse risk and should be deployed with consent and
provenance safeguards. All experiments use the publicly released FFHQ and CelebA-HQ datasets under
their respective licenses, and we report identity on recognition networks disjoint from the one
used in training to avoid overstating the effect.

\section*{Acknowledgments}
This work was supported by an internal fund/grant of the Electronics and Telecommunications
Research Institute (ETRI) [26YC1100, Development of fundamental technology for next-generation
media coding and transmission standards].

% ---- bibliography -------------------------------------------------------
\bibliography{references}
\bibliographystyle{iclr2026_conference}

% =========================================================================
\appendix
\section{Codec architecture}
\label{app:arch}
\begin{figure}[t]
\centering
\includegraphics[width=\textwidth]{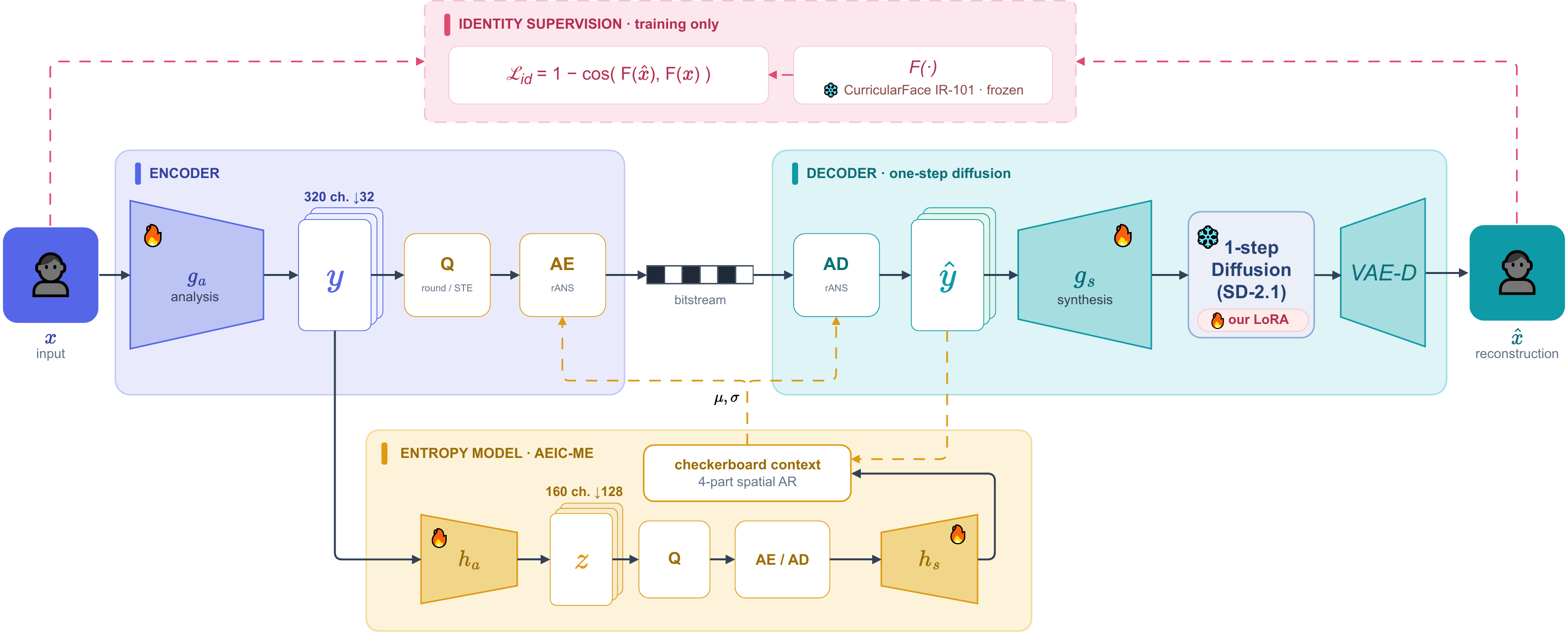}
\caption{\textbf{Base codec architecture.} Lightweight encoder $g_a$ and AEIC-ME entropy model
(hyper-prior $+$ checkerboard context $+$ rANS) produce the bitstream; a one-step diffusion decoder
(\rev{SD-2.1 UNet}, frozen with a trained LoRA; pruned SD-VAE ``halfDecoder'')
reconstructs $\vxh$. The snowflake marks the frozen diffusion backbone (only its LoRA is
trained). The identity supervision (dashed, red) is
training-only: the cached embedding $\Ftr(\vx)$ and the loss $\idgt$ touch neither the bitstream nor
inference.}
\label{fig:arch}
\end{figure}

For self-containedness we detail our base codec. The encoder and
entropy path follow the AEIC~\citep{zhang2025ultra} framework; \rev{specialising a one-step
diffusion decoder for compression} -- \rev{by training an adapter on it jointly with the encoder
and entropy model, the backbone itself frozen} -- is part of this work
(Sec.~\ref{sec:method-base}). On top of this base, the paper's focus is the training-time
identity loss $\idgt$, which touches neither the bitstream nor the
inference path. Fig.~\ref{fig:arch} diagrams the full pipeline.

\textbf{Encoder.} A lightweight analysis transform $g_a$ maps the $512^2$ input face $\vx$ to a
compact latent $\vy$, downsampling by $\times32$ to a $320$-channel feature map. There is no
diffusion or heavy computation on the encoder side; the asymmetry (cheap encoder, strong decoder)
is what makes the codec practical at extreme-low rate.

\textbf{Entropy model (AEIC-ME~\citep{zhang2025ultra}).} The latent is quantized (rounding, with a straight-through
estimator \citep{bengio2013ste} for gradients) and coded under a learned prior: a hyper-prior ($h_a\!\to z\,(160\text{
ch})\!\to h_s$) predicts per-element mean and scale, and a four-part checkerboard context model \citep{he2021checkerboard} adds
spatial autoregression, so each symbol is coded conditioned on already-decoded neighbors. An rANS~\citep{duda2013rans}
range coder with $16$-bit CDFs turns the symbols into the bitstream whose length is the rate $R$.

\textbf{Decoder (one-step diffusion).} The bitstream is entropy-decoded back to $\hat{\vy}$, and a
synthesis transform $g_s$ produces the decoder latent $\vlT$ together with a residual. The latent is
refined by a Stable-Diffusion-2.1 UNet \citep{rombach2022ldm} whose time-conditioning and
cross-attention are removed, so a \emph{single} forward pass -- not an iterative sampling loop --
replaces the usual diffusion process. \rev{This choice of backbone follows
OSDFace~\citep{wang2025osdface}, which showed that a Stable-Diffusion-2.1 UNet supports one-step
face generation; the models reported here load the public Stable-Diffusion-2.1 weights and do
\emph{not} include the OSDFace adapter (Table~\ref{tab:osdstack}).} The refined latent plus residual is mapped to the reconstruction
$\vxh$ by a pruned Stable-Diffusion VAE decoder (``halfDecoder''). At inference the model is fully
deterministic and identity-free: no recognition network is involved.

\textbf{What is trained.} \rev{The Stable-Diffusion backbone and the VAE are \emph{frozen}}; we train only a low-rank adapter on the UNet together with
its input/output convolutions, plus the encoder and entropy model. The training objective is given
in Appendix~\ref{app:grid} (Eq.~\ref{eq:objective}).

\rev{\textbf{Stacking the OSDFace adapter.} We also evaluated the configuration that loads the
public OSDFace LoRA on top of this backbone and trains our compression adapter above it, with every
other condition held fixed (same pretraining budget, same $30$k-step recipe, same data). It gives no
measurable identity benefit (Table~\ref{tab:osdstack}), so the reported models use the
Stable-Diffusion-2.1 backbone alone. The differences are at most $0.004$ in identity and
$0.02$\,dB in PSNR. At this same operating point and bitrate the identity loss itself raises
held-out ArcFace by $+0.066$ over the $\lambda_{\mathrm{id}}{=}0$ anchor (rate-matched as in
Table~\ref{tab:isobpp}), so stacking the prior moves identity by roughly a twentieth of what the
loss does --- the identity gain we report does not come from an interaction with an
identity-supervised prior.}

\begin{table}[t]
\centering
\caption{\textbf{\rev{Stacking the OSDFace adapter gives no identity gain}}
\rev{($\lambda_{\mathrm{rate}}{=}8$, FFHQ-$3500$, measured rANS bitstreams). The two
configurations carry the same identity loss ($\lambda_{\mathrm{id}}{=}0.05$) and agree in bitrate
to $0.13\%$, so they are compared directly with no interpolation.
Identity is scored with the held-out networks (ArcFace/MagFace).}}
\label{tab:osdstack}
\small
\setlength{\tabcolsep}{5pt}
\begin{tabular}{@{}lcccccc@{}}
\toprule
Decoder & bpp & ArcFace & MagFace & PSNR & LPIPS & CleanFID \\
\midrule
As reported (SD-2.1 only) & $0.01442$ & $0.821$ & $0.857$ & $25.17$ & $0.129$ & $5.51$ \\
$+$ OSDFace LoRA stacked & $0.01444$ & $0.824$ & $0.859$ & $25.19$ & $0.128$ & $5.40$ \\
\midrule
Difference & $+0.1\%$ & $+0.004$ & $+0.002$ & $+0.02$ & $-0.001$ & $-0.11$ \\
\bottomrule
\end{tabular}
\end{table}

\textbf{Identity supervision (training only).} The identity term compares the reconstruction and the
source in the embedding space of the frozen training network $\Ftr$ (CurricularFace~\citep{huang2020curricularface} IR-101), which
is fed a $112\times112$ aligned crop. To avoid a second recognition pass per step we precompute and
cache the ground-truth embedding $\Ftr(\vx)$ offline, so the only added cost at training time is one
embedding pass on $\vxh$. This branch exists solely during training and is absent at inference.

\section{Training details and full configuration grid}
\label{app:grid}
This appendix collects the setup details behind Sec.~\ref{sec:exp-setup}.

\textbf{Data.} The FFHQ split is a seeded $95/5$ shuffle of its $70$k aligned faces
into $66{,}500$ training and $3{,}500$ held-out test images (the same split for
pretraining and finetuning). The CelebA-HQ cross-dataset test set is deterministic:
all $2{,}000$ official validation images plus the first $824$ training images,
matching the official test-partition size ($2{,}824$); none of it is seen in training.

\textbf{Identity-network input.} The identity network $\Ftr$ takes RGB in $[-1,1]$ and
outputs a $512$-dimensional unit-norm embedding. Since faces are FFHQ-aligned we feed
it a fixed center crop ($0.75$) resized to $112\times112$ rather than running a
detector, and precompute and cache $\Ftr(\vx)$ for the whole dataset, so each training
step costs only one extra embedding pass on $\vxh$.

\textbf{Objective.} Finetuning optimizes a standard rate--distortion objective with our identity
term as the only addition:
\begin{equation}
\begin{aligned}
\mathcal{L} &= \mathcal{L}_{\mathrm{base}} + \lambda_{\mathrm{id}}\,\idgt, \\
\mathcal{L}_{\mathrm{base}} &= \lambda_{\mathrm{rate}}\,R + 2.0\,\ell_2 + 1.0\,\mathrm{DISTS}
+ 0.1\,\mathrm{CLIP} + 0.1\,\mathrm{GAN}_{\mathrm{DINOv3}}.
\end{aligned}
\label{eq:objective}
\end{equation}
$\mathcal{L}_{\mathrm{base}}$ is a weighted sum of the entropy-model rate $R$, a pixel $\ell_2$
term, two perceptual terms (DISTS~\citep{ding2022dists} and a CLIP~\citep{radford2021clip} feature
distance), and a vision-aided GAN term with a DINOv3~\citep{simeoni2025dinov3} discriminator that
keeps reconstructions sharp and on the natural-face manifold; $\lambda_{\mathrm{rate}}$ selects the
operating point.

\textbf{Two-stage training.} Every model is produced in two stages. \emph{(i)~Pretraining}
trains the base codec --- the encoder, the entropy model, and a UNet LoRA (rank $32$) with its
input/output convolutions, \rev{while the Stable-Diffusion backbone and the VAE stay frozen} --- for $300$k steps on the FFHQ training split under a rate--distortion
objective $\lambda_{\mathrm{rate}}R + 2\,\ell_2 + \mathrm{LPIPS} + 0.1\,\mathrm{CLIP}$ (fixed
$\lambda_{\mathrm{rate}}{=}0.8$, effective batch $8$, learning rate $1{\times}10^{-4}$). It uses
\emph{no} adversarial or identity term, so it is entirely identity-agnostic and is the single
checkpoint shared by all operating points. \emph{(ii)~Finetuning} then continues this one
checkpoint for $30$k steps at each of the $20$ grid cells under the deployment objective
(Eq.~\ref{eq:objective}): it swaps LPIPS for DISTS, adds the vision-aided (DINOv3) adversarial term,
ramps $\lambda_{\mathrm{rate}}$ to its target ($\{2,4,8,16,32\}$), and --- for identity models ---
adds $\lambda_{\mathrm{id}}\idgt$, at effective batch $32$ with the staged learning-rate decay of
Table~\ref{tab:hparams}. The identity loss therefore enters \emph{only} in finetuning, and
$\lambda_{\mathrm{id}}{=}0$ reproduces the base codec and is the anchor.

\textbf{Hyperparameters.} Table~\ref{tab:hparams} lists the training hyperparameters shared by every model in
the grid (and by the identity-specificity controls of Test~3, Sec.~\ref{sec:mechanism});
only $\lambda_{\mathrm{rate}}$ and $\lambda_{\mathrm{id}}$ vary between models.

\begin{table}[t]
\centering
\caption{\textbf{Training hyperparameters}, shared by all $20$ grid models; only the
loss weights $\lambda_{\mathrm{rate}}$ and $\lambda_{\mathrm{id}}$ differ between models.}
\label{tab:hparams}
\small
\setlength{\tabcolsep}{6pt}
\begin{tabular}{@{}lp{8.6cm}@{}}
\toprule
Initialization & base codec pretrained for $300$k steps on the same FFHQ training split \\
Optimizer & AdamW, initial learning rate $5\times10^{-5}$ \\
LR schedule & staged decay to $2\times10^{-5}$ / $1\times10^{-5}$ / $5\times10^{-6}$ /
$1\times10^{-6}$ at $10$k / $25$k / $28$k / $29$k steps \\
Discriminator & vision-aided GAN (DINOv3 backbone), AdamW, learning rate $2\times10^{-5}$ \\
Steps / batch & $30$k steps; effective batch $32$ ($4$ per GPU $\times$ $2$ GPUs
$\times$ $4$-step gradient accumulation) \\
Input & FFHQ-aligned $512^2$ crops \\
Trained parameters & encoder $+$ entropy model (dense); UNet LoRA rank $32$ $+$ UNet
input/output convolutions \\
Gradient clipping & max-norm $0.1$ \\
Rate weight & $\lambda_{\mathrm{rate}}$ ramped to its target over the first $1{,}000$ steps \\
Hardware & $2\times$ A100 ($80$\,GB); $\approx\!1.4$ days per operating point \\
\bottomrule
\end{tabular}
\end{table}

Table~\ref{tab:grid} lists every model behind the body results: the full
$\lambda_{\mathrm{rate}}\times\lambda_{\mathrm{id}}$ grid of Sec.~\ref{sec:exp-setup},
with the operating point (bpp) and all nine quality metrics per model. Reading down each rate
block, raising $\lambda_{\mathrm{id}}$ lifts all three identity scores and \rev{leaves the
distortion, perceptual and distributional metrics within a few thousandths --- usually slightly
better, occasionally slightly worse (patch-FID at $\lambda_{\mathrm{rate}}{=}4$)}, at a bpp premium that
grows with the weight -- the
per-cell view of the near-free lunch summarized by Table~\ref{tab:bdrate} and the identity
sweep of Table~\ref{tab:ablation}.

\begin{table}[t]
\centering
\caption{\textbf{Full configuration grid: per-model metrics on the FFHQ test split
($3{,}500$ images).} Rows are grouped by identity weight $\lambda_{\mathrm{id}}$
(top block $=$ the anchor, $\lambda_{\mathrm{id}}{=}0$); within each block, rate weight
$\lambda_{\mathrm{rate}}$ runs $32\!\to\!2$ (low to high bitrate). ArcFace and MagFace
are the held-out identity networks; CurricularFace ($\Ftr$) is the training network,
listed for reference only. pFID and cFID denote patch-FID and clean-FID,
respectively. $\uparrow$/$\downarrow$ mark whether higher or lower is
better.}
\label{tab:grid}
\footnotesize
\setlength{\tabcolsep}{3.5pt}
\vspace{4pt}
\begin{tabular}{@{}rcccccccccc@{}}
\toprule
& & \multicolumn{3}{c}{Identity (cosine sim.)} & \multicolumn{2}{c}{Distortion} & \multicolumn{2}{c}{Perceptual} & \multicolumn{2}{c}{Distribution} \\
\cmidrule(lr){3-5}\cmidrule(lr){6-7}\cmidrule(lr){8-9}\cmidrule(lr){10-11}
$\lambda_{\mathrm{rate}}$ & bpp & ArcFace$\uparrow$ & MagFace$\uparrow$ & Curr.$\uparrow$ & PSNR$\uparrow$ & MS-SSIM$\uparrow$ & LPIPS$\downarrow$ & DISTS$\downarrow$ & pFID$\downarrow$ & cFID$\downarrow$ \\
\midrule
\multicolumn{11}{@{}l}{\textit{$\lambda_{\mathrm{id}}=0$ (the anchor, no identity loss)}}\\
$32$ & $0.0041$ & $0.435$ & $0.454$ & $0.400$ & $22.03$ & $0.750$ & $0.228$ & $0.129$ & $2.89$ & $9.07$ \\
$16$ & $0.0074$ & $0.589$ & $0.614$ & $0.568$ & $23.50$ & $0.802$ & $0.173$ & $0.109$ & $2.16$ & $6.99$ \\
$8$ & $0.0132$ & $0.736$ & $0.764$ & $0.729$ & $25.00$ & $0.849$ & $0.132$ & $0.093$ & $1.75$ & $5.62$ \\
$4$ & $0.0225$ & $0.843$ & $0.870$ & $0.848$ & $26.30$ & $0.887$ & $0.101$ & $0.079$ & $1.48$ & $4.45$ \\
$2$ & $0.0340$ & $0.898$ & $0.922$ & $0.908$ & $27.19$ & $0.910$ & $0.082$ & $0.070$ & $1.34$ & $3.75$ \\
\midrule
\multicolumn{11}{@{}l}{\textit{$\lambda_{\mathrm{id}}=0.05$ (default)}}\\
$32$ & $0.0045$ & $0.586$ & $0.623$ & $0.578$ & $22.21$ & $0.762$ & $0.221$ & $0.126$ & $2.68$ & $8.78$ \\
$16$ & $0.0082$ & $0.725$ & $0.763$ & $0.730$ & $23.69$ & $0.812$ & $0.169$ & $0.108$ & $2.09$ & $6.88$ \\
$8$ & $0.0144$ & $0.821$ & $0.857$ & $0.833$ & $25.17$ & $0.856$ & $0.129$ & $0.092$ & $1.71$ & $5.51$ \\
$4$ & $0.0237$ & $0.882$ & $0.909$ & $0.894$ & $26.42$ & $0.891$ & $0.099$ & $0.079$ & $1.49$ & $4.43$ \\
$2$ & $0.0351$ & $0.914$ & $0.938$ & $0.927$ & $27.26$ & $0.912$ & $0.081$ & $0.069$ & $1.33$ & $3.71$ \\
\midrule
\multicolumn{11}{@{}l}{\textit{$\lambda_{\mathrm{id}}=0.1$}}\\
$32$ & $0.0050$ & $0.668$ & $0.711$ & $0.674$ & $22.32$ & $0.769$ & $0.216$ & $0.125$ & $2.59$ & $8.79$ \\
$16$ & $0.0088$ & $0.777$ & $0.818$ & $0.790$ & $23.79$ & $0.816$ & $0.167$ & $0.107$ & $2.05$ & $6.82$ \\
$8$ & $0.0151$ & $0.850$ & $0.885$ & $0.866$ & $25.27$ & $0.860$ & $0.127$ & $0.091$ & $1.70$ & $5.47$ \\
$4$ & $0.0245$ & $0.895$ & $0.923$ & $0.911$ & $26.48$ & $0.893$ & $0.098$ & $0.078$ & $1.46$ & $4.39$ \\
$2$ & $0.0359$ & $0.921$ & $0.945$ & $0.936$ & $27.31$ & $0.914$ & $0.081$ & $0.069$ & $1.33$ & $3.70$ \\
\midrule
\multicolumn{11}{@{}l}{\textit{$\lambda_{\mathrm{id}}=0.2$}}\\
$32$ & $0.0056$ & $0.741$ & $0.788$ & $0.760$ & $22.41$ & $0.775$ & $0.214$ & $0.124$ & $2.61$ & $8.67$ \\
$16$ & $0.0097$ & $0.823$ & $0.865$ & $0.844$ & $23.89$ & $0.822$ & $0.164$ & $0.106$ & $2.04$ & $6.85$ \\
$8$ & $0.0160$ & $0.876$ & $0.909$ & $0.895$ & $25.33$ & $0.863$ & $0.126$ & $0.091$ & $1.70$ & $5.40$ \\
$4$ & $0.0256$ & $0.909$ & $0.937$ & $0.928$ & $26.55$ & $0.896$ & $0.097$ & $0.078$ & $1.48$ & $4.33$ \\
$2$ & $0.0371$ & $0.928$ & $0.952$ & $0.945$ & $27.36$ & $0.915$ & $0.080$ & $0.069$ & $1.33$ & $3.64$ \\
\bottomrule
\end{tabular}
\end{table}

\section{Mechanism details}
\label{app:mech}
This appendix reports the full numbers behind the three mechanism tests of
Sec.~\ref{sec:mechanism}: the complete per-part spatial breakdown, the band-by-band
frequency numbers, a robustness check across the three recognition networks, and the
identity--distribution decoupling behind the corollary of the Synthesis
(Sec.~\ref{sec:mechanism}). All measurements use the same $\lambda_{\mathrm{rate}}{=}32$,
$\lambda_{\mathrm{id}}{=}0.1$ cell against its iso-$\lambda_{\mathrm{rate}}$ anchor
counterpart, on the $3{,}500$-image FFHQ test split, with the change reported as
id\,$-$\,anchor.

\begin{figure}[t]
\centering
\includegraphics[width=\textwidth]{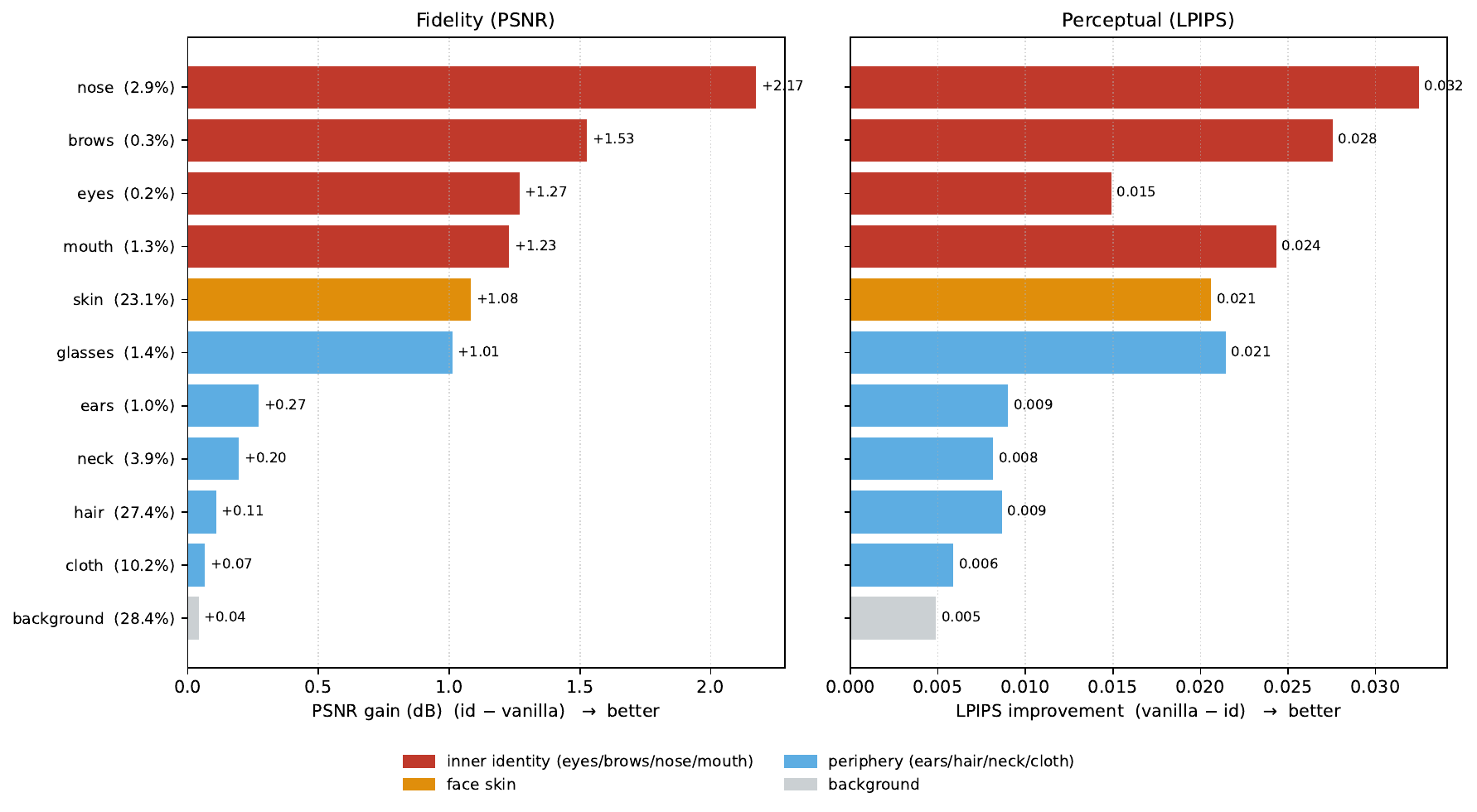}
\caption{\textbf{Per-region attribution} ($\lambda_{\mathrm{rate}}{=}32$, $\lambda_{\mathrm{id}}{=}0.1$; FFHQ-3500,
iso-$\lambda_{\mathrm{rate}}$; detail for Test~1, spatial attribution).
Per-region PSNR gain (left) and LPIPS improvement (right), ordered by PSNR gain.}
\label{fig:region}
\end{figure}

\textbf{Full per-part spatial breakdown.} The four-super-region summary is in the body
(Table~\ref{tab:superregion}); Fig.~\ref{fig:region} resolves it into all $16$ semantic parts
individually. Within the inner-identity group the nose gains $+2.17$\,dB, the upper lip
$+1.93$\,dB, and the brows $\sim\!+1.5$\,dB, while the periphery (ears/hair/hat) and background
barely move.

\begin{figure}[t]
\centering
\includegraphics[width=1.0\textwidth, trim=0 0 0 42, clip]{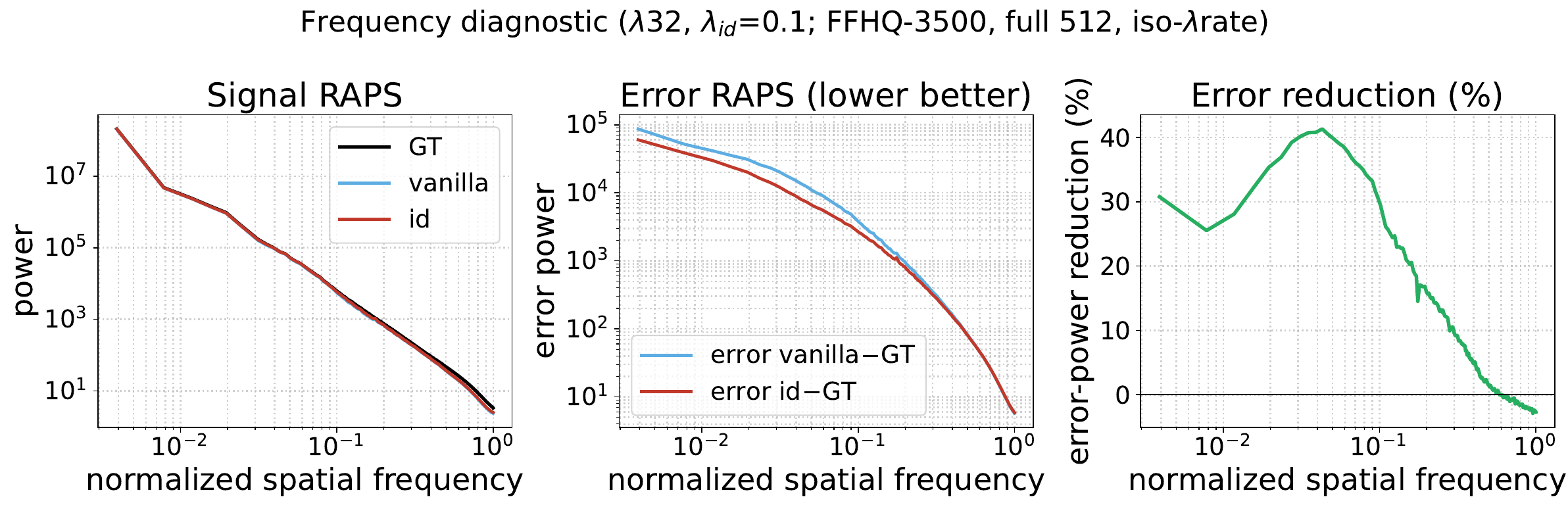}
\vspace{-0.2cm}
\caption{\textbf{Frequency analysis} ($\lambda_{\mathrm{rate}}{=}32$, $\lambda_{\mathrm{id}}{=}0.1$; FFHQ-3500, $512^2$,
iso-$\lambda_{\mathrm{rate}}$). Signal and error radially-averaged power spectra (RAPS), as labeled in the panels.}
\label{fig:freq}
\vspace{-0.2cm}
\end{figure}

\textbf{Frequency analysis: spectra and full numbers.} Fig.~\ref{fig:freq} plots the
radially-averaged signal and error power spectra behind Test~2 (frequency analysis),
and Table~\ref{tab:freq} gives the band-by-band figures. The signal columns show that the
identity loss \emph{does} synthesize slightly more high-frequency signal energy ($71.9\%\!\to\!74.3\%$
of the ground truth's), but this added high frequency is not source-aligned: it leaves the
high-frequency error essentially unchanged ($+0.4\%$; only $7.7\%$ of the total error anyway).
High-frequency synthesis is thus present but not the driver of the gain --- consistent with the
low/mid-frequency structural correction reported in the main text.

\begin{table}[t]
\centering
\caption{\textbf{Frequency-band analysis} ($\lambda_{\mathrm{rate}}{=}32$, $\lambda_{\mathrm{id}}{=}0.1$;
FFHQ-3500, iso-$\lambda_{\mathrm{rate}}$). Left: recovered signal power as a percentage
of the ground-truth band power. Right: the id-vs-anchor change in reconstruction-error band
power (negative $=$ error reduced).}
\label{tab:freq}
\small
\setlength{\tabcolsep}{6pt}
\begin{tabular}{@{}lccc@{}}
\toprule
& \multicolumn{2}{c}{Signal (\% of GT band)} & Error change \\
\cmidrule(lr){2-3}\cmidrule(lr){4-4}
Band (norm.\ freq.) & $\lambda_{\mathrm{id}}{=}0$ & Id & (id vs.\ anchor) \\
\midrule
Low ($0$--$0.1$) & $98.7\%$ & $99.0\%$ & $-36.2\%$ \\
Mid ($0.1$--$0.5$) & $85.6\%$ & $89.5\%$ & $-15.7\%$ \\
High ($0.5$--$1.0$) & $71.9\%$ & $74.3\%$ & $+0.4\%$ \\
\midrule
Total & -- & -- & $-23.6\%$ \\
\bottomrule
\end{tabular}
\end{table}

\begin{figure}[t]
\centering
\includegraphics[width=1.0\textwidth]{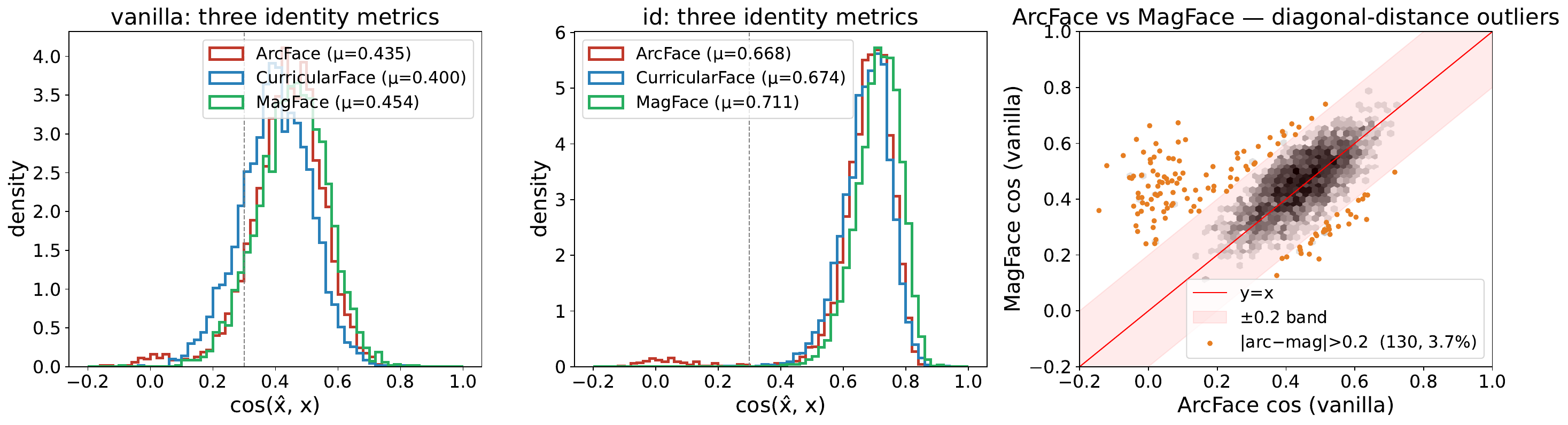}
\caption{\textbf{Per-image identity-metric distributions across the three recognition
networks} ($\lambda_{\mathrm{rate}}{=}32$ cell, FFHQ test): the training-side CurricularFace and the two held-out nets,
ArcFace/MagFace. Robustness check for the distribution analysis (ArcFace
detector-alignment outliers).}
\label{fig:idhist}
\end{figure}

\textbf{Robustness across recognition networks.} The reported identity number is the mean
over the two held-out networks (ArcFace~\citep{deng2019arcface}, MagFace~\citep{meng2021magface}), so no single net drives it.
Fig.~\ref{fig:idhist} plots the per-image similarity distributions for all three nets.
The mean gain is consistent across them (ArcFace $0.435\!\to\!0.668$, MagFace
$0.454\!\to\!0.711$, CurricularFace~\citep{huang2020curricularface} $0.400\!\to\!0.674$). ArcFace carries a heavier low
tail -- $10.5\%$ of the anchor's reconstructions fall below $0.3$ versus $8.7\%$ for MagFace, a residue
of its stricter detector alignment on cropped faces -- yet the identity loss shrinks that
tail sharply (to $2.4\%$), and the two held-out nets agree on the direction and magnitude
of the improvement throughout. Averaging the two therefore reflects a genuine,
net-independent recovery rather than an artifact of one embedding's outlier behavior.
As a further check with a different margin family, a held-out recognizer trained with the
additive \emph{cosine} margin, CosFace~\citep{wang2018cosface} (the official InsightFace
\texttt{glint360k\_cosface\_r100}), shows the same rate-dependent trend
(Table~\ref{tab:cosface}): the gain is largest at the lowest rate ($+0.165$) and tapers to
$+0.018$ at the highest (mean $+0.096$), tracking ArcFace and MagFace rate by rate; we report
it here as corroboration and do \emph{not} fold it into the reported identity mean. One
caveat remains: all of these held-out networks are, like $\Ftr$, margin-trained CNN recognizers on
similar face corpora, so they are held out from \emph{training} but not architecturally
unrelated; confirmation on a structurally different judge (e.g.\ a human verification study)
is a natural complement we leave to future work.

\begin{table}[t]
\centering
\caption{\textbf{A further held-out recognizer, CosFace, shows the same near-free trend}
(FFHQ, official \texttt{glint360k\_cosface\_r100}; the five operating points of
Table~\ref{tab:grid}, $\lambda_{\mathrm{rate}}{=}32\!\to\!2$, $\approx\!0.004$--$0.035$\,bpp).
$\Delta$ is id-on minus id-off. CosFace tracks the two reported held-out networks rate by rate;
it is \emph{not} folded into the reported identity mean.}
\label{tab:cosface}
\small
\begin{tabular}{lrrr}
\toprule
$\lambda_{\mathrm{rate}}$ & id-off & id-on & $\Delta$ \\
\midrule
32 & 0.412 & 0.577 & $+0.165$ \\
16 & 0.571 & 0.725 & $+0.154$ \\
 8 & 0.729 & 0.829 & $+0.101$ \\
 4 & 0.847 & 0.891 & $+0.044$ \\
 2 & 0.908 & 0.926 & $+0.018$ \\
\midrule
\multicolumn{3}{l}{mean $\Delta$} & $+0.096$ \\
\bottomrule
\end{tabular}
\end{table}

\begin{figure}[t]
\centering
\includegraphics[width=\textwidth, trim=0 0 0 0, clip]{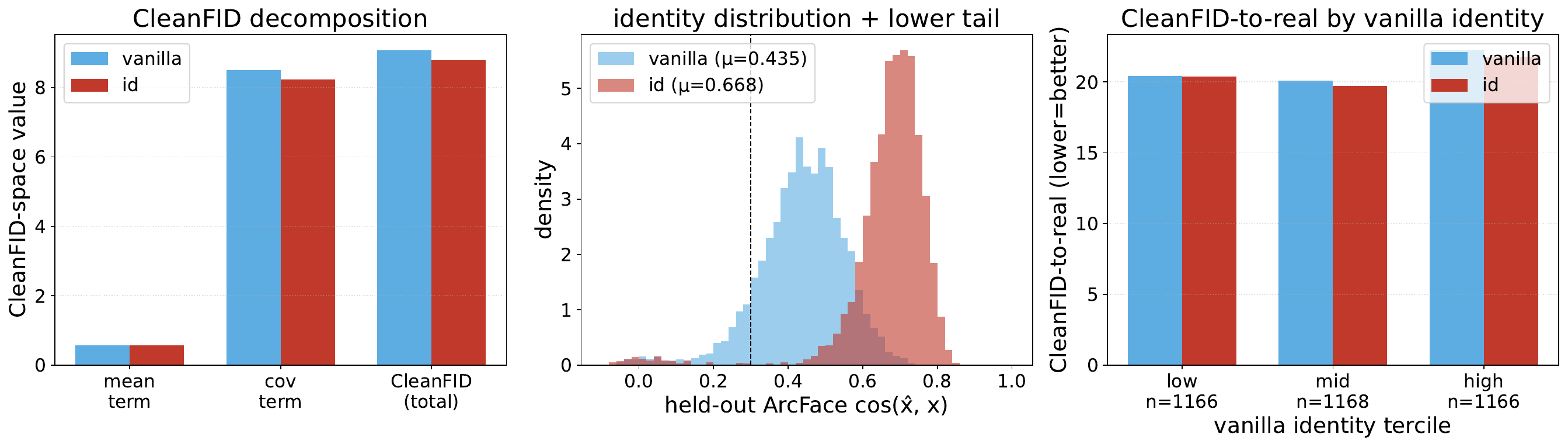}
\caption{\textbf{Distribution decomposition} ($\lambda_{\mathrm{rate}}{=}32$, $\lambda_{\mathrm{id}}{=}0.1$; FFHQ-3500,
iso-$\lambda_{\mathrm{rate}}$; detail for the Synthesis corollary, Sec.~\ref{sec:mechanism}).
CleanFID mean/covariance split, the identity-similarity distribution, and CleanFID-to-real
by identity tercile. Identity improves dramatically yet CleanFID moves far less, and its small
change is entirely covariance and not concentrated in the low-identity tercile: CleanFID
greatly under-registers identity, so distribution anchoring is not the mechanism.}
\label{fig:dist}
\end{figure}

\textbf{Identity--distribution decoupling (detail for the Synthesis corollary,
Sec.~\ref{sec:mechanism}).} Consistent with a structure-driven account, the
distributional response is roughly an \emph{order of magnitude} smaller than the identity
gain ($50.9\%$ identity BD-rate vs.\ within-$5\%$ distributional BD-rate) and, in the decomposition (Fig.~\ref{fig:dist}), is entirely covariance and not
concentrated where identity improved most -- the signature of an emergent by-product, not a
targeted anchoring. A drifted anchor output is, after all, already a ``confident wrong
person,'' so most of the identity fix
\emph{repositions} it \emph{within} an already-realistic manifold: large in identity, faint in
set-level distribution. The same disproportion is why identity needs a dedicated objective:
distributional metrics greatly under-register it.

\textbf{Reproduction at the $\lambda_{\mathrm{id}}{=}0.05$ default, and a rate-matched control.}
The body isolates the mechanism at $\lambda_{\mathrm{id}}{=}0.1$ for visibility; here we confirm that
none of the three tests depends on that choice and that the gain is not an artifact of the extra rate
the loss spends. \emph{(i)~The $\lambda_{\mathrm{id}}{=}0.05$ default reproduces every test.} Test~1: the
per-super-region improvement keeps the same monotone gradient ordered by identity content --- inner
identity $+1.01$\,dB\,/\,$-0.019$ LPIPS~\citep{zhang2018lpips}, face skin $+0.66$\,/\,$-0.013$, periphery
$+0.07$\,/\,$-0.0045$, background $+0.05$\,/\,$-0.0035$ --- smaller in magnitude than at
$\lambda_{\mathrm{id}}{=}0.1$ (the lighter weight), but with the identical ordering. Test~2: the error
reduction is again low/mid-frequency ($-24.5\%$ low, $-9.5\%$ mid) versus a slight high-frequency
increase ($+0.7\%$). Test~3: retraining the two controls at $\lambda_{\mathrm{id}}{=}0.05$ reproduces the
collapse --- against the anchor's held-out identity ($0.435$/$0.454$/$0.400$ for
ArcFace~\citep{deng2019arcface}/MagFace~\citep{meng2021magface}/CurricularFace~\citep{huang2020curricularface}),
the correct-target loss lifts identity to $0.586$/$0.623$/$0.578$ while \emph{shuffle} ($\Delta{-}0.014$
over ArcFace/MagFace) and \emph{random} ($\Delta{+}0.001$) both fall back to the anchor.

\emph{(ii)~The gain survives a rate-matched comparison.} At a fixed $\lambda_{\mathrm{rate}}$ the identity
loss lands at a slightly higher bitrate than its $\lambda_{\mathrm{id}}{=}0$ anchor ($0.0041\to0.0045$\,bpp
at $\lambda_{\mathrm{id}}{=}0.05$; $\to0.0050$ at $\lambda_{\mathrm{id}}{=}0.1$). To remove that confound we
interpolate the anchor's own rate--identity curve to
the identity-loss model's exact bitrate and compare there (Table~\ref{tab:isobpp}). Because the anchor
curve is nearly flat at this extreme-low-rate end, the $+10$--$22\%$ extra rate buys it only a small
identity rise, so a large rate-matched gain remains at both weights (\rev{$+0.12$ at
$\lambda_{\mathrm{id}}{=}0.05$, $+0.18$ at $\lambda_{\mathrm{id}}{=}0.1$ on ArcFace); the extra rate
accounts for $17$--$23\%$ of the raw improvement --- more than three quarters of the gain is not
explained by the extra bits}. The near-free identity gain is therefore a
structural-alignment effect, not a bitrate effect.

\begin{table}[t]
\centering
\caption{\textbf{Rate-matched (iso-bpp) identity control} ($\lambda_{\mathrm{rate}}{=}32$; FFHQ-3500).
The $\lambda_{\mathrm{id}}{=}0$ anchor is interpolated along its own rate--identity curve to the
identity-loss model's bitrate (``Anchor @ bpp''), isolating the gain attributable to the identity loss
rather than to the extra rate. \rev{The interpolation is the monotone PCHIP convention used for every
BD-rate in this paper.} ``Raw gain'' is against the iso-$\lambda_{\mathrm{rate}}$ anchor (the
$\lambda_{\mathrm{rate}}{=}32$ $\lambda_{\mathrm{id}}{=}0$ point, $0.435$/$0.454$/$0.400$, as used in the
body); ``Iso-bpp gain'' is against the rate-matched ``Anchor @ bpp''. Held-out ArcFace/MagFace and
training-side CurricularFace shown. \rev{``Held-out mean'' is the average of ArcFace and MagFace ---
the \emph{Identity} metric used in Table~\ref{tab:bdrate} and Table~\ref{tab:ablation}; CurricularFace
is the training network and is reported for reference only.} \rev{The last block is the matched
non-identity control of Sec.~\ref{sec:mechanism}: its small iso-$\lambda_{\mathrm{rate}}$ identity
rise is bought with extra bits ($+2.6$ to $+10.5\%$) and disappears once the rate is matched.}}
\label{tab:isobpp}
\small
\setlength{\tabcolsep}{6pt}
\begin{tabular}{@{}llcccc@{}}
\toprule
Weight (bpp) & Net & Anchor @ bpp & Id-on & Raw gain & Iso-bpp gain \\
\midrule
$\lambda_{\mathrm{id}}{=}0.05$ & ArcFace & \rev{$0.463$} & $0.586$ & $+0.151$ & \rev{$\mathbf{+0.123}$} \\
($0.0045$) & MagFace & \rev{$0.483$} & $0.623$ & $+0.169$ & \rev{$+0.139$} \\
 & CurricularFace & \rev{$0.430$} & $0.578$ & $+0.178$ & \rev{$+0.148$} \\
 & \rev{\textbf{Held-out mean}} & \rev{$0.473$} & \rev{$0.604$} & \rev{$+0.160$} & \rev{$\mathbf{+0.131}$} \\
\midrule
$\lambda_{\mathrm{id}}{=}0.1$ & ArcFace & \rev{$0.488$} & $0.668$ & $+0.233$ & \rev{$\mathbf{+0.180}$} \\
($0.0050$) & MagFace & \rev{$0.510$} & $0.711$ & $+0.257$ & \rev{$+0.202$} \\
 & CurricularFace & \rev{$0.458$} & $0.674$ & $+0.274$ & \rev{$+0.217$} \\
 & \rev{\textbf{Held-out mean}} & \rev{$0.499$} & \rev{$0.690$} & \rev{$+0.245$} & \rev{$\mathbf{+0.191}$} \\
\midrule
\rev{DINOv3 $w{=}0.05$} & \rev{Held-out mean} & \rev{$0.451$} & \rev{$0.453$} & \rev{$+0.008$} & \rev{$+0.001$} \\
\rev{DINOv3 $w{=}0.1$} & \rev{Held-out mean} & \rev{$0.459$} & \rev{$0.456$} & \rev{$+0.012$} & \rev{$-0.002$} \\
\rev{DINOv3 $w{=}0.2$} & \rev{Held-out mean} & \rev{$0.471$} & \rev{$0.464$} & \rev{$+0.019$} & \rev{$-0.007$} \\
\bottomrule
\end{tabular}
\end{table}

\begin{table}[t]
\centering
\caption{\textbf{\rev{Rate-matched (iso-bpp) cost on the non-identity axes}}
\rev{(FFHQ-$3500$). Each identity-loss model is compared with the $\lambda_{\mathrm{id}}{=}0$ anchor
interpolated to that model's own bitrate, under the same PCHIP convention as
Table~\ref{tab:isobpp}. $\Delta$Identity is the held-out mean (ArcFace, MagFace); a negative
$\Delta$PSNR and a positive $\Delta$LPIPS/$\Delta$DISTS/$\Delta$CleanFID are costs.
$\lambda_{\mathrm{rate}}{=}2$ is omitted: those models sit outside the anchor's measured rate range,
so the comparison would require extrapolation. All three identity weights are shown; at every weight
the cost shrinks as the rate grows.}}
\label{tab:isobpp-global}
\small
\setlength{\tabcolsep}{5pt}
\begin{tabular}{@{}llccccc@{}}
\toprule
$\lambda_{\mathrm{id}}$ & $\lambda_{\mathrm{rate}}$ & bpp & $\Delta$Identity & $\Delta$PSNR (dB) & $\Delta$LPIPS & $\Delta$CleanFID \\
\midrule
$0.05$ & $32$ & $0.00454$ & $+0.131$ & $-0.073$ & $+0.0039$ & $+0.130$ \\
 & $16$ & $0.00825$ & $+0.115$ & $-0.075$ & $+0.0040$ & $+0.164$ \\
 & $8$ & $0.01442$ & $+0.070$ & $-0.045$ & $+0.0024$ & $+0.086$ \\
 & $4$ & $0.02369$ & $+0.031$ & $\mathbf{+0.001}$ & $+0.0011$ & $+0.078$ \\
\midrule
$0.1$ & $32$ & $0.00501$ & $+0.191$ & $-0.200$ & $+0.0090$ & $+0.512$ \\
 & $16$ & $0.00877$ & $+0.152$ & $-0.143$ & $+0.0070$ & $+0.267$ \\
 & $8$ & $0.01511$ & $+0.088$ & $-0.071$ & $+0.0039$ & $+0.152$ \\
 & $4$ & $0.02446$ & $+0.040$ & $-0.011$ & $+0.0017$ & $+0.098$ \\
\midrule
$0.2$ & $32$ & $0.00556$ & $+0.238$ & $-0.369$ & $+0.0162$ & $+0.766$ \\
 & $16$ & $0.00967$ & $+0.173$ & $-0.293$ & $+0.0113$ & $+0.525$ \\
 & $8$ & $0.01599$ & $+0.101$ & $-0.143$ & $+0.0062$ & $+0.214$ \\
 & $4$ & $0.02556$ & $+0.047$ & $-0.035$ & $+0.0030$ & $+0.123$ \\
\bottomrule
\end{tabular}
\end{table}

\rev{Table~\ref{tab:isobpp-global} answers the matched-bitrate question for the non-identity axes.
At the default $\lambda_{\mathrm{id}}{=}0.05$ the cost is $0.07$\,dB PSNR and under $2\%$ relative on
LPIPS and CleanFID at $\lambda_{\mathrm{rate}}{=}32$; doubling the weight to $0.1$ roughly triples it
($4.3\%$ LPIPS, $6.2\%$ CleanFID), which is why $0.05$ is the default. The cost also shrinks as the
rate grows: by $\lambda_{\mathrm{rate}}{=}4$ --- the highest rate at which the anchor curve still
permits rate matching --- it is below $0.04$\,dB in PSNR and $3.3\%$ relative on the perceptual and
distributional axes, and at the default weight the PSNR difference changes sign. Within the rates we
measured, the trade-off therefore does not strengthen as the bitrate rises; we did not test rates
far above this range.}

\section{Transmitting identity: even a strong side channel is redundant}
\label{app:sideinfo}
Sec.~\ref{sec:method-noside} argues that transmitting the identity as side information is
redundant: it is the training \emph{objective}, not extra transmitted bits, that preserves
identity. Our first attempt used a \emph{weak} injector -- a global channel-wise FiLM
\citep{perez2018film} -- and there the learned identity rate $R_{\mathrm{id}}$ collapses
\emph{perfectly to $0.0$}: under $\idgt$-only training the transmitted code degenerates to an
input-independent constant ($\cos(\hat{\mathbf{i}}_i,\hat{\mathbf{i}}_j){=}1.0$ across $256$
distinct inputs) and the rate--distortion objective spends no bits on the channel at all. One
might dismiss this as the injector being too weak to exploit a code that a stronger, spatially
resolved conditioning path would use. This appendix answers that objection directly: we replace
the injector with the strongest one we would reasonably deploy, show the conclusion is unchanged,
and -- crucially -- quantify the tiny BD-rate movement against the compute the channel actually
costs.

\paragraph{A strong identity adapter.}
We transmit the identity through an entropy-coded transform coder -- an MLP analysis transform
maps the embedding $\Ftr(\vx)$ to a $128$-dimensional latent, which is scalar-quantized and
entropy-coded under a factorized-Gaussian prior at rate $R_{\mathrm{id}}$, and an MLP synthesis
transform reconstructs the code $\hat{\mathbf{i}}$ (renormalized to the unit sphere). We then
inject it with an image-prompt-adapter-style \emph{decoupled cross-attention} module: a small
tokenizer maps $\hat{\mathbf{i}}$ to $K{=}4$ conditioning tokens, and a \emph{zero-initialized}
cross-attention block (query $=$ U-Net features, key/value $=$ id tokens) is attached to
\emph{every one of the $16$} U-Net transformer blocks. Because the SD backbone's text
cross-attention is removed when it is repurposed as a one-step restoration decoder, this is a
freshly constructed, dedicated identity path -- not a revived text branch. Zero-initializing each
adapter's output projection makes the block start as the identity map, so it can only \emph{add}
conditioning on top of an already-working decoder and never degrades the base path: the
strongest, most favorable version of the side channel.

\paragraph{Two-phase protocol.}
So that the redundancy test runs against a channel that genuinely carries identity rather than a
strawman, we train in two phases. Phase 1 ($15$k steps) trains the full channel with two
auxiliary losses that make the transmitted code faithful and used,
$\Lidrec = 1-\cos(\hat{\mathbf{i}},\mathbf{i})$ and
$\Lidcon = 1-\cos(\Ftr(\vxh),\hat{\mathbf{i}})$ (with $\mathbf{i}=\Ftr(\vx)$ the cached true
embedding), building a channel with $\cos(\hat{\mathbf{i}},\mathbf{i})\!\approx\!0.44$. Phase 2
($20$k steps) then continues under $\idgt$ alone -- exactly the regime our shipped model uses --
letting the rate--distortion objective decide how many bits the channel deserves. We run this at
five operating points $\lambda_{\mathrm{rate}}\!\in\!\{2,4,8,16,32\}$ and evaluate inject-ON
reconstructions on the full $3{,}500$-image held-out FFHQ set, with practical (header-excluded,
rANS) bpp measured identically to the main curves so the adapter points land on the same axes as
the loss-only +id-loss frontier.

\begin{figure}[t]
\centering
\includegraphics[width=0.8\textwidth]{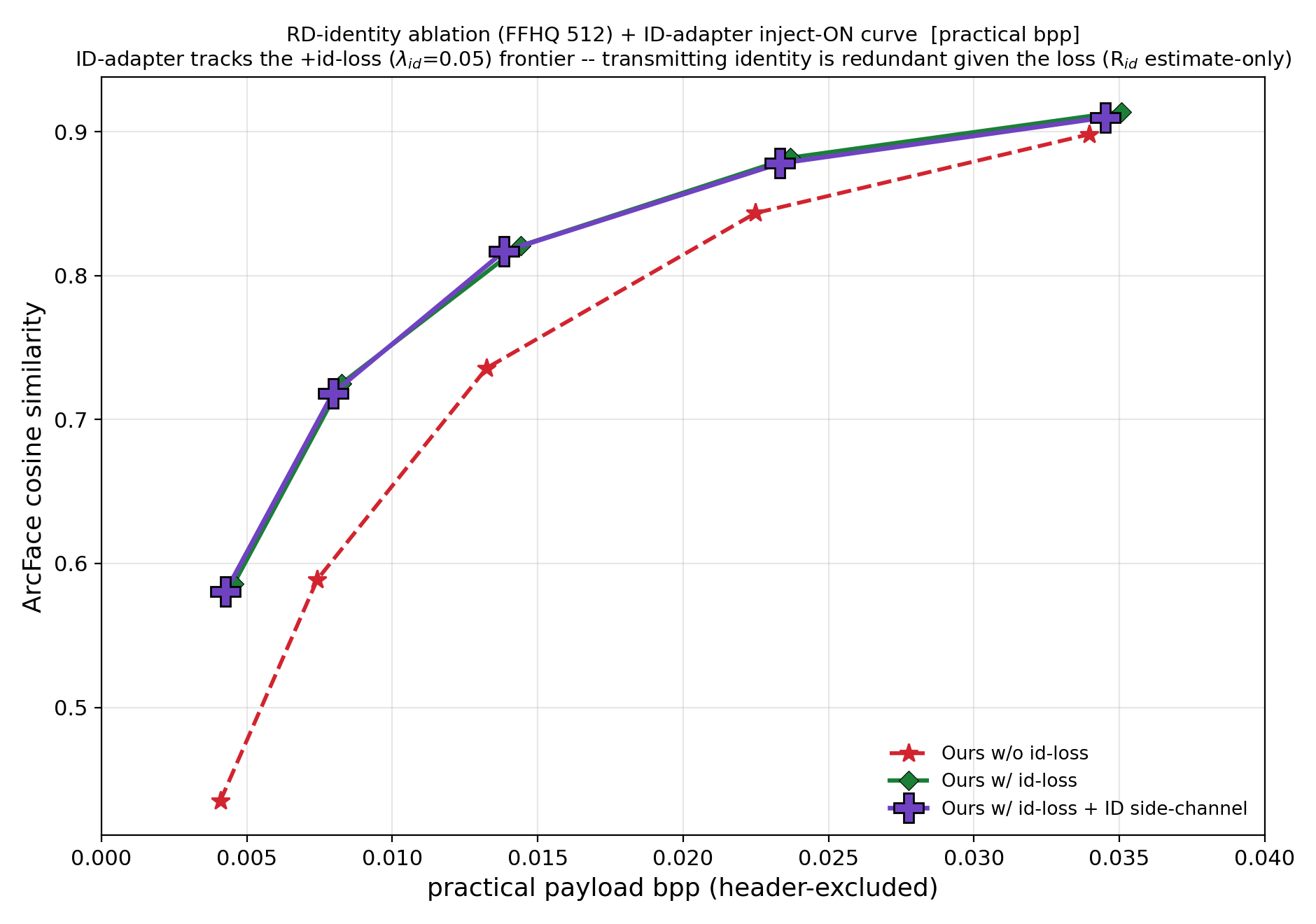}
\caption{\textbf{Transmitting the identity tracks the loss-only frontier.} ArcFace similarity
vs.\ practical bpp on the full $3{,}500$-image held-out FFHQ set. Red (\emph{Ours w/o id-loss}):
our anchor, $\lambda_{\mathrm{id}}{=}0$. Green (\emph{Ours w/ id-loss}): the loss-only model,
$\lambda_{\mathrm{id}}{=}0.05$. Purple (\emph{Ours w/ id-loss + ID side-channel}): the strong
ID-adapter with the identity additionally transmitted and injected. The id-loss lifts the anchor
to the green frontier (large, red$\rightarrow$green); transmitting the identity on top
(green$\rightarrow$purple) shifts it only marginally (sub-$1\%$ BD-rate).}
\label{fig:idadapter-overlay}
\end{figure}

\paragraph{Result 1: injection yields only a marginal BD-rate gain.}
Even with this strong adapter the objective still spends almost nothing on the channel: under
$\idgt$-only training the learned rate $R_{\mathrm{id}}$ is only $2.8$--$22$ bits per
$512{\times}512$ image, on average $\approx\!0.5\%$ of the bitstream (at most $1.8\%$ at the
lowest rate). Placed on the same axes as the loss-only +id-loss curve
($\lambda_{\mathrm{id}}{=}0.05$; Fig.~\ref{fig:idadapter-overlay}), the inject-ON points sit
essentially \emph{on} that frontier. We quantify the difference with BD-rate, the standard
rate--distortion summary and a far more reliable measure than any single-point comparison. Over
the loss-only model the ID-adapter is consistently but slightly better on all three metrics
(Table~\ref{tab:idadapter-bdrate}): ArcFace~\citep{deng2019arcface} $-0.57\%$, PSNR $-0.91\%$,
LPIPS $-0.61\%$ (negative $=$ fewer bits at matched quality). The gain is real but small -- well
under $1\%$ -- so transmitting the identity through even a strong adapter shifts the frontier
only marginally.

\begin{table}[t]
\centering
\caption{\textbf{BD-rate of the ID-adapter (inject ON) over the loss-only model} (PCHIP; five
operating points; full $3{,}500$-image held-out FFHQ). Negative $=$ fewer bits at matched
quality. All three metrics change by well under $1\%$.}
\label{tab:idadapter-bdrate}
\small
\setlength{\tabcolsep}{12pt}
\begin{tabular}{@{}lccc@{}}
\toprule
 & ArcFace & PSNR & LPIPS \\
\midrule
BD-rate vs.\ loss-only & $-0.57\%$ & $-0.91\%$ & $-0.61\%$ \\
\bottomrule
\end{tabular}
\end{table}

\paragraph{Result 2: the channel is not free.}
That marginal change carries a real cost (Table~\ref{tab:idadapter-cost}; measured on an
RTX~8000 at $512{\times}512$). On the decoder, the adapter adds $48.0$M parameters ($+5.8\%$ over
the $833$M U-Net), $+3.9\%$ decode FLOPs, and $+3.5\%$ decode latency. Worse, \emph{transmitting}
the identity forces the \emph{encoder} to run a $65.1$M-parameter face-recognition network
($24.2$ GFLOPs, $+9.2$\,ms/image) to produce $\Ftr(\vx)$ on every image -- a dependency the
loss-only model incurs only \emph{once, at training time} and never ships. End to end the side
channel adds $+7.9\%$ wall-clock and $+7.6\%$ FLOPs to the pipeline, plus an entropy-coded
identity codec and a per-image transmitted code, all for a sub-$1\%$ BD-rate gain.

\begin{table}[t]
\centering
\caption{\textbf{Complexity overhead of transmitting identity} (ID-adapter; RTX~8000,
$512{\times}512$). Decoder-side cost is the cross-attention adapter; encoder-side cost is the
face-recognition network the transmitter must run to produce the embedding. Percentages are
relative to the loss-only base codec.}
\label{tab:idadapter-cost}
\small
\setlength{\tabcolsep}{8pt}
\begin{tabular}{@{}llr@{}}
\toprule
& Added by the side channel & Overhead vs.\ base \\
\midrule
\multirow{3}{*}{Params}
 & decoder: id-codec $+$ tokenizer $+$ $16\times$ cross-attn & $+48.0$M \; ($+5.8\%$ of U-Net) \\
 & encoder: face-recognition net ($\Ftr$) & $+65.1$M \\
 & total & $+113.1$M \\
\midrule
\multirow{3}{*}{Latency}
 & decoder: cross-attn injection & $+6.1$\,ms \; ($+3.5\%$) \\
 & encoder: identity extraction $\Ftr(\vx)$ & $+9.2$\,ms \\
 & full pipeline (base $193.6$\,ms) & $+15.3$\,ms \; ($+7.9\%$) \\
\midrule
\multirow{3}{*}{FLOPs}
 & decoder: cross-attn injection & $+25.9$\,GFLOPs \; ($+3.9\%$) \\
 & encoder: identity extraction ($\Ftr$, IR-101) & $+24.2$\,GFLOPs \\
 & total (base U-Net $662.7$\,GFLOPs) & $+50.1$\,GFLOPs \; ($+7.6\%$) \\
\bottomrule
\end{tabular}
\end{table}

\paragraph{Why, and the weak-injector limit.}
The reason is the loss itself: once $\idgt$ shapes the base path to preserve identity, the
reconstruction already carries it through the base bitstream, so the rate--distortion-optimal
side-info rate is near zero and even a strong injector has nothing extra to place. The weak
global-FiLM injector we first tried makes this starker still: beyond collapsing its rate to zero
(above), ablating its injection at fixed rate moves every metric by $|\Delta|\!\le\!0.001$ even on
the checkpoint whose code is most faithful ($\cos\!\approx\!0.46$). The decisive evidence is our shipped
IdentiCodec, which carries \emph{no} side channel at all yet reaches held-out
ArcFace~\citep{deng2019arcface} up to $0.85$ at $\lambda_{\mathrm{rate}}{=}8$ and $0.91$ at
$\lambda_{\mathrm{rate}}{=}2$ purely from the loss (Table~\ref{tab:grid}). Weighed against the
sub-$1\%$ BD-rate it gains, the transmitted channel costs $+7.9\%$ latency, $+7.6\%$ FLOPs, a
$65$M-parameter encoder-side recognition network, and an entropy-coded identity codec -- a poor
trade at any rate we test. The gain is real but too small to justify the added complexity:
identity is better obtained from the objective than from bits.

\section{Competitor recipes and reproduction}
\label{app:competitors}
This appendix documents, for every competitor in Table~\ref{tab:bdrate}, the exact model we
evaluated, how its bitrate was obtained, whether we could finetune it on faces, and the command
that reproduces it. Table~\ref{tab:recipes} summarizes; per-codec notes follow. All
reconstructions -- ours and every competitor -- are scored by one shared pipeline on the same
$3{,}500$-image FFHQ (and $2{,}824$-image CelebA-HQ) test sets, over the identical nine metrics
of Sec.~\ref{sec:exp-setup}, and BD-rate is integrated on the $\log$-bitrate axis with our model
as the anchor. Bitrate accounting: for our model and for MS-ILLM~\citep{muckley2023msillm}, OneDC~\citep{xue2025onedc}, RDVQ~\citep{jiang2026rdvq}, and AEIC-ME~\citep{zhang2025ultra}, bpp
is the size of the \emph{actual} entropy-coded bitstream, counted as payload stream bytes (the
standard LIC accounting; fixed container framing excluded) -- our latents are coded with the rANS~\citep{duda2013rans}
coder of Sec.~\ref{sec:method-base}, and RDVQ with its released real coder (causal top-$k$
tensor-rANS). VTM~\citep{bross2021overview} bpp is its full standard-format bitstream. The public GLC~\citep{jia2024generative} release exposes no
real entropy coder, so GLC alone uses its entropy-model rate estimate; this omits real-coding
overhead and therefore, if anything, favors GLC. Concretely, inflating GLC's estimated rate by
$20\%$ -- well beyond the $1$--$3\%$ estimate-to-real gap typical of hyperprior entropy coders --
shifts its operating points rightward on the log-rate axis and can only \emph{increase} its
reported $+137.7\%$ identity BD-rate (Table~\ref{tab:bdrate}); the estimate can thus at most
understate GLC's deficit, and no plausible correction overturns its ${>}100\%$ identity gap.

\textbf{BD-rate protocol.} Each entry follows the standard Bj{\o}ntegaard construction: a
method's operating points are mapped to (quality, $\log_{10}$ bitrate), interpolated with a
shape-preserving monotone piecewise-cubic Hermite (PCHIP) spline --- not a single global cubic,
which overshoots (Runge) on the competitors' sparse rate ladders (see Appendix~\ref{app:multires}) ---
and the log-rate gap to the anchor's curve is integrated over the quality
range where the two \emph{overlap}; the result is the average bitrate change at matched
quality. When a method never reaches the anchor's quality range on a metric there is no overlap
and the entry is ``--''. The identity column is a single BD-rate computed on the per-rate
\emph{mean} of the two held-out similarities (ArcFace~\citep{deng2019arcface}, MagFace~\citep{meng2021magface}).

\begin{table}[t]
\centering
\caption{\textbf{Competitor evaluation recipes.} ``FFHQ-ft'' marks the learned competitors we could
finetune on our FFHQ data; the rest are evaluated as released (Sec.~\ref{sec:exp-setup} explains
why GLC, OneDC, and VTM cannot be finetuned). ``Rate control'' is the knob swept to trace each
curve; ``Points'' is the number of operating points.}
\label{tab:recipes}
\small
\setlength{\tabcolsep}{5pt}
\begin{tabular}{@{}llccl@{}}
\toprule
Codec & Model source & FFHQ-ft & Points & Rate control \\
\midrule
AEIC-ME & released model & yes & $5$ & rate weight \\
OneDC & released model & no & $6$ & Lagrangian $\lambda$ \\
MS-ILLM & official zoo (quality/vlo) & yes & $4$ & quality index \\
GLC & released (natural-image) & no & $4$ & quality index \\
VTM & VTM-24.0, all-intra & n/a & $7$ & QP $44$--$63$ \\
RDVQ & released model & yes & $5$ & rate weight \\
DiffC & released (SD-1.5) & n/a & $6$ & recon.\ timestep \\
DiT-IC & released (SANA-600M) & n/a & $3$ & quality level \\
\bottomrule
\end{tabular}
\end{table}

\textbf{AEIC-ME} \citep{zhang2025ultra}. The released AEIC-ME model, evaluated at five rate points;
we additionally finetune it on our FFHQ training split (the ``$+$FFHQ-ft'' row) with AEIC-ME's own
rate--distortion--perception objective (\emph{no} identity loss, same loss weights and $30$k-step
schedule), each rate initialized from the corresponding released checkpoint.

\textbf{OneDC} \citep{xue2025onedc}. Evaluated as released over six Lagrangian-$\lambda$ points
(plus one explicit low-bpp target). Finetuning is infeasible: its training pipeline depends on
auxiliary networks that are absent from the public release, so face retraining cannot be
reproduced. Reconstructions are scored through the shared external-codec path,
\texttt{scripts/eval\_external\_codec.py --family OneDC --model\_name <pt> --bpp <b>}.

\textbf{MS-ILLM} \citep{muckley2023msillm}. We use the official model zoo (the standard quality
levels plus the two very-low-rate ``vlo'' variants) via \texttt{scripts/run\_msillm.py --quality
<q>}, which writes reconstructions and the real per-image bpp. We additionally \emph{finetune}
it on FFHQ (the ``$+$FFHQ-ft'' row): only the generator is trained, with the encoder and entropy
model frozen so the bitstream statistics -- and thus the operating points -- are unchanged; the
finetuned generator is loaded over the matching pretrained architecture by
\texttt{scripts/run\_msillm\_finetuned.py --ckpt <last.ckpt> --base\_quality <q>}.

\textbf{GLC} \citep{jia2024generative}. The public GLC checkpoint is the natural-image model with
no face finetune (the release ships inference only, no training code), so it is evaluated as
released and labeled accordingly, via \texttt{scripts/run\_glc.py --model\_path <GLC\_image.pth.tar>}
over four quality indices.

\textbf{VTM} \citep{bross2021overview}. The JVET VVC reference software VTM-24.0 in all-intra mode
(\texttt{encoder\_intra\_vtm.cfg}, perceptual QP adaptation off), encoding each image as a single
YUV420 10-bit intra frame at constant QP over $44$--$63$, via
\texttt{scripts/run\_vvc\_codec.py --qp <QP>}; bpp is the resulting bitstream size.

\textbf{RDVQ} \citep{jiang2026rdvq}. Evaluated at five rate-weight points, both as released and
FFHQ-finetuned (the ``$+$FFHQ-ft'' row). Reproducing the finetune on Turing GPUs required
resuming with the discriminator reset and a \texttt{bf16}$\to$\texttt{fp32} cast in the
autoregressive predictor; see the RDVQ finetune script in our release.

\textbf{DiffC} \citep{vonderfecht2025diffc}. A training-free codec that transmits a pretrained
diffusion model's reverse trajectory by reverse-channel coding; we run the released implementation on
Stable Diffusion~1.5 over six reconstruction-timestep points ($\mathtt{recon\_ts}\in\{591,\dots,150\}$),
which trade rate against fidelity, via \texttt{gen\_rd.py --size <res> --recon\_ts <t>}. The payload is
the reverse-channel bitstream counted in bytes (header-excluded, matching our accounting), scored through
the same external-codec path. Being training-free, it admits no face finetune; we evaluate it at $512$
(full test set) and, for the multi-resolution study, at $256$ and $1024$.

\textbf{DiT-IC} \citep{shi2026ditic}. A recent diffusion-transformer codec that anchors a one-step
SANA-600M latent-diffusion prior in an entropy-coded pipeline. We run the released merged checkpoints
at the three lowest of its four discrete quality levels ($\mathtt{q1}$--$\mathtt{q3}$, measured at
$0.010$, $0.043$, $0.080$\,bpp on faces; $\mathtt{q4}$ lies far above our regime), via the authors'
inference code, and score the reconstructions through the same external-codec path with the real rANS
bitstream. It is a released model with only discrete quality levels and no face finetune, and only its
lowest point ($\mathtt{q1}$, $0.010$\,bpp) falls inside our extreme-low rate range, so a Bjontegaard
BD-rate is not well-defined (it swings with the sparse ladder); we therefore show DiT-IC on the
rate--distortion curves (Fig.~\ref{fig:rd-id}) rather than as a BD-rate table row. Despite excellent
per-point realism (e.g.\ FID $11$ at $\mathtt{q1}$), its identity at ${\approx}0.01$\,bpp is only
$0.41$ (vs.\ $0.78$ for ours), and matching our identity costs it ${\approx}2$--$3\times$ the
bitrate --- the same realism-without-identity failure at extreme-low rate, on the most recent
generative codec.

\section{Full FFHQ rate--distortion}
\label{app:ffhq_rd}
\begin{figure}[t]
\centering
\includegraphics[width=\textwidth, trim=0 0 0 28, clip]{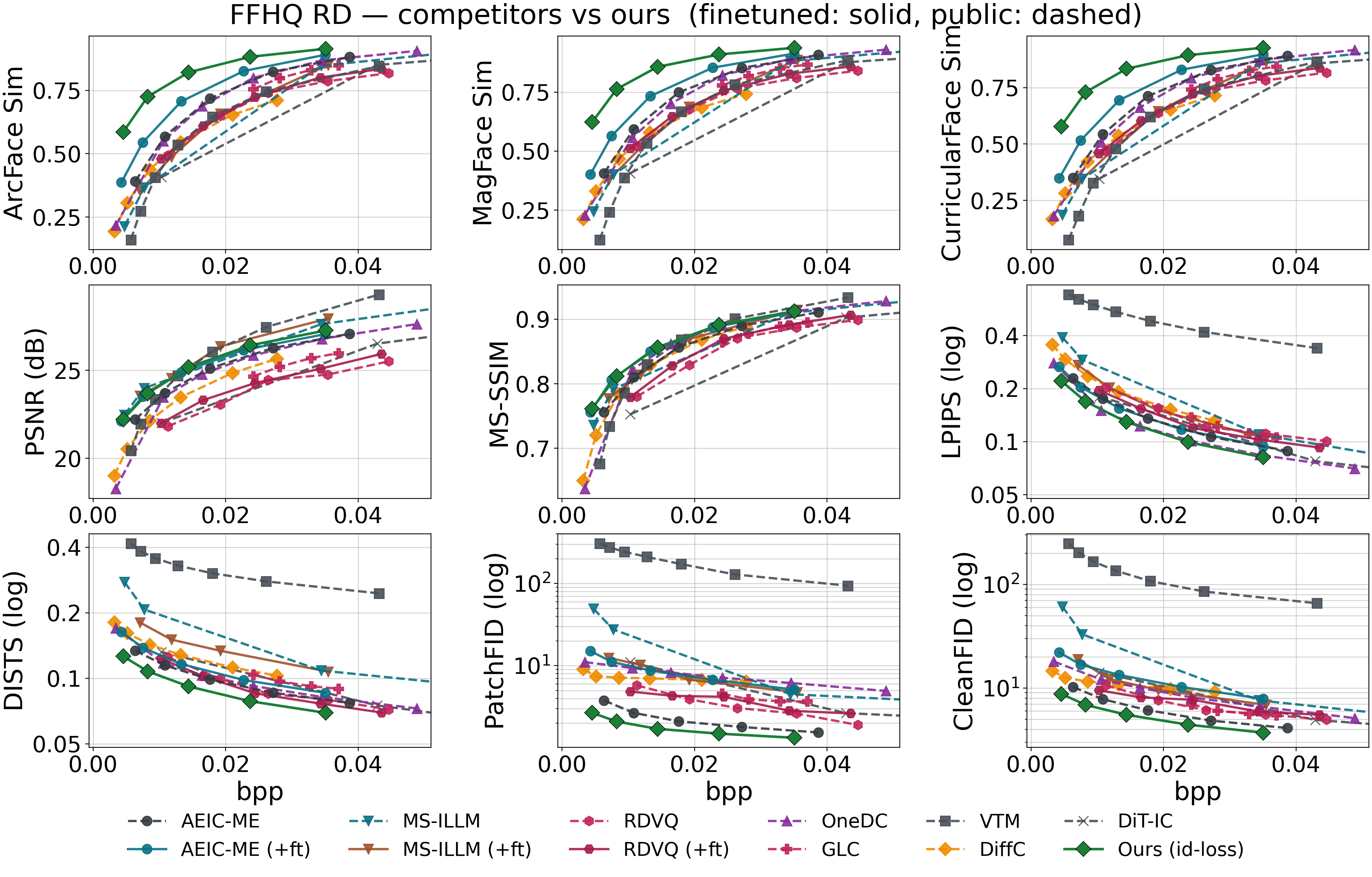}
\caption{\textbf{Rate--distortion vs.\ competitors on FFHQ (all metrics).} Identity
(held-out recognition) and perceptual/distortion metrics against bitrate; our default
identity-aware codec ($\lambda_{\mathrm{id}}{=}0.05$) vs.\ MS-ILLM, RDVQ, OneDC, GLC,
VVC, and AEIC-ME (finetuned solid, public dashed).
GLC's bitrate is an entropy-model estimate (App.~\ref{app:competitors}).}
\label{fig:rd}
\end{figure}

Fig.~\ref{fig:rd} gives the complete nine-metric rate--distortion comparison on FFHQ
behind the identity strip of Fig.~\ref{fig:rd-id} and the BD-rate of
Table~\ref{tab:bdrate}.

\section{Identity verification: ROC and TPR@FPR}
\label{app:verification}
\begin{figure}[t]
\centering
\includegraphics[width=\textwidth]{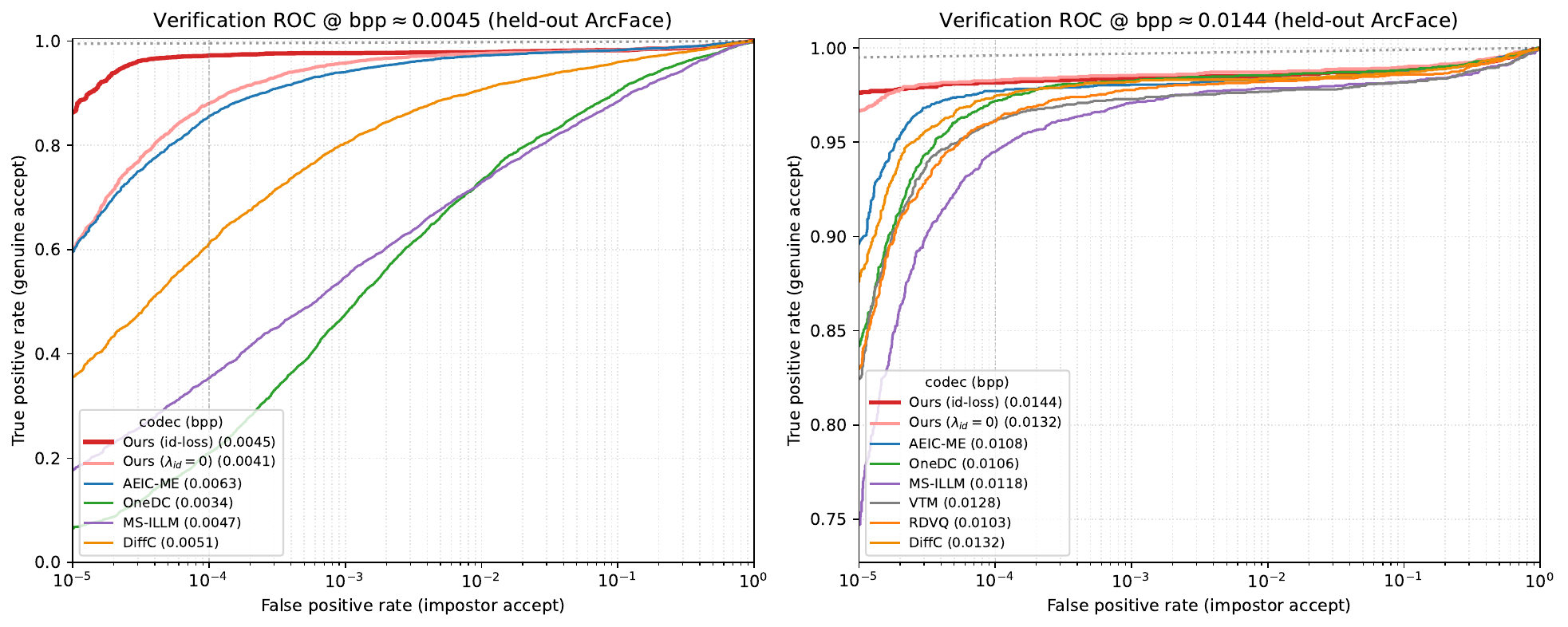}
\caption{\textbf{Identity-verification ROC (held-out ArcFace).} Genuine $=$ reconstruction vs.\ its
own source; impostor $=$ all cross pairs. Left: extreme-low rate (bpp${\approx}0.0045$); right:
bpp${\approx}0.0144$. Legend lists each codec's actual bitrate. Dashed verticals mark
$\mathrm{FPR}{=}10^{-4},10^{-5}$. At the ultra-low rate our identity-aware codec (red) dominates; the
generative competitors drop away at strict FPR.}
\label{fig:verification}
\end{figure}

Mean cosine similarity summarizes identity with a single number; here we report the full
\emph{verification} behavior that a face-recognition system actually operates on. We use the
held-out ArcFace~\citep{deng2019arcface} embedding (not the CurricularFace~\citep{huang2020curricularface}
network the loss trains against, so this is not circular). For every image we form a \emph{genuine}
score --- the cosine between a reconstruction and \emph{its own} source --- and \emph{impostor}
scores against every other source in the $3{,}500$-image test set (the full $3{,}500\times3{,}499$
off-diagonal). Sweeping a decision threshold on this score traces a receiver operating characteristic
(ROC) curve (Fig.~\ref{fig:verification}); we report the true-positive rate (TPR; the fraction of
genuine pairs accepted) at fixed false-positive rates (FPR; the fraction of impostor pairs wrongly
accepted) in Table~\ref{tab:verification}. Each codec is
taken at its operating point \emph{nearest} in bitrate to our reference, omitting a codec at a rate
point whose bitrate range does not reach it (at the extreme-low rate this excludes VVC, RDVQ, and
GLC, whose lowest points exceed $2\times$ our bitrate); where an included competitor still sits at a
\emph{higher} bitrate than ours (e.g.\ AEIC-ME at $0.0063$ vs.\ our $0.0045$\,bpp) the comparison, if
anything, favors the competitor.

Two effects stand out. First, at lenient thresholds ($\mathrm{FPR}\!\ge\!10^{-3}$) all reasonable
codecs verify well --- impostors (distinct identities) are trivially separable --- so the identity
signal is a \emph{margin}, not a separability, effect; it surfaces only at strict operating points.
Second, at those strict points and at extreme-low rate the differences are large: the generative
competitors OneDC~\citep{xue2025onedc} and MS-ILLM~\citep{muckley2023msillm} \emph{collapse}
($\mathrm{TPR}$ at $\mathrm{FPR}{=}10^{-5}$ of $0.07$ and $0.18$), consistent with their rendering a
convincing but wrong person, while our codec rises from $0.60$ without the loss to $0.86$ with it ---
best by a wide margin. The pattern is the paper's thesis made operational: at the strict operating
points a recognizer actually uses, a generative decoder sacrifices identity for realism, and the
identity loss is what restores it.

\begin{table}[t]
\centering
\small
\caption{\textbf{Verification TPR at fixed FPR} (held-out ArcFace, FFHQ $3{,}500$-image test set), at
two bitrates. ``Genuine'' is the mean genuine cosine. Each codec at its nearest operating point;
bitrate listed. \textbf{Best} per column in bold. At the extreme-low rate, VVC/RDVQ/GLC are omitted
(their lowest available bitrate exceeds $2\times$ our reference, so they are not rate-matched there).
Competitors: AEIC-ME, OneDC, MS-ILLM,
VVC, RDVQ, DiffC.}
\label{tab:verification}
\begin{tabular}{lcccccc}
\toprule
Codec & bpp & Genuine & TPR@$10^{-2}$ & TPR@$10^{-3}$ & TPR@$10^{-4}$ & TPR@$10^{-5}$ \\
\midrule
\multicolumn{7}{l}{\emph{Extreme-low rate (bpp${\approx}0.0045$)}}\\
Ours ($\lambda_{\mathrm{id}}{=}0.05$) & $0.0045$ & $\mathbf{0.586}$ & $\mathbf{0.979}$ & $\mathbf{0.977}$ & $\mathbf{0.973}$ & $\mathbf{0.863}$ \\
Ours ($\lambda_{\mathrm{id}}{=}0$)    & $0.0041$ & $0.435$ & $0.976$ & $0.958$ & $0.880$ & $0.597$ \\
AEIC-ME        & $0.0063$ & $0.391$ & $0.972$ & $0.940$ & $0.856$ & $0.596$ \\
OneDC          & $0.0034$ & $0.217$ & $0.733$ & $0.476$ & $0.210$ & $0.065$ \\
MS-ILLM        & $0.0047$ & $0.214$ & $0.729$ & $0.548$ & $0.353$ & $0.177$ \\
DiffC          & $0.0051$ & $0.306$ & $0.907$ & $0.805$ & $0.611$ & $0.355$ \\
\midrule
\multicolumn{7}{l}{\emph{Low rate (bpp${\approx}0.0144$)}}\\
Ours ($\lambda_{\mathrm{id}}{=}0.05$) & $0.0144$ & $\mathbf{0.821}$ & $0.985$ & $0.984$ & $0.982$ & $\mathbf{0.976}$ \\
Ours ($\lambda_{\mathrm{id}}{=}0$)    & $0.0132$ & $0.736$ & $\mathbf{0.987}$ & $\mathbf{0.985}$ & $\mathbf{0.983}$ & $0.967$ \\
AEIC-ME        & $0.0108$ & $0.568$ & $0.983$ & $0.981$ & $0.977$ & $0.896$ \\
VVC            & $0.0128$ & $0.534$ & $0.977$ & $0.973$ & $0.962$ & $0.825$ \\
OneDC          & $0.0106$ & $0.550$ & $0.985$ & $0.983$ & $0.972$ & $0.842$ \\
MS-ILLM        & $0.0118$ & $0.487$ & $0.979$ & $0.971$ & $0.945$ & $0.747$ \\
RDVQ           & $0.0103$ & $0.480$ & $0.982$ & $0.978$ & $0.961$ & $0.830$ \\
DiffC          & $0.0132$ & $0.546$ & $0.984$ & $0.982$ & $0.975$ & $0.876$ \\
\bottomrule
\end{tabular}
\end{table}

\begin{figure}[t]
\centering
\includegraphics[width=\textwidth]{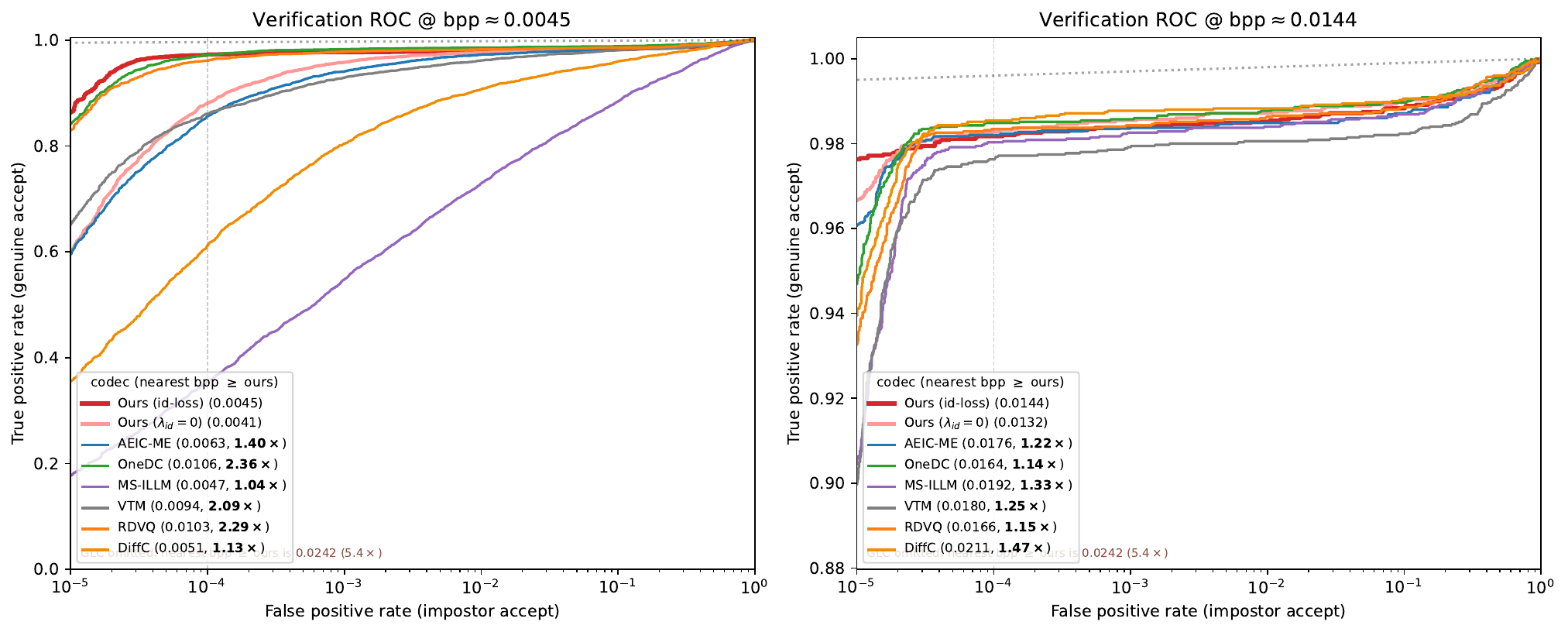}
\caption{\textbf{Verification ROC with each competitor at its nearest bitrate $\geq$ ours}
(supplementary to Fig.~\ref{fig:verification}). Each competitor is read at its nearest operating point
with bitrate at least ours; its multiple of our bitrate is bold in the legend. Left: bpp${\approx}0.0045$
(full range, so the generative collapse is visible); right: bpp${\approx}0.0144$ (y-axis zoomed). Even
given up to $2.36\times$ our rate, competitors sit below our identity-aware codec at strict FPR. GLC
omitted (nearest point $\geq$ ours is $5.4\times$ our rate).}
\label{fig:verification_above}
\end{figure}

\textbf{Robustness to the bitrate match.} The comparison above (Fig.~\ref{fig:verification},
Table~\ref{tab:verification}) is our central analysis; as a supplementary check that its conclusion
does not hinge on the exact bitrate match, Fig.~\ref{fig:verification_above} instead gives each
competitor its nearest operating point at a bitrate $\geq$ ours --- at least as many bits as we spend.
Even so handed \emph{more} rate than us --- up to $2.36\times$ at the extreme-low rate --- our
identity-aware codec still leads at the strict operating point: at bpp${\approx}0.0045$ its
$\mathrm{TPR}$ at $\mathrm{FPR}{=}10^{-5}$ ($0.863$) exceeds OneDC at $2.36\times$ our rate ($0.842$),
RDVQ at $2.29\times$ ($0.830$), VVC at $2.09\times$ ($0.651$), and DiffC~\citep{vonderfecht2025diffc} ---
even at only $1.13\times$ our rate --- ($0.355$). GLC is omitted here: its lowest
available point is $0.0242$\,bpp ($5.4\times$ our rate), too far above to be a rate comparison.

\section{Isolating the base codec from the identity loss}
\label{app:basecodec}
\begin{figure}[t]
\centering
\includegraphics[width=0.68\textwidth]{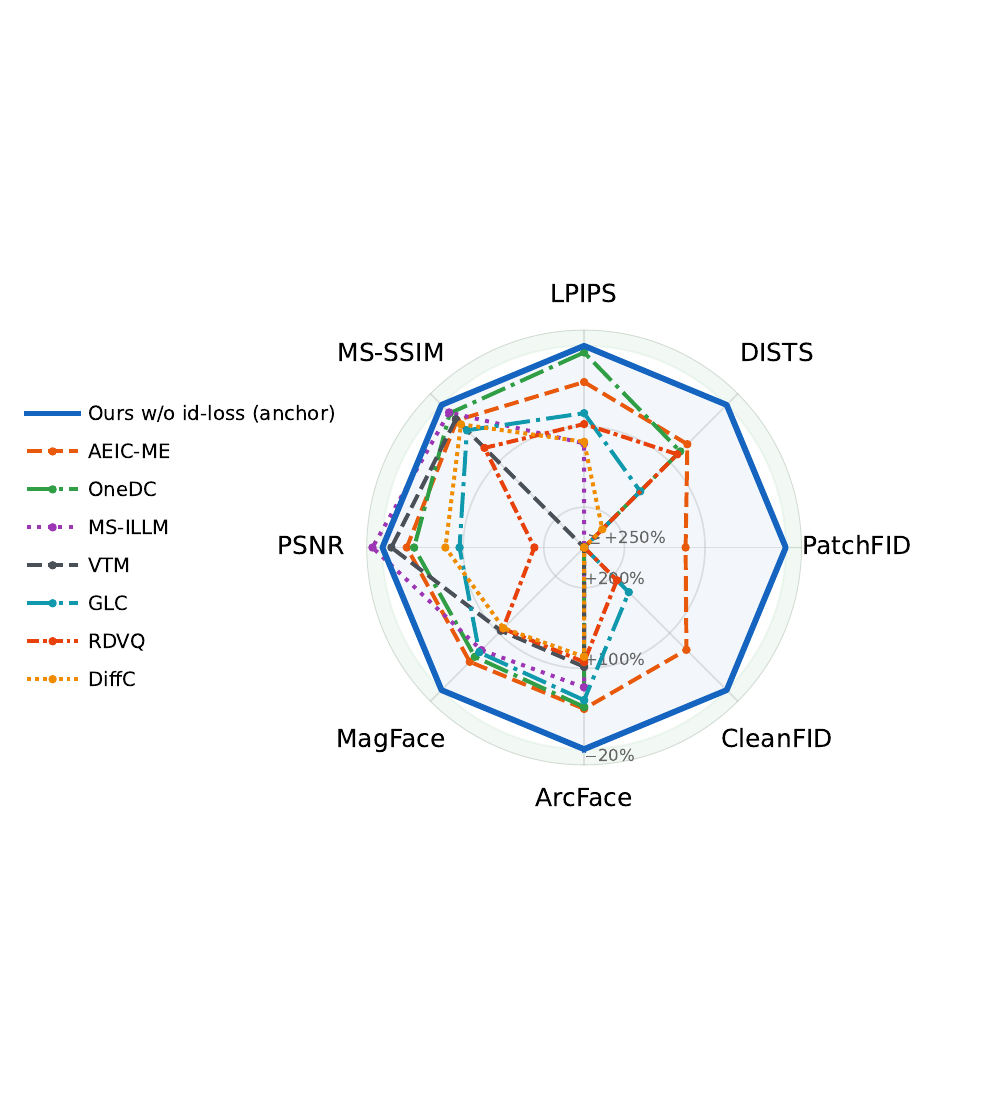}
\caption{\textbf{Base codec ($\lambda_{\mathrm{id}}{=}0$) vs.\ competitors} (FFHQ, full test set, all
metrics; anchor ring $=$ base codec). Each competitor's BD-rate to match the base codec; inward means it
needs more bitrate. Even \emph{without} the identity loss, every competitor sits inside the ring on the
held-out identity axes (ArcFace, MagFace).}
\label{fig:basecodec_radar}
\end{figure}

Our competitor-facing advantage (Table~\ref{tab:bdrate}) combines two ingredients: the \emph{base
codec} --- \rev{our one-step Stable-Diffusion-2.1 decoder} in our compression pipeline, with \emph{no} identity loss
($\lambda_{\mathrm{id}}{=}0$) --- and the identity loss on top of it. To separate them, we recompute the
identity BD-rate using the base codec as the anchor (Fig.~\ref{fig:basecodec_radar},
Table~\ref{tab:basecodec}). Even with no identity loss, the base codec alone already forces every
competitor to spend $+49.8\%$ (AEIC-ME) to $+107.9\%$ (RDVQ) more bitrate to match its identity, and it
leads on the perceptual and distributional axes as well (Fig.~\ref{fig:basecodec_radar}) --- so a large
part of the win is the base architecture, matching the $\lambda_{\mathrm{id}}{=}0$ anchor of
Sec.~\ref{sec:exp-main}. The identity loss then \emph{adds} a comparable second increment ($+63$ to
$+117$ percentage points), lifting the gap to the $+116\%$--$+225\%$ reported against the full model in
Table~\ref{tab:bdrate}. Both contributions are substantial, but the vs.-base column is inflated by the
competitors not being face-specialized: when the strongest of them, AEIC-ME, is itself finetuned on our
FFHQ split, its identity gap to our base codec narrows from $+49.8\%$ to $+16.6\%$ (Table~\ref{tab:basecodec},
$+$FFHQ-ft rows). The same finetuning does \emph{not} shrink the gap for the architecturally different
MS-ILLM ($+73.4\%\!\to\!+99.2\%$)\rev{ and barely shrinks RDVQ's ($+107.9\%\!\to\!+99.2\%$)}, confirming this residual is a
property of our base \emph{architecture}, not merely of face-domain data. The dataset-independent split is
therefore uneven --- the identity loss is the larger contributor, the base prior the smaller --- though
both are non-trivial and free at inference.

\begin{table}[t]
\centering
\caption{\textbf{Identity BD-rate decomposition} (FFHQ; mean of ArcFace and
MagFace; $+$ means the competitor needs more bitrate to match). Left: vs.\ the
base codec ($\lambda_{\mathrm{id}}{=}0$). Middle: vs.\ the full model ($\lambda_{\mathrm{id}}{=}0.05$, as
in Table~\ref{tab:bdrate}). Right: the increment the identity loss adds. Indented $+$FFHQ-ft rows are
the FFHQ-finetuned variants (only AEIC-ME, which \rev{shares our encoder and entropy
architecture}, narrows the vs.-base gap). Competitors:
AEIC-ME, OneDC, MS-ILLM,
GLC, VTM, RDVQ,
DiffC.}
\label{tab:basecodec}
\small
\setlength{\tabcolsep}{9pt}
\begin{tabular}{@{}lccc@{}}
\toprule
Competitor & vs.\ base ($\lambda_{\mathrm{id}}{=}0$) & vs.\ full ($\lambda_{\mathrm{id}}{=}0.05$) & id-loss increment \\
\midrule
AEIC-ME & $+49.8\%$  & $+116.3\%$ & $+66.5$ \\
\quad+FFHQ-ft & $+16.6\%$ & $+72.6\%$ & $+56.1$ \\
OneDC   & $+55.3\%$  & $+119.1\%$ & $+63.8$ \\
MS-ILLM & $+73.4\%$  & $+136.4\%$ & $+63.0$ \\
\quad+FFHQ-ft & $+99.2\%$ & $+184.0\%$ & $+84.8$ \\
GLC     & $+63.4\%$  & $+138.1\%$ & $+74.7$ \\
VTM     & $+103.1\%$ & $+194.8\%$ & $+91.7$ \\
RDVQ    & $+107.9\%$ & $+225.1\%$ & $+117.2$ \\
\quad+FFHQ-ft & $+99.2\%$ & $+207.5\%$ & $+108.3$ \\
DiffC   & $+111.6\%$ & $+259.6\%$ & $+148.0$ \\
\bottomrule
\end{tabular}
\end{table}

\section{Cross-dataset rate--distortion (CelebA-HQ)}
\label{app:celebahq_rd}
\begin{figure}[t]
\centering
\includegraphics[width=0.95\textwidth, trim=0 0 0 31, clip]{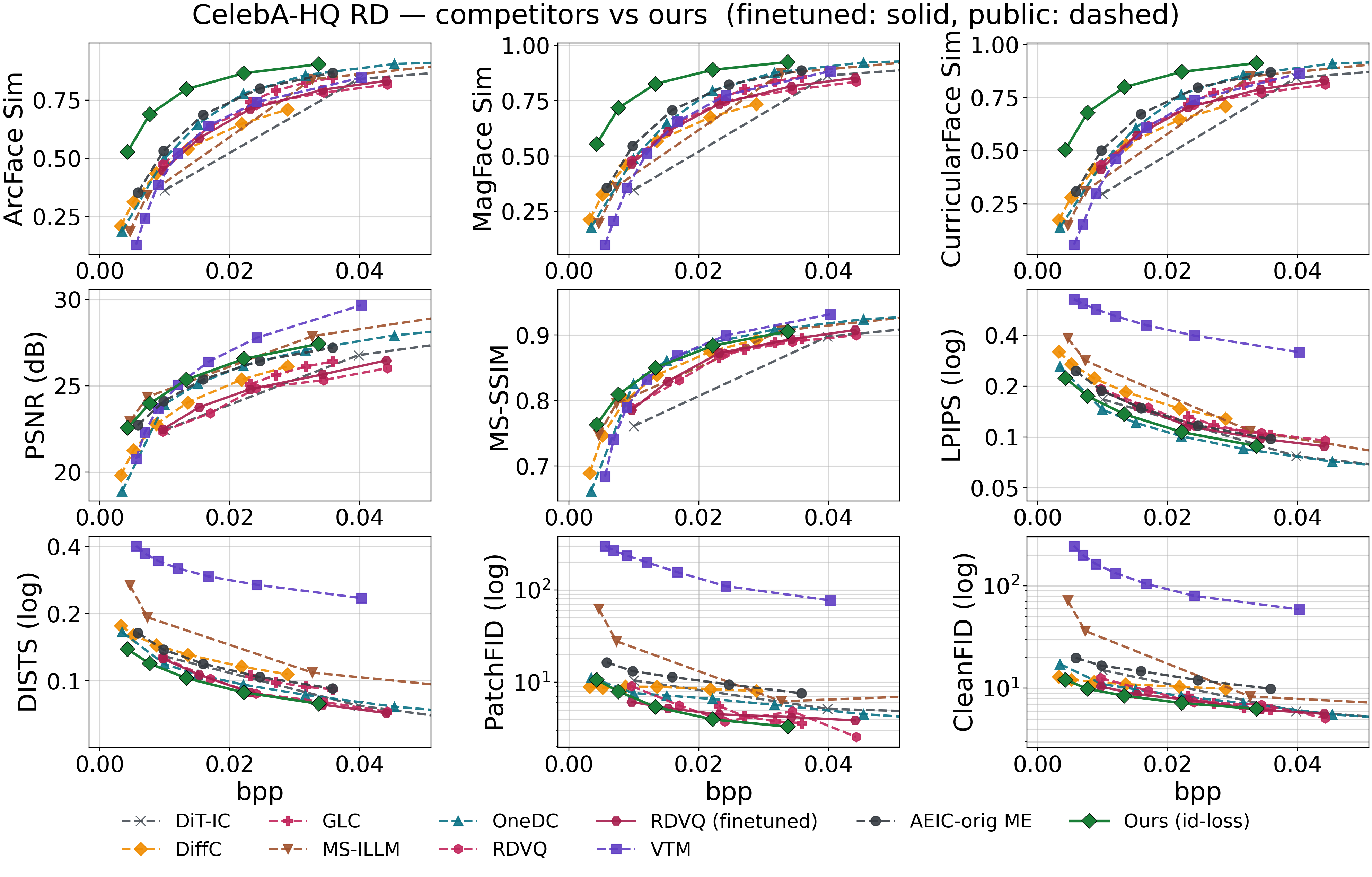}
\caption{\textbf{Rate--distortion vs.\ competitors on CelebA-HQ (cross-dataset).} Same
metrics and protocol as Fig.~\ref{fig:rd}, on the held-out CelebA-HQ test set. Our
default identity-aware codec ($\lambda_{\mathrm{id}}{=}0.05$) vs.\ MS-ILLM, RDVQ, OneDC,
GLC, VVC, and AEIC-ME.}
\label{fig:celebahq_rd}
\end{figure}

Fig.~\ref{fig:celebahq_rd} reports the full rate--distortion comparison on the
$2{,}824$-image CelebA-HQ test set, which our model never sees during training. The
out-of-distribution behavior mirrors FFHQ: our codec dominates all competitors on the
identity axes by a wide margin at extreme-low rate and remains competitive-to-best on
the distortion, perceptual, and distributional metrics; only MS-ILLM~\citep{muckley2023msillm}'s PSNR exceeds
ours -- its over-smoothing signature (Sec.~\ref{sec:exp-main}).

\section{Generality: per-metric RD curves}
\label{app:generality}
\begin{figure}[t]
\centering
\includegraphics[width=\textwidth, trim=0 0 0 25, clip]{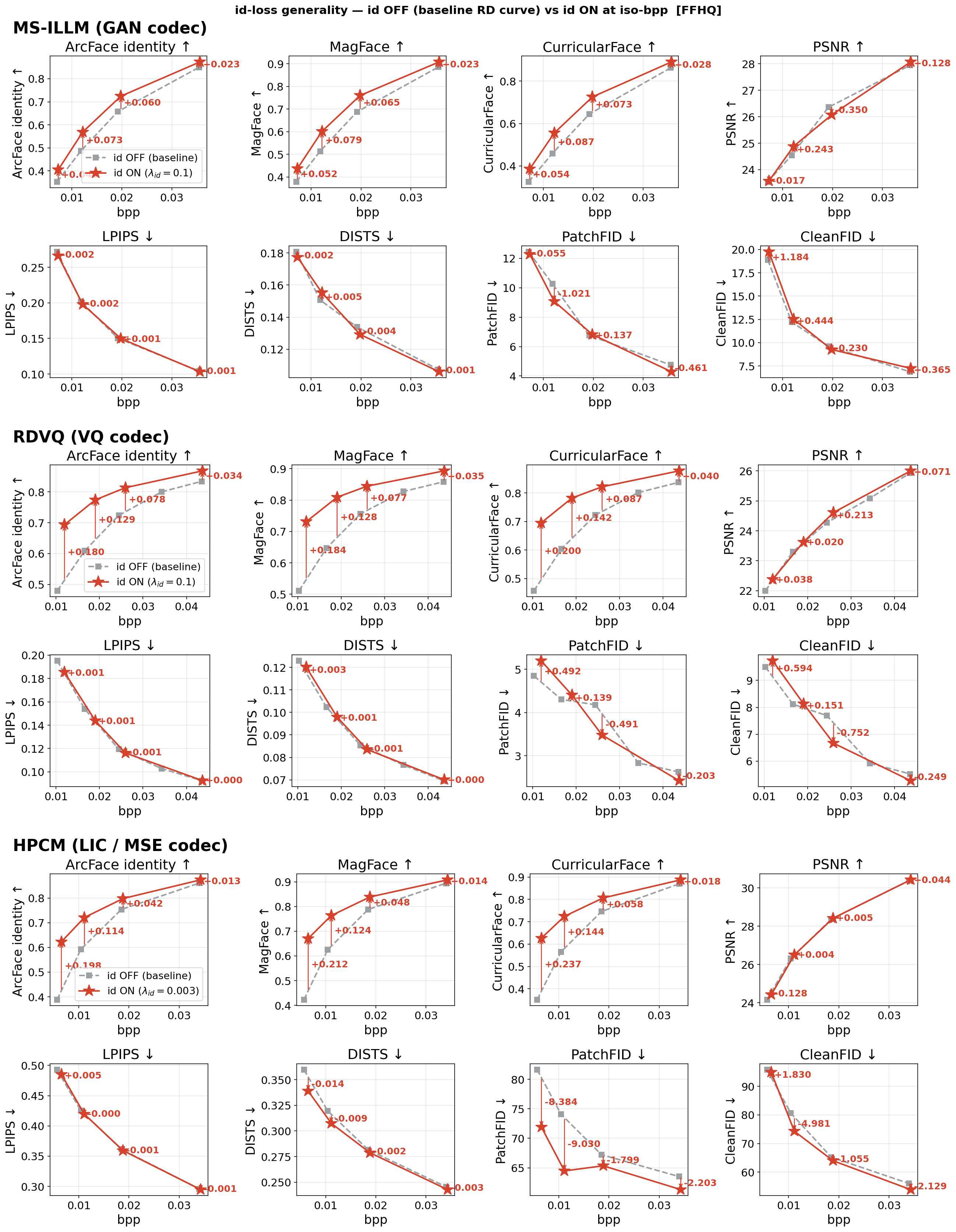}
\caption{\textbf{Per-metric RD curves across codecs, with vs.\ without the identity loss.}
For each codec, id-off arm (gray, dashed) vs.\ the same codec trained
with our identity objective (red) across eight metrics; annotations mark the
id-on\,$-$\,id-off gap at each rate point. Top two blocks are generative codecs
(MS-ILLM, RDVQ) at $\lambda_{\mathrm{id}}{=}0.1$; the bottom block is HPCM, a non-generative
MSE\,$+$\,rate LIC, at $\lambda_{\mathrm{id}}{=}0.003$ (matched identity gain). On HPCM the identity
panels rise while the distortion panels stay on the anchor and the distributional panels (DISTS,
PatchFID, CleanFID) fall below it. Summarized as BD-rate in
Table~\ref{tab:generality}.}
\label{fig:generality}
\end{figure}

\begin{figure}[t]
\centering
\includegraphics[width=0.85\textwidth]{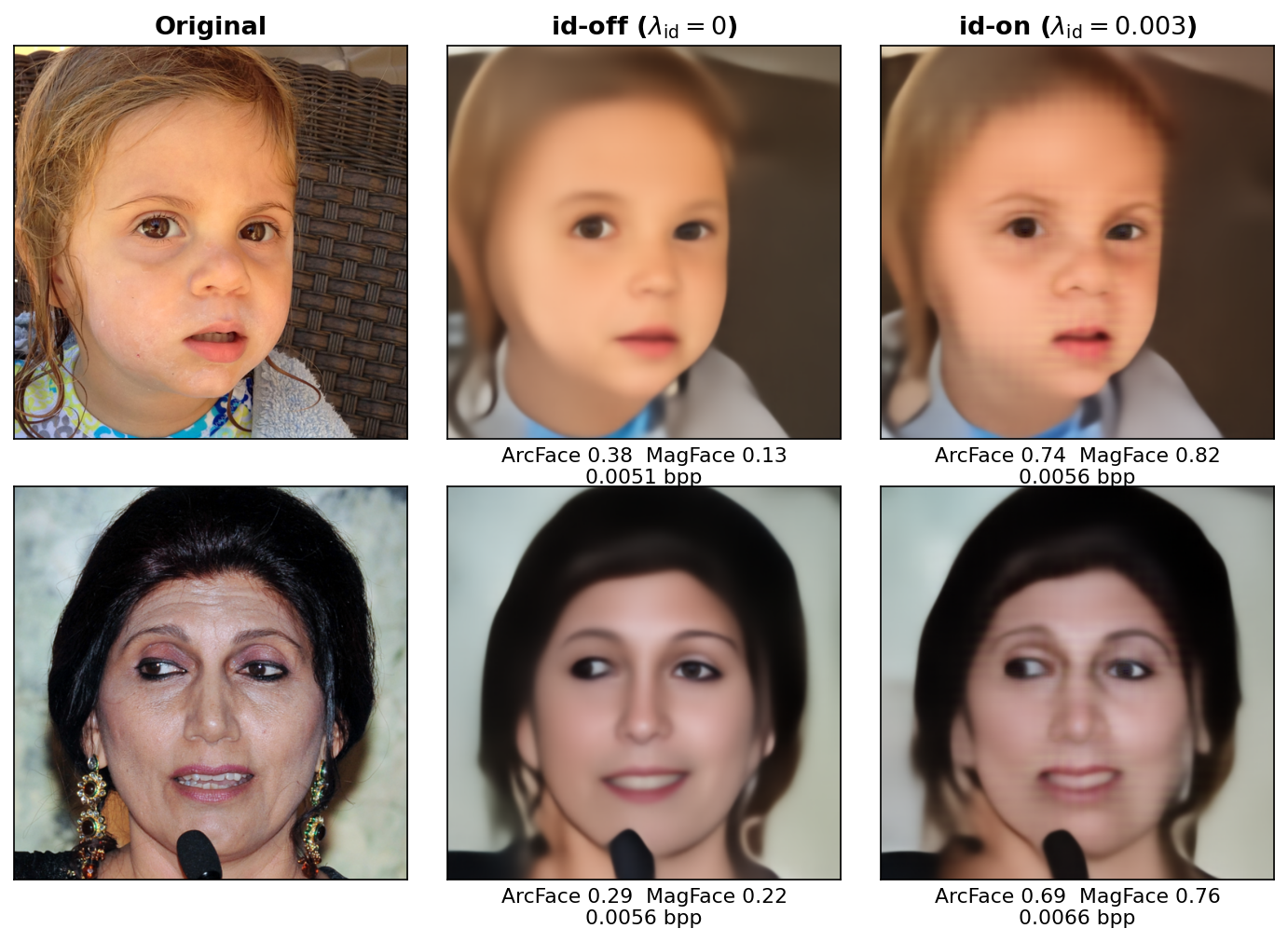}
\caption{\textbf{Identity drift and its recovery on the non-generative HPCM codec (lowest rate,
$\lambda_{\mathrm{rate}}{=}0.00003$).} Original vs.\ id-off ($\lambda_{\mathrm{id}}{=}0$) vs.\ id-on
($\lambda_{\mathrm{id}}{=}0.003$) reconstructions at nearly equal bitrate. Without the identity loss the
MSE-optimized codec produces a smooth, plausible, but \emph{different} person (low ArcFace/MagFace to the
original); adding the loss restores the correct facial structure at essentially the same rate. These are
strong-recovery examples chosen for illustration.}
\label{fig:hpcm_qual}
\end{figure}

Fig.~\ref{fig:generality} shows the per-metric rate--distortion curves behind the
cross-codec BD-rate of Table~\ref{tab:generality}: for MS-ILLM~\citep{muckley2023msillm} (GAN codec),
RDVQ~\citep{jiang2026rdvq} (VQ codec), and HPCM~\citep{li2025hpcm} (a purely non-generative
MSE\,$+$\,rate-optimized LIC), the id-\emph{off} finetuned arm (gray) versus the same codec finetuned with
our identity loss (red), at matched bitrate. We use $\lambda_{\mathrm{id}}{=}0.1$ for the two generative
codecs and $\lambda_{\mathrm{id}}{=}0.003$ for HPCM, where the smaller weight matches the identity gain
to ours rather than over-pushing it (a large weight on a distortion-optimized codec buys a big identity
jump but leaves the frontier). The red gap annotations give the per-point change; identity
(top-left of each block) improves throughout, while the perceptual and distortion panels stay close to
the anchor -- and for HPCM the distributional panels (DISTS, PatchFID, CleanFID) move \emph{below} the
anchor, largest at the lowest rates, so on the non-generative codec the identity loss is not merely
near-free but a mild realism regularizer. Fig.~\ref{fig:hpcm_qual} shows qualitative HPCM
reconstructions at the lowest rate, where id-off drifts to a different person and the identity loss
restores the correct face at essentially the same bitrate.

\begin{table}[t]
\centering
\caption{\textbf{Cross-codec BD-rate of the identity loss (FFHQ).} All-metric BD-rate
($\%$) of each codec trained \emph{with} our identity loss, relative to the same codec's
id-\emph{off} finetuned anchor. Negative $=$ the id-loss model needs that many \emph{fewer} bits to
match the anchor at equal quality (better). We use $\lambda_{\mathrm{id}}{=}0.1$ for the two generative
codecs (MS-ILLM, RDVQ) and $\lambda_{\mathrm{id}}{=}0.003$ for the non-generative HPCM, matching its
identity gain to ours. Identity is the held-out mean (ArcFace, MagFace).}
\label{tab:generality}
\small
\setlength{\tabcolsep}{4.5pt}
\vspace{5pt}
\begin{tabular}{@{}lrrrrrrr@{}}
\toprule
Codec ($+$id-loss vs.\ id-off anchor) & Identity & PSNR & MS-SSIM & LPIPS & DISTS & PatchFID & CleanFID \\
\midrule
MS-ILLM (GAN codec)      & $-17.4$ & $2.4$  & $-2.9$ & $0.3$ & $1.3$  & $-6.9$  & $5.5$  \\
RDVQ (VQ codec)          & $-39.8$ & $-2.2$ & $-5.9$ & $2.1$ & $3.6$  & $-10.5$ & $-5.6$ \\
HPCM (non-gen.\ LIC codec) & $-29.4$ & $1.5$  & $0.4$  & $1.3$ & $-7.6$ & $-24.2$ & $-8.4$ \\
\bottomrule
\addlinespace[2pt]
\multicolumn{8}{@{}r@{}}{\footnotesize\textit{$^{*}$Lower is better}}
\end{tabular}
\end{table}

\section{Identity-weight sweep: per-metric RD curves}
\label{app:ablation_rd}
\begin{figure}[t]
\centering
\includegraphics[width=\textwidth, trim=0 0 0 31, clip]{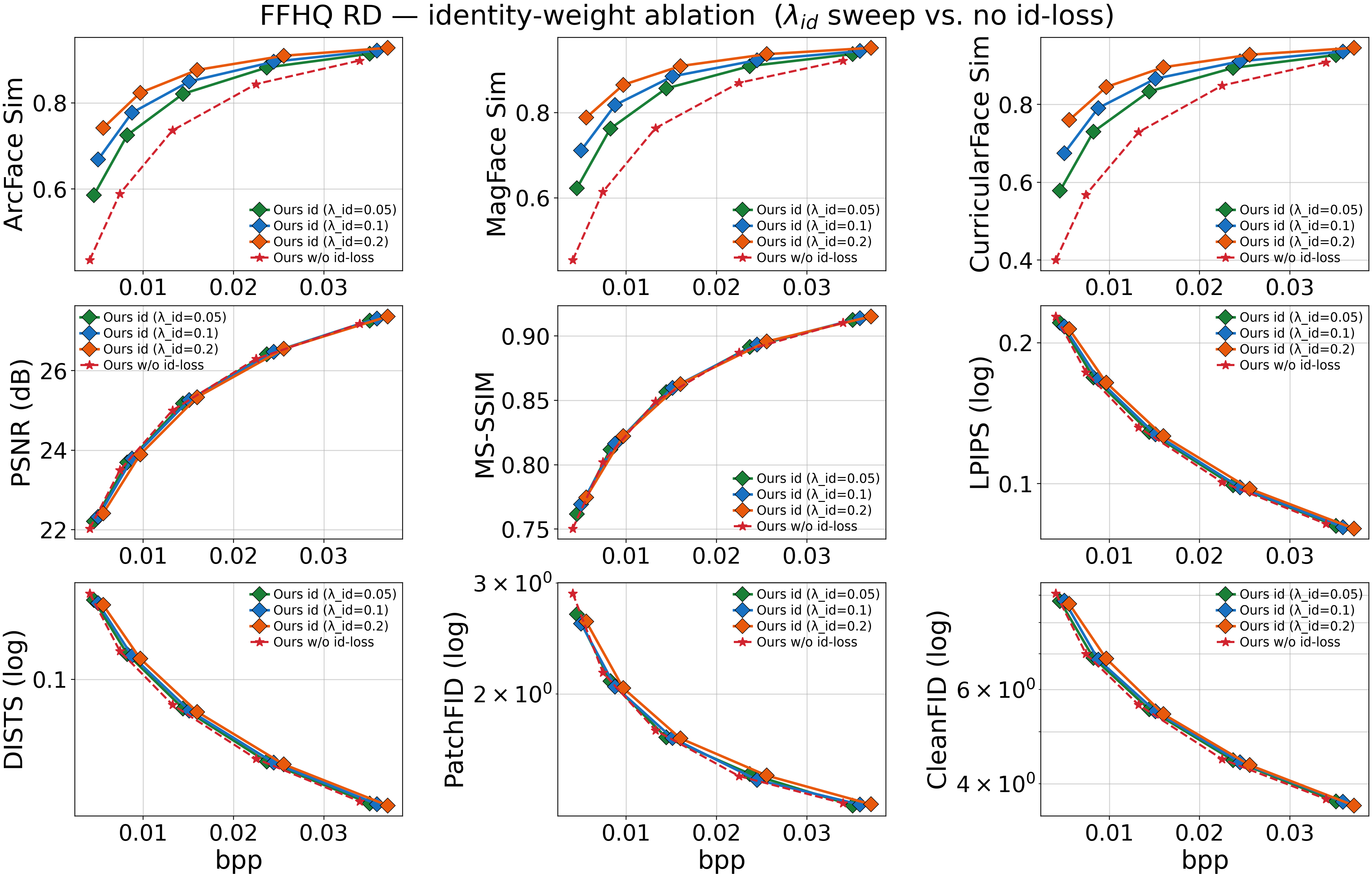}
\caption{\textbf{Identity-weight ($\lambda_{\mathrm{id}}$) ablation on FFHQ (per-metric
RD curves).} Our codec at $\lambda_{\mathrm{id}}\in\{0.05,0.1,0.2\}$ vs.\ Ours ($\lambda_{\mathrm{id}}{=}0$)
(red dashed). Summarized as BD-rate in Table~\ref{tab:ablation}.}
\label{fig:ablation_rd}
\end{figure}

Fig.~\ref{fig:ablation_rd} shows the per-metric rate--distortion curves behind the
identity-weight ablation of Table~\ref{tab:ablation}: our codec at
$\lambda_{\mathrm{id}}\in\{0.05,0.1,0.2\}$ against Ours ($\lambda_{\mathrm{id}}{=}0$). Identity
(bottom row) rises monotonically with $\lambda_{\mathrm{id}}$ and every setting is far
above the anchor, while distortion and perceptual quality (top two rows) stay close
across settings and only degrade mildly at $\lambda_{\mathrm{id}}{=}0.2$.

\begin{table}[t]
\centering
\caption{\textbf{Identity-weight ($\lambda_{\mathrm{id}}$) ablation on FFHQ.} All-metric
BD-rate ($\%$) of our model at each $\lambda_{\mathrm{id}}$ against Ours
($\lambda_{\mathrm{id}}{=}0$) as the anchor. Negative $=$ our model needs that many fewer bits to match
the anchor at equal quality (better). Identity is the held-out mean (ArcFace, MagFace).}
\label{tab:ablation}
\small
\setlength{\tabcolsep}{4.5pt}
\vspace{5pt}
\begin{tabular}{@{}lrrrrrrr@{}}
\toprule
Setting & Identity & PSNR & MS-SSIM & LPIPS & DISTS & PatchFID & CleanFID \\
\midrule
Ours ($\lambda_{\mathrm{id}}{=}0$, anchor) & $0.0$ & $0.0$ & $0.0$ & $0.0$ & $0.0$ & $0.0$ & $0.0$ \\
\midrule
Ours ($\lambda_{\mathrm{id}}{=}0.05$) & $-33.7$ & $1.8$ & $-1.3$ & $4.1$ & $5.0$ & $2.0$ & $4.8$ \\
Ours ($\lambda_{\mathrm{id}}{=}0.1$)  & $-44.7$ & $3.8$ & $-0.8$ & $7.5$ & $8.8$ & $3.3$ & $9.3$ \\
Ours ($\lambda_{\mathrm{id}}{=}0.2$)  & $-53.8$ & $8.0$ & $1.3$ & $13.2$ & $14.9$ & $12.4$ & $16.3$ \\
\bottomrule
\addlinespace[2pt]
\multicolumn{8}{@{}r@{}}{\footnotesize\textit{$^{*}$Lower is better}}
\end{tabular}
\end{table}

\section{Additional qualitative results}
\label{app:qual}
\begin{figure}[p]
\centering
\includegraphics[width=\linewidth]{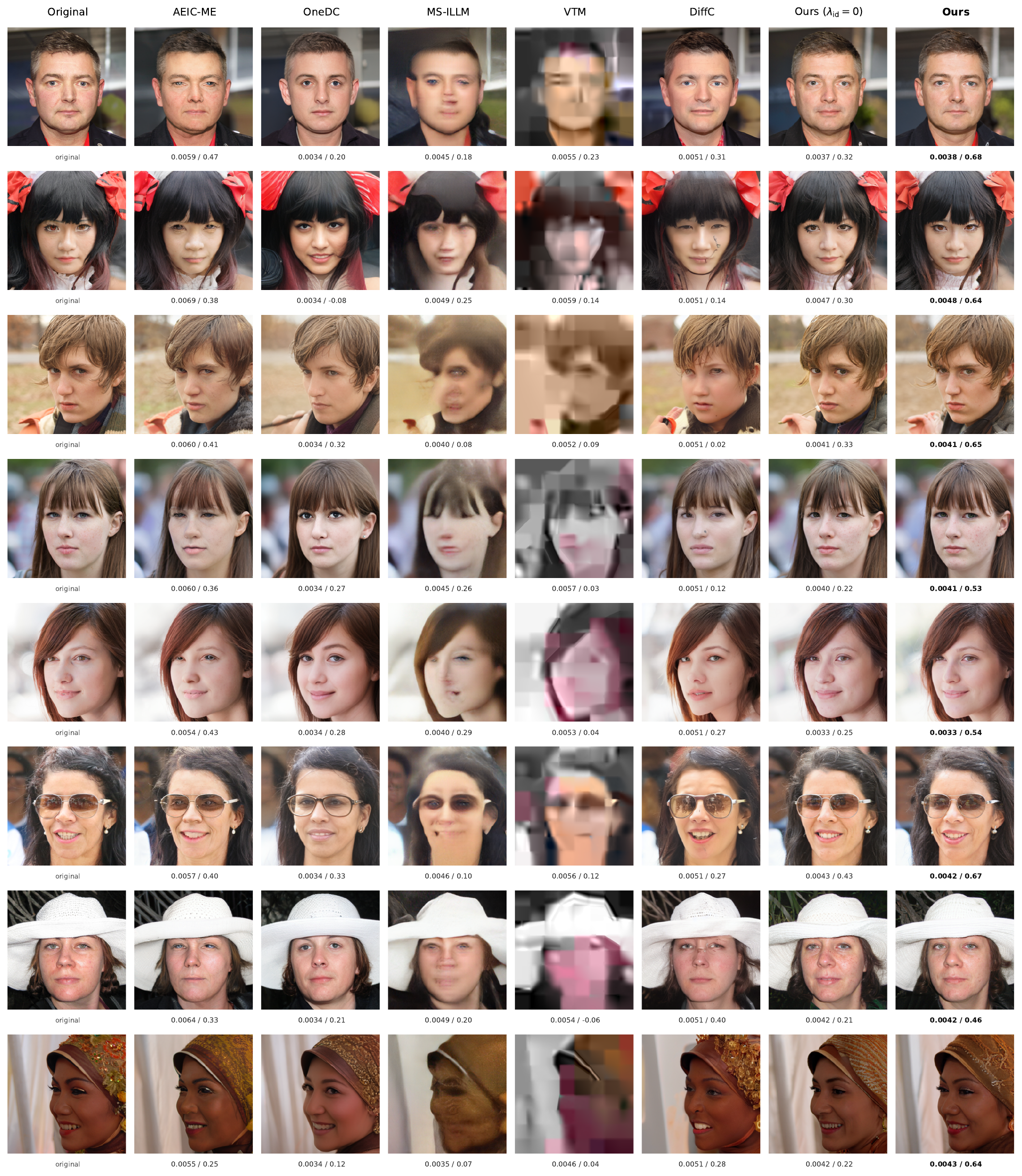}
\caption{\textbf{FFHQ reconstruction samples} (the first nine test images of the FFHQ test
split, excluding \texttt{00053}, which appears in Fig.~\ref{fig:teaser}).
Columns: Original / AEIC-ME / OneDC / MS-ILLM / VTM / DiffC / Ours ($\lambda_{\mathrm{id}}{=}0$) / Ours; each cell is annotated with
its \emph{per-image bpp / held-out MagFace} (OneDC and DiffC are fixed-rate here, hence a constant bpp).
Cells are downsampled to $256{\times}256$ for the figure.}
\label{fig:qual-app1}
\end{figure}

\begin{figure}[p]
\centering
\includegraphics[width=\linewidth]{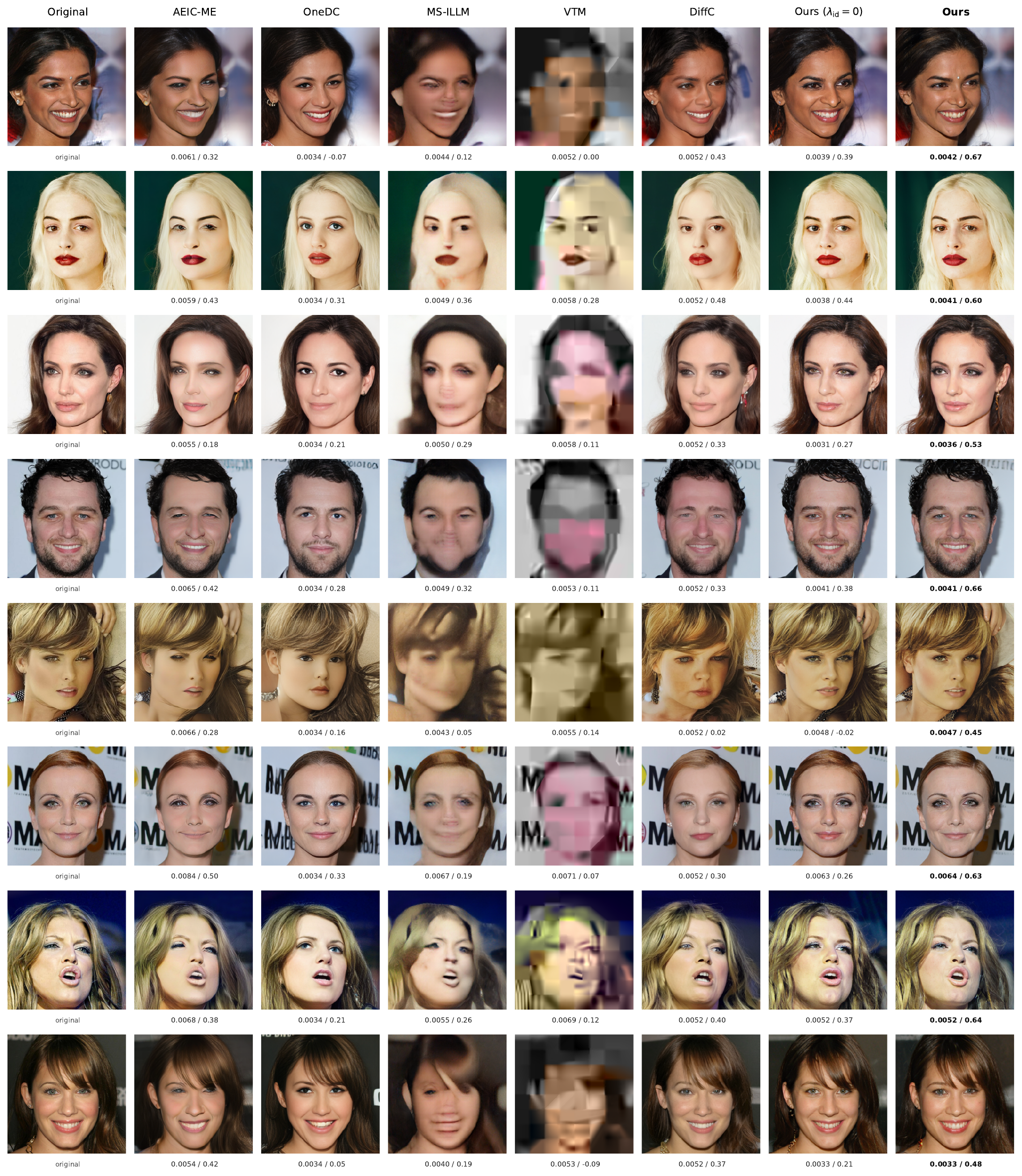}
\caption{\textbf{Cross-dataset (OOD) reconstruction samples on CelebA-HQ} (first eight test images,
\texttt{celebahq\_00000}--\texttt{00007}). Columns: Original / AEIC-ME / OneDC / MS-ILLM / VTM / DiffC /
Ours ($\lambda_{\mathrm{id}}{=}0$) / Ours; each cell is annotated with its \emph{per-image bpp / held-out MagFace} (OneDC and DiffC are
fixed-rate here, hence a constant bpp). Our model is trained only on FFHQ. Cells are downsampled to
$256{\times}256$ for the figure.}
\label{fig:qual-chq}
\end{figure}

Figs.~\ref{fig:qual-app1} and~\ref{fig:qual-chq} show extreme-low-bitrate
reconstructions on eight test images of each dataset (columns:
Original / AEIC-ME~\citep{zhang2025ultra} / OneDC~\citep{xue2025onedc} / MS-ILLM~\citep{muckley2023msillm} / VTM~\citep{bross2021overview} / DiffC~\citep{vonderfecht2025diffc} / Ours ($\lambda_{\mathrm{id}}{=}0$) / Ours; each cell annotated \emph{bpp / held-out MagFace} identity similarity). All reconstructions are native $512^2$; our model preserves identity at a
comparable extreme-low rate while competitors drift or degrade. Where OneDC appears at a lower
bitrate than ours, note that its rate ladder is sparse: its next operating point
($0.0106$\,bpp, $2.3\times$ ours) still attains a lower test-set held-out identity than ours at
$0.0045$\,bpp ($0.550$ vs.\ $0.586$ ArcFace~\citep{deng2019arcface}).

% ---- Cross-dataset (CelebA-HQ / OOD) qualitative ----

\section{Additional GFVC results}
\label{app:gfvc}
\begin{figure}[t]
\centering
\includegraphics[width=\textwidth]{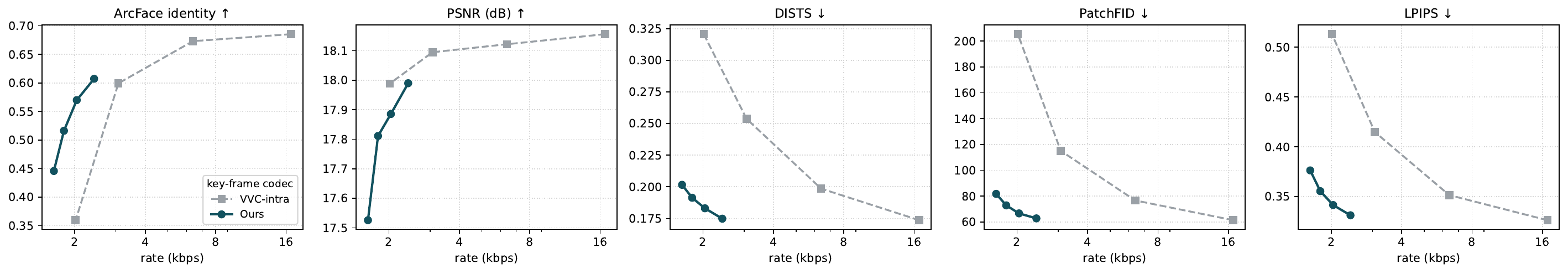}
\caption{\textbf{GFVC key-frame-swap rate--distortion} (FOMM backbone, pooled over the $33$ official
CTC sequences, $512^2$ Class C\&D). Total video bitrate vs.\ each metric; VVC-intra
QP\,$\{22,32,42,52\}$ (anchor) vs.\ our $\lambda$ sweep.}
\label{fig:gfvc-rd}
\end{figure}

\begin{figure}[p]
\centering
\includegraphics[width=\textwidth]{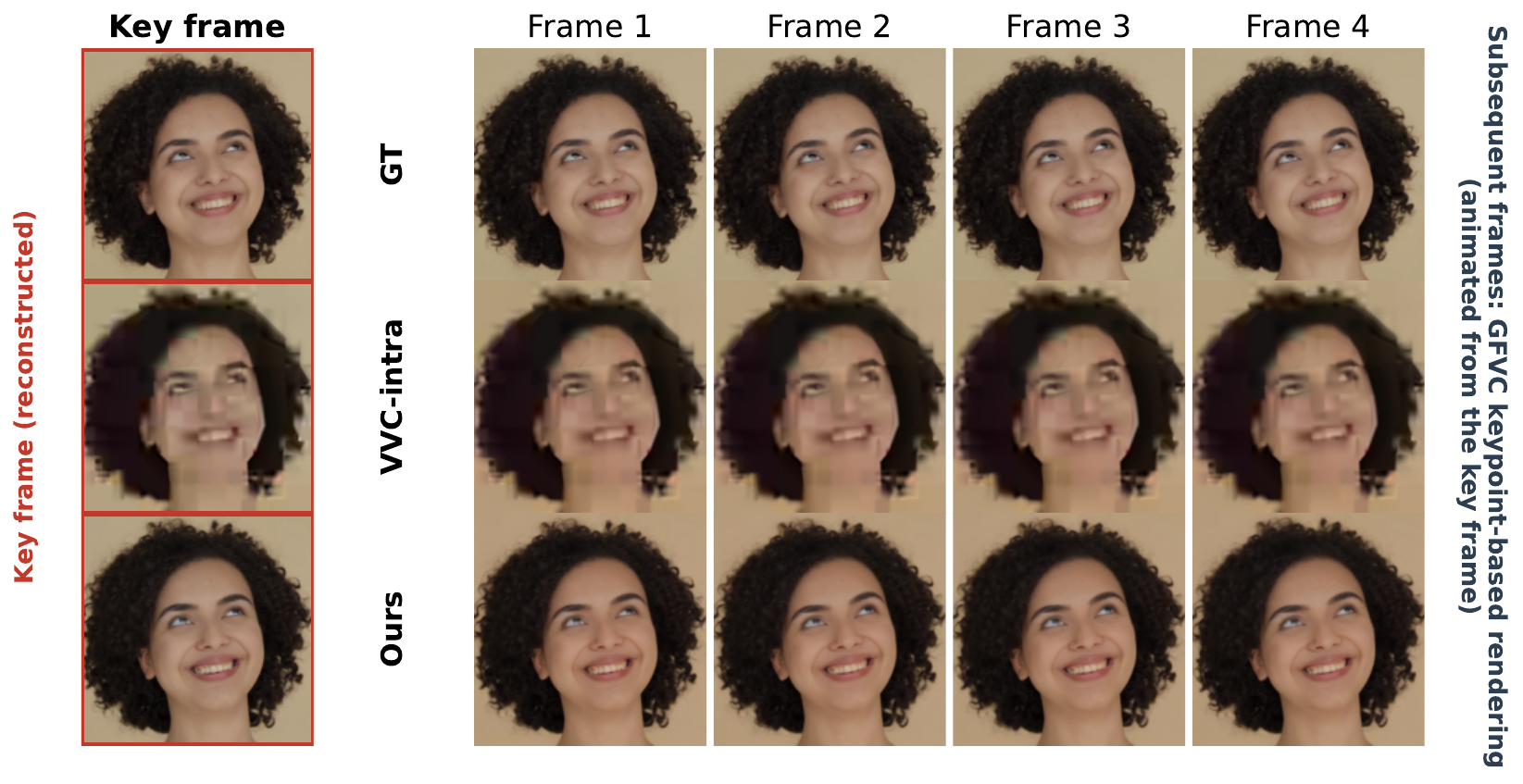}\\[10pt]
\includegraphics[width=\textwidth]{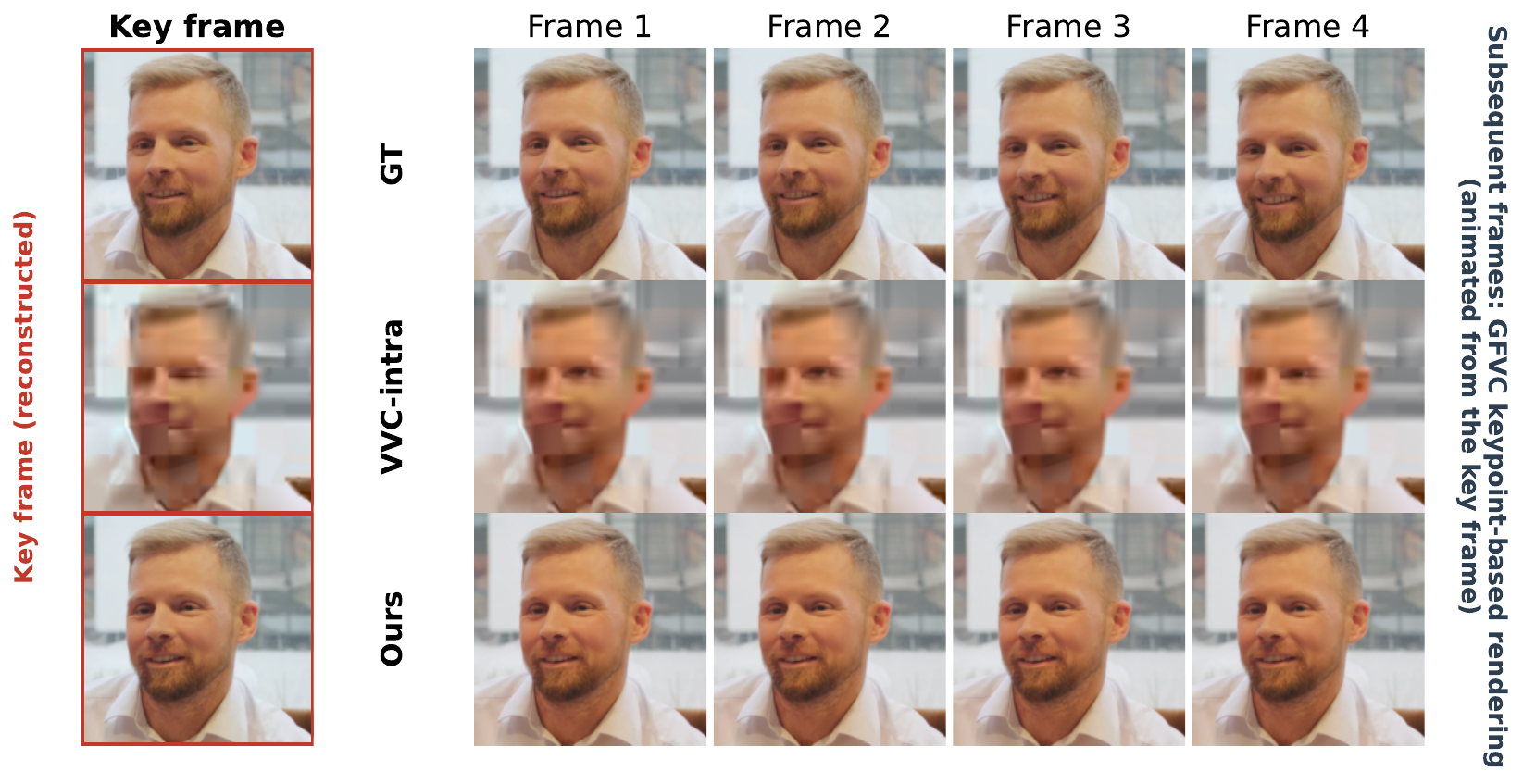}
\caption{\textbf{GFVC key-frame replacement, two further sequences.}
\emph{Top:} ClassC\_011 (comparable total rate $1.50$ vs.\ $1.73$~kbps; VVC-intra ArcFace $0.25$ /
PatchFID $165$, ours ArcFace $0.62$ / PatchFID $48$). \emph{Bottom:} ClassD\_006 ($1.99$ vs.\ $2.17$~kbps;
VVC-intra ArcFace $0.44$ / PatchFID $302$, ours ArcFace $0.74$ / PatchFID $85$). Only the key frame is
image-compressed (VVC-intra middle row / ours bottom row); the remaining frames are GFVC keypoint
renderings animated from it. Frames shown at $256{\times}256$.}
\label{fig:gfvc-app}
\end{figure}

Fig.~\ref{fig:gfvc-rd} gives the rate--distortion curves behind the BD-rate figures in
Sec.~\ref{sec:ext-gfvc}: pooled over the $33$ CTC sequences, replacing the VVC-intra key frame
with our codec (both followed by the same FOMM \citep{siarohin2019fomm} animation backbone) shifts the whole clip's RD curve,
with large gains in identity (ArcFace~\citep{deng2019arcface}) and perceptual/distributional quality (DISTS~\citep{ding2022dists}, PatchFID~\citep{mentzer2020hific}, LPIPS~\citep{zhang2018lpips}) at a
fraction of the rate, while PSNR is comparable ($\approx\!18$~dB). Fig.~\ref{fig:gfvc-app} shows two
further sequences: as in the main text, only the key frame is image-compressed -- by VVC-intra
(middle row) or our identity-aware codec (bottom row); the remaining frames are GFVC keypoint
renderings animated from it.

\section{Limitations: qualitative examples}
\label{app:limits}
\begin{figure}[t]
\centering
\begin{minipage}[b]{0.25\linewidth}\centering
\includegraphics[trim=0 -30 0 -15, clip, height=6.5cm]{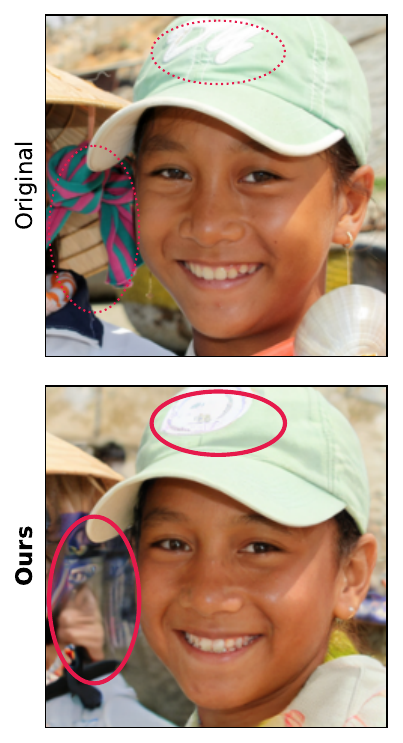}\\[2pt]
{\footnotesize (a) Non-face hallucination}
\end{minipage}\hfill
\begin{minipage}[b]{0.70\linewidth}\centering
\includegraphics[trim=0 0 -15 0, clip, height=6.5cm]{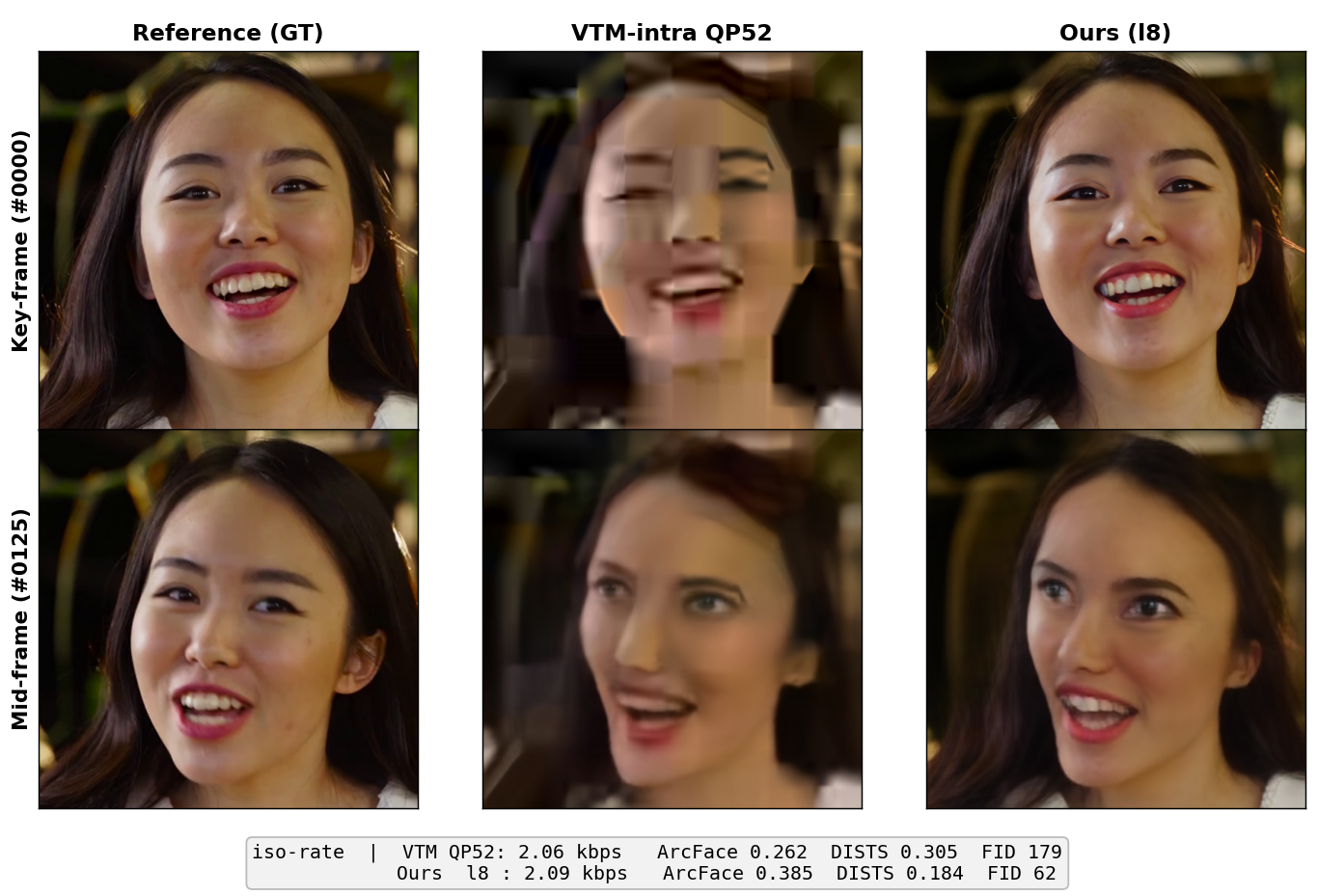}\\[2pt]
{\footnotesize (b) GFVC inter-frame warping (backbone, not our codec)}
\end{minipage}
\caption{\textbf{Limitations.} \textbf{(a)} Non-face content is still synthesized: the cap logo and
the region left of the face (red circles) are re-synthesized, while the face identity is preserved.
\textbf{(b)} A GFVC mid-frame (\#0125): the animation backbone's keypoint warping distorts the face
under large motion -- a backbone limitation, not our intra codec.}
\label{fig:limits}
\end{figure}

Fig.~\ref{fig:limits} illustrates the two limitations discussed in Sec.~\ref{sec:limits}:
non-face hallucination by our intra codec (a) and inter-frame warping by the GFVC backbone (b).

\begin{figure}[t]
\centering
\includegraphics[width=\textwidth]{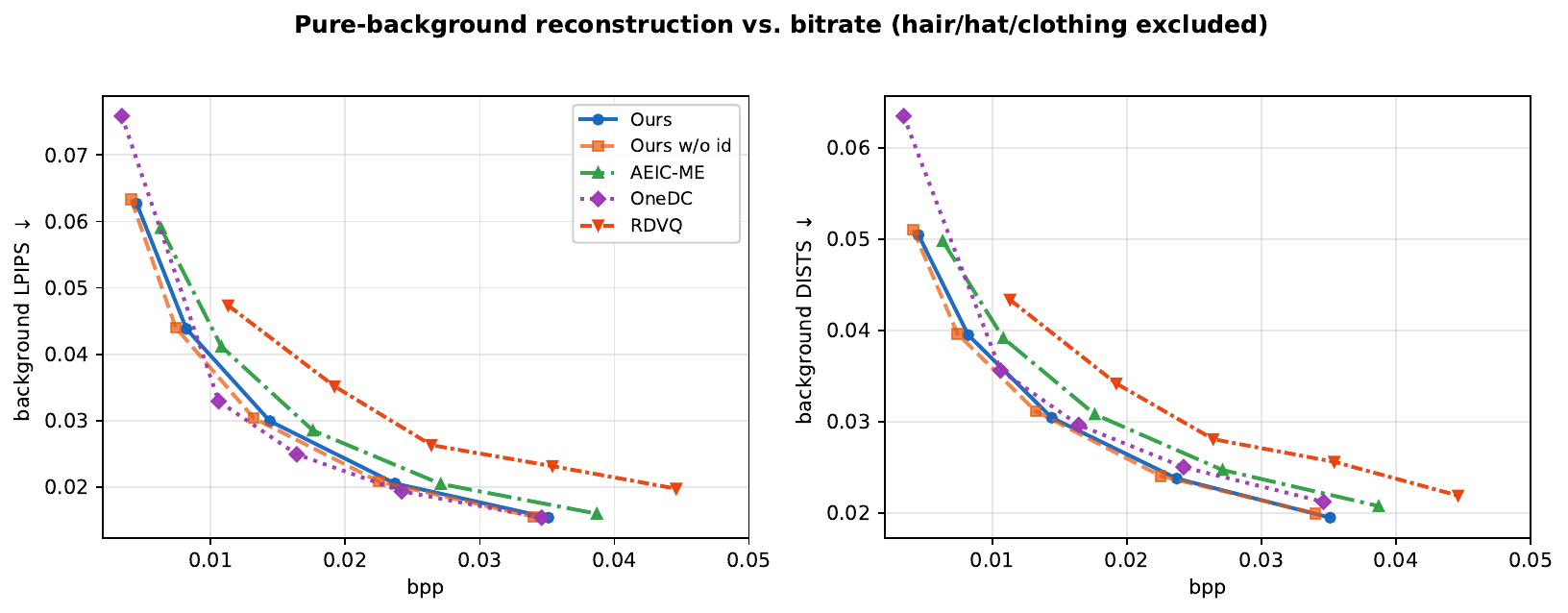}
\caption{\textbf{Pure-background rate--distortion (hair/hat/clothing excluded), $500$-image FFHQ
subset.} Background-region LPIPS (left) and DISTS (right) against bitrate; lower is better. Our codec
(with and without the identity loss, which overlap) deviates less than AEIC-ME and RDVQ and matches
OneDC, indicating our model does not hallucinate non-face content more than other generative codecs,
and the identity loss adds none.}
\label{fig:bg-rd}
\end{figure}

\textbf{Non-face hallucination is generic to generative codecs.} To check that the qualitative
effect of Fig.~\ref{fig:limits}(a) is not specific to our codec, we quantify it over the
\emph{pure-background} region only -- CelebAMask-HQ label \emph{background}, with hair, hat, and
clothing excluded so that regions our identity supervision indirectly helps do not confound the
comparison. On a $500$-image FFHQ subset we parse each ground-truth image, restrict all metrics to
the background mask, and report background LPIPS~\citep{zhang2018lpips} and DISTS~\citep{ding2022dists} against bitrate (Fig.~\ref{fig:bg-rd}).
The picture is unambiguous: our codec deviates from the true background \emph{less} than AEIC-ME~\citep{zhang2025ultra} and
RDVQ~\citep{jiang2026rdvq} across the whole rate range and is on par with OneDC~\citep{xue2025onedc}, so it is not a worse offender than other
generative codecs. Most tellingly, the curves for our model \emph{with} and \emph{without} the
identity loss are essentially identical -- the identity objective neither causes nor worsens
non-face hallucination; the effect is a property of extreme-low-rate generative decoding shared by
all codecs in this class. (A background sharpness ratio near one for every codec confirms the
non-face region is \emph{synthesized}, i.e.\ hallucinated, rather than blurred away.)

\begin{figure}[p]
\centering
\includegraphics[width=\linewidth]{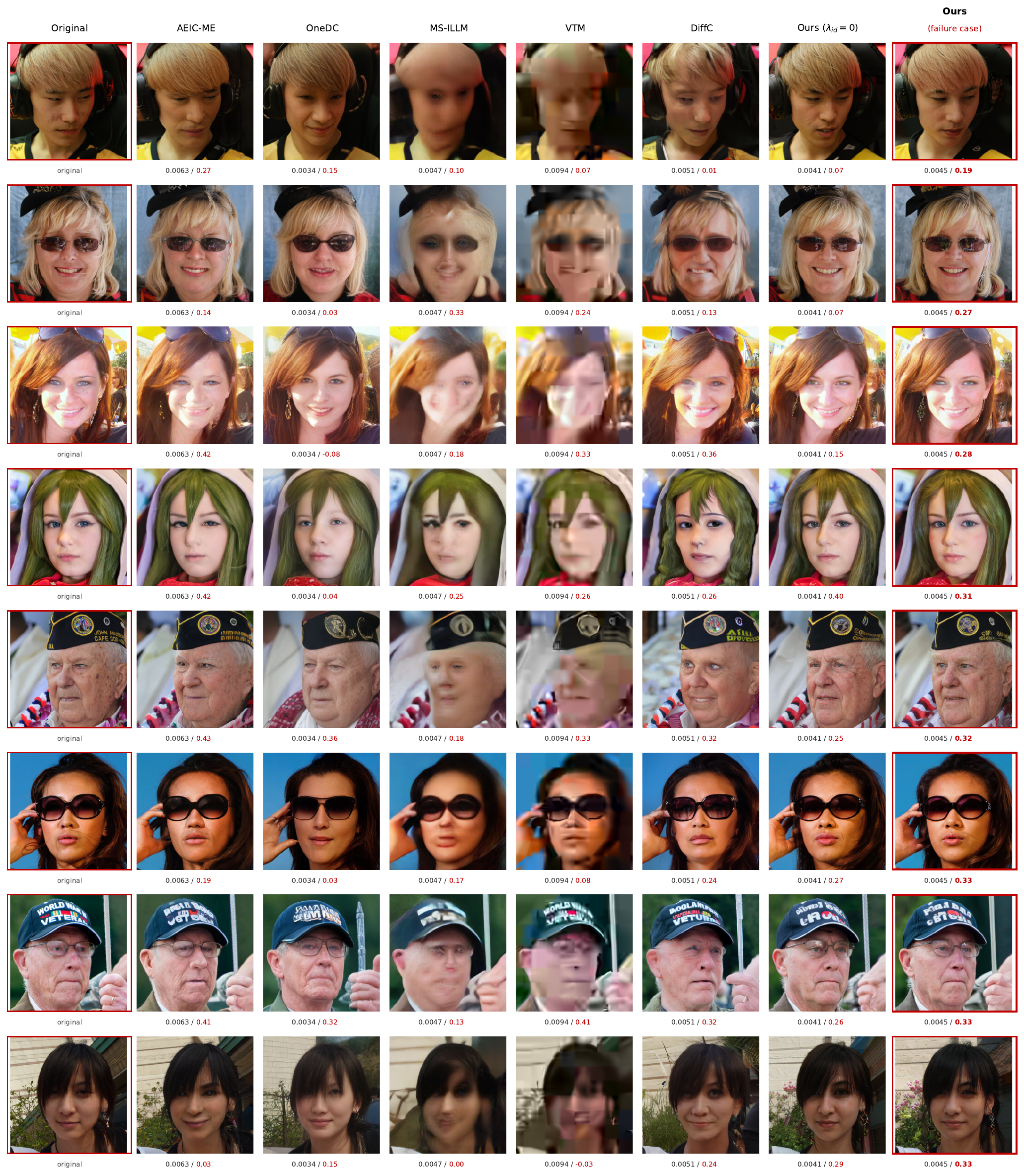}
\caption{\textbf{Failure cases: the eight lowest-identity reconstructions} ($\lambda_{\mathrm{rate}}{=}32$,
${\approx}0.004$ bpp), ranked by held-out MagFace with a fixed $0.75$
center-crop (no detector, so occlusion/pose cannot create a detection-failure artifact). Columns:
Original / AEIC-ME / OneDC / MS-ILLM /
VTM / DiffC / Ours ($\lambda_{\mathrm{id}}{=}0$) / Ours; each cell is annotated with
its \emph{bpp / MagFace} (in red). The generative codecs synthesize a plausible but \emph{different}
person while VTM/MS-ILLM over-smooth; the identity loss usually helps yet does not fully close the gap
on these hardest cases. Cells are downsampled to $256{\times}256$ for the figure.}
\label{fig:failure-grid}
\end{figure}

\textbf{Residual identity drift at the extreme-low rate.} The identity loss reduces but does not
\emph{eliminate} drift. Fig.~\ref{fig:failure-grid} shows the eight FFHQ test images with the
\emph{lowest} reconstructed identity under our model at $\lambda_{\mathrm{rate}}{=}32$
(${\approx}0.004$ bpp). Even with the loss these reconstruct as high-quality but perceptually
\emph{different} people (identity ${\sim}0.2$--$0.3$ vs.\ a test-set mean of $0.62$); the loss still
helps on most of them over the loss-free model, though a residual gap remains and one case is
marginally worse with the loss. Such cases are rare --- \rev{$120$} of $3{,}500$ fall below an identity
of $0.45$ --- and cluster at unusual expression, lighting, or heavy accessories.

We rank and annotate identity here with \emph{MagFace}~\citep{meng2021magface} using a \emph{fixed}
$0.75$ center-crop (\emph{no} face detector), for two reasons. First, MagFace is held out from
training --- the loss supervises only CurricularFace~\citep{huang2020curricularface} --- so the
ranking is not circular. Second, our default identity eval extracts embeddings via insightface
\emph{detection}, which fails on tightly-cropped, occluded, or large-pose faces and then returns a
near-zero \emph{detection-failure} cosine that is a metric artifact rather than identity drift; a
fixed center-crop --- valid because these faces are FFHQ-aligned --- always embeds the visible face
consistently, so a low cosine reflects genuine drift. (Ranking by the detection-based metric instead
surfaces occlusion artifacts --- sunglasses, hands, poles --- not true failures.)

\section{Resolution-agnostic (multi-resolution) rate--distortion}
\label{app:multires}
The codec is made \emph{resolution-agnostic} by a multi-resolution finetune: at each step one
training resolution is drawn from $\{256,384,512,640,768,896,1024\}$ (weighted toward the $512$
anchor and the $256/1024$ ends) and the whole batch is downsampled to it on the fly, while a
zero-initialised per-block \emph{resolution FiLM} --- conditioned on a continuous scale
$s{=}\log_2\!\sqrt{HW}/512$ --- adapts the codec across resolutions at no transmitted cost (the
decoder recomputes $s$ from the signalled $(H,W)$). One such model replaces a family of
per-resolution codecs.

\begin{figure}[t]
\centering
\includegraphics[width=\textwidth]{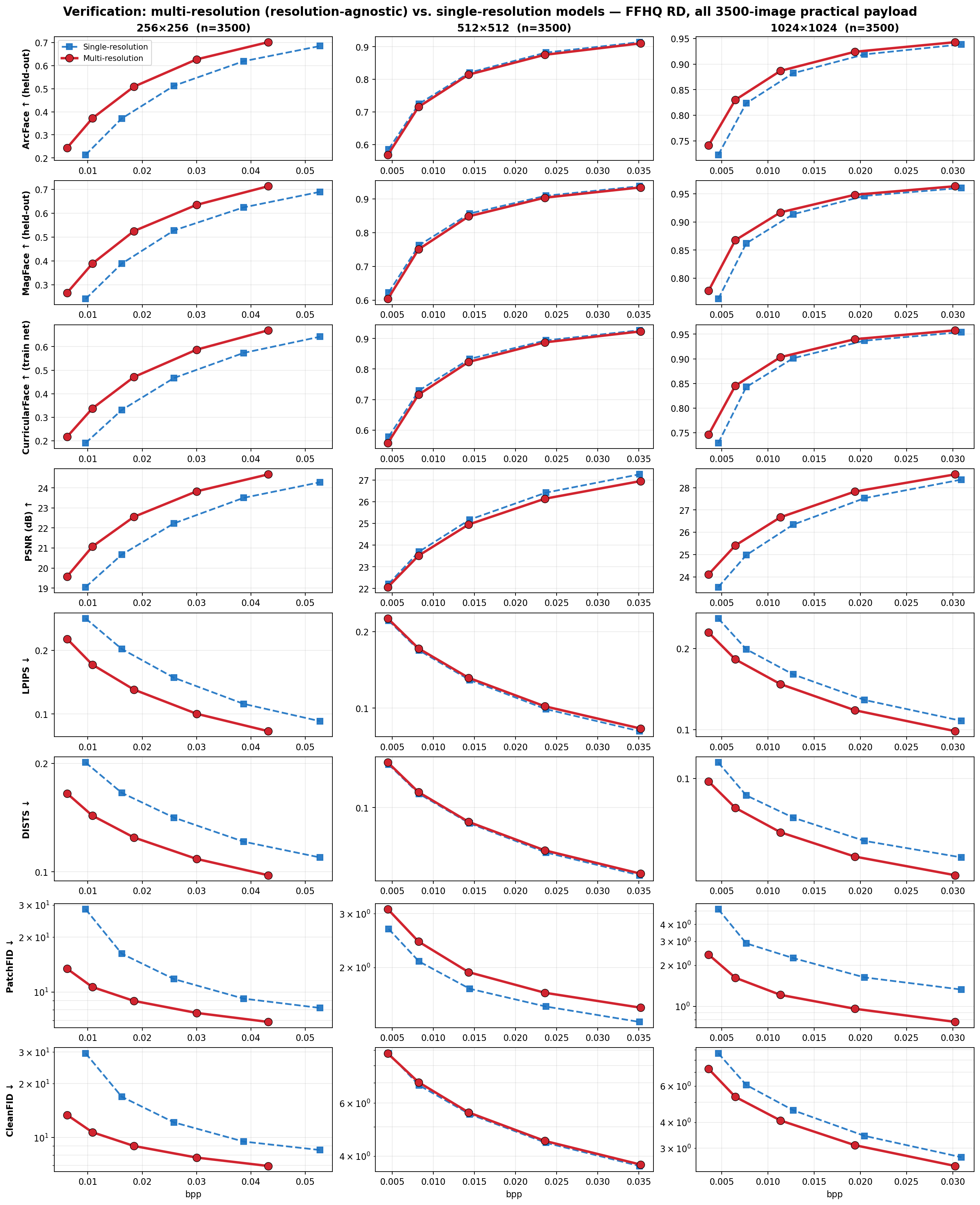}
\caption{\textbf{One resolution-agnostic model vs.\ dedicated single-resolution codecs} (FFHQ, full
$3{,}500$-image test set, practical bitrate). Red $=$ the single multi-resolution
model; blue dashed $=$ per-resolution codecs (one finetune per scale, no resolution conditioning).
At $512$ they coincide (the single-resolution codec is ahead by ${\lesssim}0.3$~dB PSNR only); at
$256$ and $1024$ the multi-resolution model is better on \emph{every} metric, PSNR included.}
\label{fig:multires-verify}
\end{figure}

\textbf{Single model vs.\ dedicated per-resolution codecs.} Fig.~\ref{fig:multires-verify} isolates
the cost of resolution-agnosticism itself: the one multi-resolution model against five dedicated
single-resolution codecs (each finetuned and evaluated at a single fixed scale with no resolution
conditioning), on the \emph{full} $3{,}500$-image test set at practical bitrate at all three
resolutions. At the $512$ anchor the two coincide --- identity and perceptual curves overlap and the
single-resolution codec leads by only ${\lesssim}0.3$~dB PSNR. At $256$ and $1024$ the
multi-resolution model \emph{dominates} the single-resolution ones on every axis --- identity
(ArcFace, MagFace, CurricularFace), perceptual (LPIPS, DISTS, PatchFID, CleanFID), \emph{and} PSNR
--- so one scale-invariant model is not merely as good as a codec family but strictly better away
from the anchor, consistent with multi-scale training regularising the ultra-low-rate regime.

\begin{figure}[t]
\centering
\includegraphics[width=\textwidth]{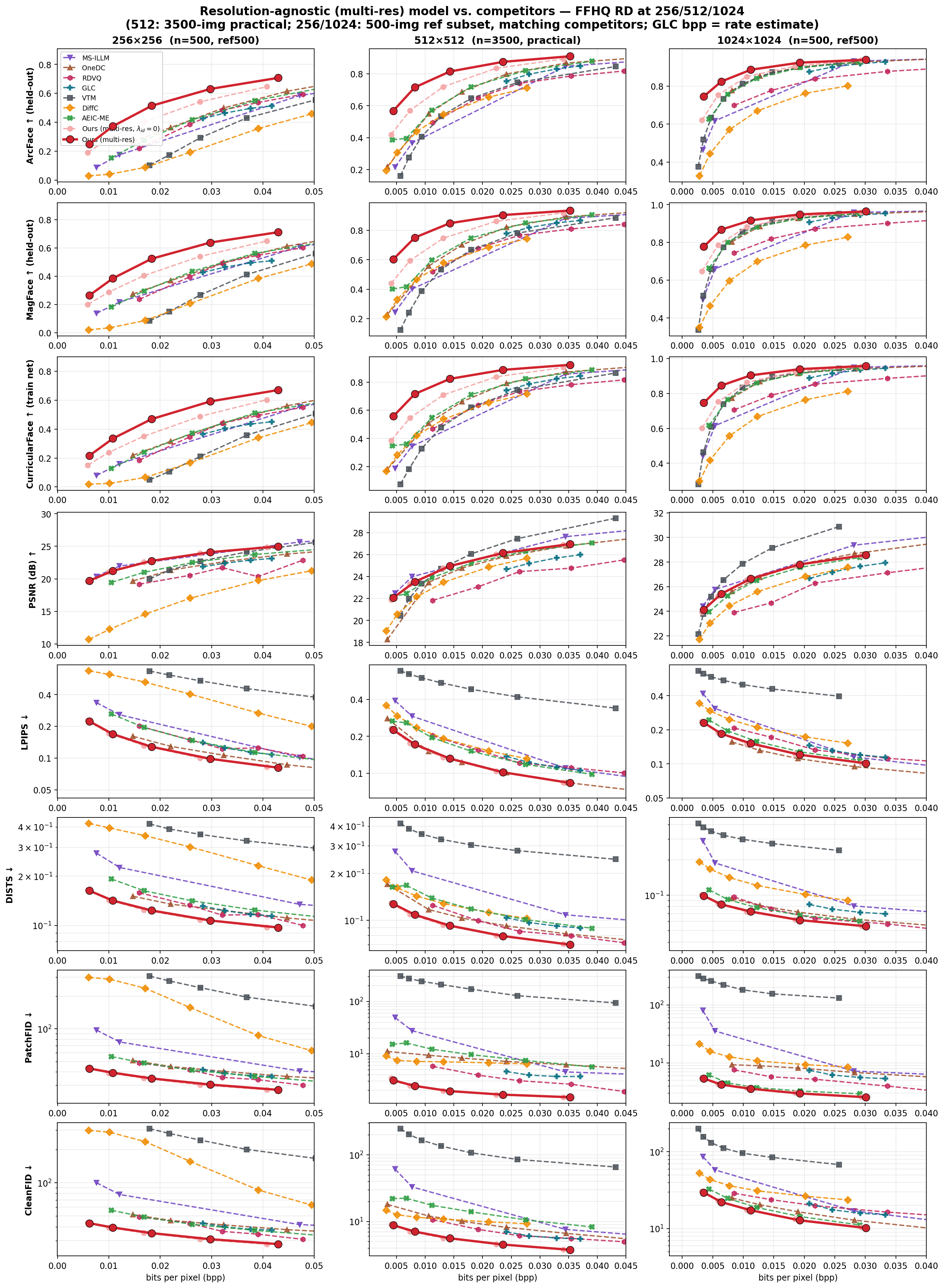}
\caption{\textbf{Resolution-agnostic (multi-res) model vs.\ competitors --- FFHQ rate--distortion
at $256/512/1024$.} Held-out identity (ArcFace, MagFace), the training-net CurricularFace, and
distortion/perceptual metrics against bitrate; red is our single multi-resolution
model and the lighter-red dashed curve is the \emph{same} model trained without the identity loss
($\lambda_{\mathrm{id}}{=}0$): the loss lifts identity (largest at low rate) while leaving PSNR within
$0.2$~dB and the perceptual/distributional metrics on the id-off curve --- near-free at every resolution.
Sample basis per panel as in the text ($512$: $3{,}500$-image practical; $256/1024$:
$500$-image reference subset matching the competitors). Finetuned competitor variants are excluded;
GLC's bitrate is its rate estimate (App.~\ref{app:competitors}).}
\label{fig:multires-rd}
\end{figure}

\begin{figure}[t]
\centering
\includegraphics[width=\textwidth]{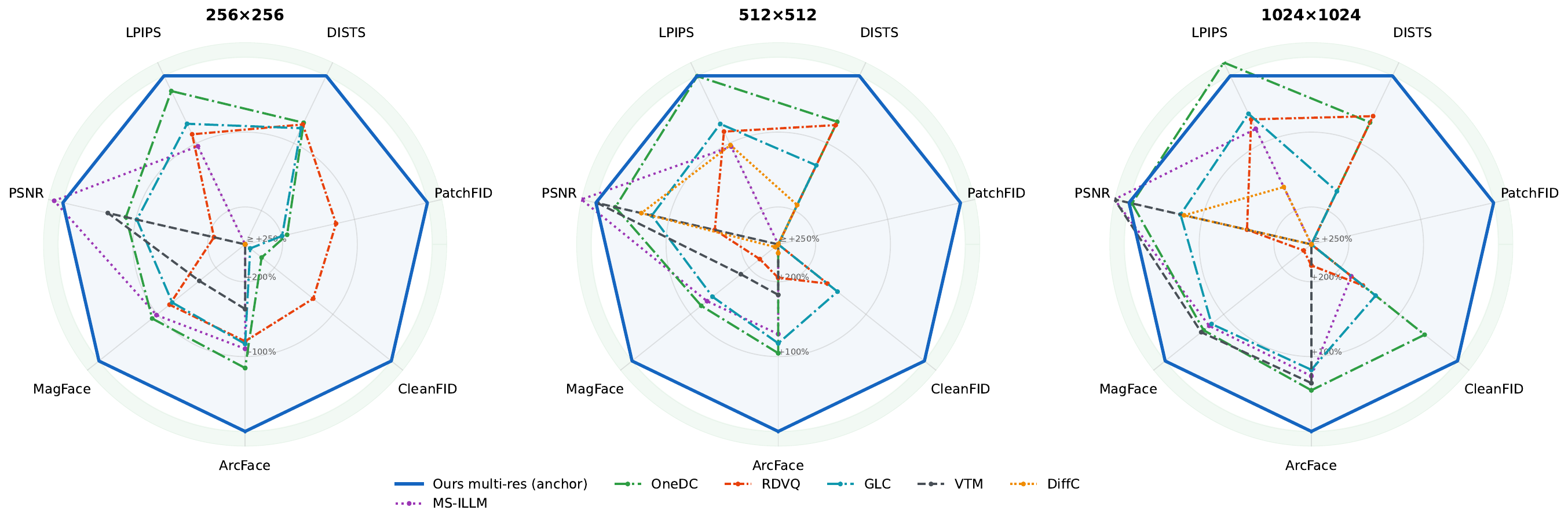}
\caption{\textbf{Per-resolution BD-rate radar, multi-res model as anchor.} Each axis is a metric;
the blue ring is the multi-resolution model ($0\%$). A competitor plotted \emph{inside} the ring
needs \emph{more} bitrate to match our quality on that axis; outside means less (capped at
$+250\%$). Held-out identity and perceptual axes are dominated at every resolution; PSNR is the
only axis where competitors can sit outside the ring, consistent with our identity-first objective
(we trade pixel fidelity for identity). BD-rate is the Bj{\o}ntegaard integral of $\log$-bitrate
over the measured quality overlap, interpolated with a \emph{monotone piecewise-cubic Hermite}
(PCHIP) spline rather than a single global cubic: on the competitors' sparse $4$--$5$-point rate
ladders a global cubic overshoots (Runge) when integrated across a measurement gap, whereas the
shape-preserving PCHIP stays between the measured points (on densely sampled axes the two agree).
An axis with no measured competitor operating point inside the overlap is omitted rather than
extrapolated.}
\label{fig:multires-radar}
\end{figure}

Figure~\ref{fig:multires-rd} evaluates this single model against competitors --- MS-ILLM~\citep{muckley2023msillm},
OneDC~\citep{xue2025onedc}, RDVQ~\citep{jiang2026rdvq}, GLC~\citep{jia2024generative}, and VTM~\citep{bross2021overview} --- at $256/512/1024$; Fig.~\ref{fig:multires-radar}
summarises the same as a per-resolution BD-rate radar with the multi-res model as the anchor. To
keep each panel a matched comparison, $512$ uses the full $3{,}500$-image test set with practical
(real-payload) bitrate, while $256$ and $1024$ use the $500$-image reference subset on which the
competitors were evaluated; released/pretrained competitor variants only (finetuned versions
excluded); bitrate accounting follows App.~\ref{app:competitors} (GLC alone uses its
entropy-model rate estimate). Across all three resolutions the resolution-agnostic model leads on
the held-out identity metrics (ArcFace, MagFace) and the perceptual/distortion metrics (LPIPS,
DISTS, PatchFID, CleanFID) at ultra-low bitrate, and is competitive on PSNR --- in the radar every
competitor lies inside the anchor ring (i.e.\ needs more bitrate to match our quality) on nearly
every non-PSNR axis. Fig.~\ref{fig:multires-rd} also carries the same model trained \emph{without} the
identity loss ($\lambda_{\mathrm{id}}{=}0$, lighter curve): the loss remains near-free across the whole
$256$--$1024$ range --- it lifts all three identity metrics (ArcFace, MagFace, CurricularFace; largest at
low rate, e.g.\ ${+}0.15$--$0.17$ ArcFace/MagFace at the lowest rate, tapering to ${\sim}0.02$ at the
highest) while PSNR stays within $0.2$~dB and the perceptual/distributional metrics stay on the id-off
curve at every resolution.

% =========================================================================
\section{In-the-wild large-face operation}
\label{app:inthewild}
The main-set and CelebA-HQ evaluations use aligned crops; here we stress the codec on
\emph{unconstrained, large, mixed-resolution} faces from the open web.

\textbf{Data.} We use \textbf{Flickr-2W}, a $2017$ crawl of $20{,}745$ natural Flickr photographs.
Individual file timestamps predate the FFHQ release by ${\sim}1.5$ years, and matching the $20{,}727$
Flickr photo-ids against the official FFHQ metadata yields \emph{zero} shared photos --- so this set
is causally independent of our FFHQ training data and serves as an unseen-identity generalization
test. We keep only photographs containing exactly one detected face and crop a square at the FFHQ face ratio
($\text{face}{=}0.272$ of the frame, background included), \emph{pose-preserved} (no similarity
alignment, so the crop stays in-the-wild) and constant-padded (mid-grey) at the borders, resized to the FFHQ-equivalent
resolution rounded to a codec-valid multiple of $64$. Keeping only faces whose effective resolution
lands in $[256,1024]$ gives \textbf{$3{,}619$ single-face crops} spanning $256$--$1024$ (mode ${\sim}320$)
--- a genuinely large-face regime, complementary to the tiny aligned crops of CPLFW/CFP.

\textbf{Protocol.} There are no identity labels, so identity is measured \emph{orig-vs-reconstruction}:
the ArcFace embedding of the reconstruction against that of the original crop. We report two crop
protocols that bracket registration sensitivity: (i) a \emph{margin-$0.6$ fixed bbox} using the same
$5$-point landmarks for original and reconstruction (registration-sensitive, pixel-aligned), and
(ii) \emph{norm\_crop}, which re-detects and similarity-aligns each reconstruction independently and
penalises a non-detected reconstruction with $\cos{=}0$ (registration-invariant; $3{,}601/3{,}619$
originals detect). Competitors follow the in-the-wild recipe of App.~\ref{app:competitors}: OneDC,
AEIC-ME, VTM (VVC all-intra), MS-ILLM and GLC, each swept over its rate ladder at native resolution.
RDVQ and DiffC are excluded because they cannot ingest mixed native resolutions in one pass (DiffC
resizes every image to a fixed square, which would break the shared-landmark protocol), matching
their absence from the \rev{small-face comparison of App.~\ref{app:smallface}}.

\begin{figure}[t]
\centering
\includegraphics[width=0.5\textwidth]{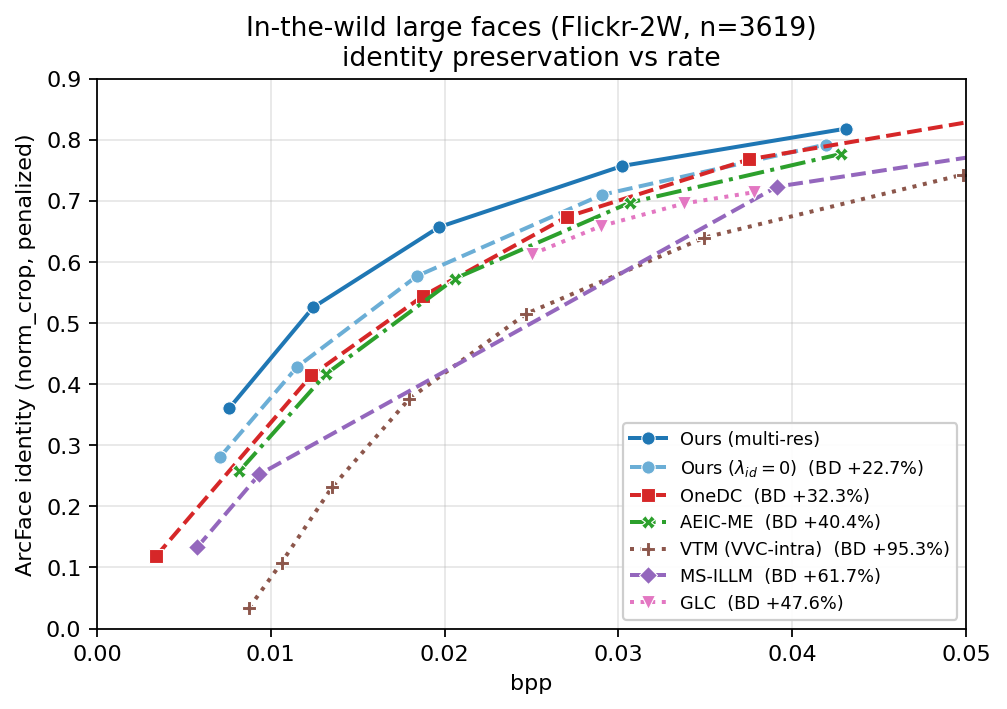}
\caption{\textbf{In-the-wild large-face rate--distortion (Flickr-2W, $n{=}3{,}619$ single-face, native
$256$--$1024$).} Orig-vs-reconstruction ArcFace identity vs.\ bitrate under the registration-invariant
norm\_crop protocol (each reconstruction re-detected and similarity-aligned independently;
non-detections penalised); blue is our single resolution-agnostic model. It leads
every competitor across the operating range; per-competitor BD-rate vs.\ ours (more bitrate to match
our identity) is in the legend. The light-blue dashed curve is the same model without the identity loss
($\lambda_{\mathrm{id}}{=}0$): the loss adds a $22.7\%$ identity BD-rate margin, yet even the id-off model
already beats every competitor.}
\label{fig:inthewild-rd}
\end{figure}

\begin{figure}[t]
\centering
\includegraphics[width=\textwidth]{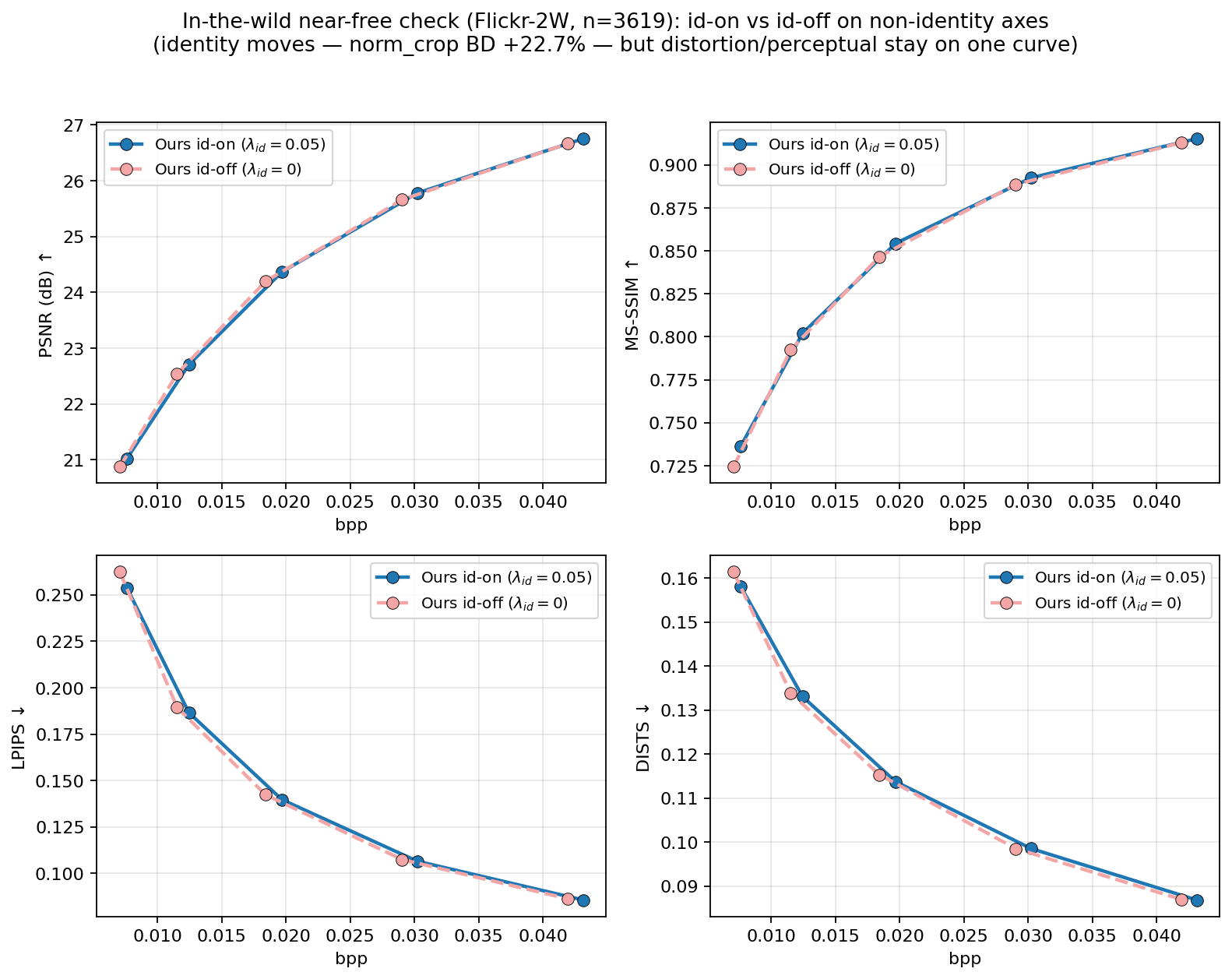}
\caption{\textbf{Near-free in-the-wild (Flickr-2W, $n{=}3{,}619$): identity loss on vs.\ off on the
\emph{non-identity} axes.} PSNR/MS-SSIM/LPIPS/DISTS vs.\ bitrate for the resolution-agnostic model with
($\lambda_{\mathrm{id}}{=}0.05$) and without ($\lambda_{\mathrm{id}}{=}0$) the identity loss. The two
curves overlap on every quality axis ($|\Delta\mathrm{PSNR}|{\le}0.17$~dB, $|\Delta\mathrm{LPIPS}|{\le}0.009$,
$|\Delta\mathrm{DISTS}|{\le}\rev{0.004}$), while identity alone moves (BD $+22.7\%$, Fig.~\ref{fig:inthewild-rd}).
\rev{Both arms are compared at equal $\lambda_{\mathrm{rate}}$, as in Sec.~\ref{sec:exp-main}.}}
\label{fig:inthewild-nearfree}
\end{figure}

\begin{figure}[t]
\centering
\includegraphics[width=\textwidth]{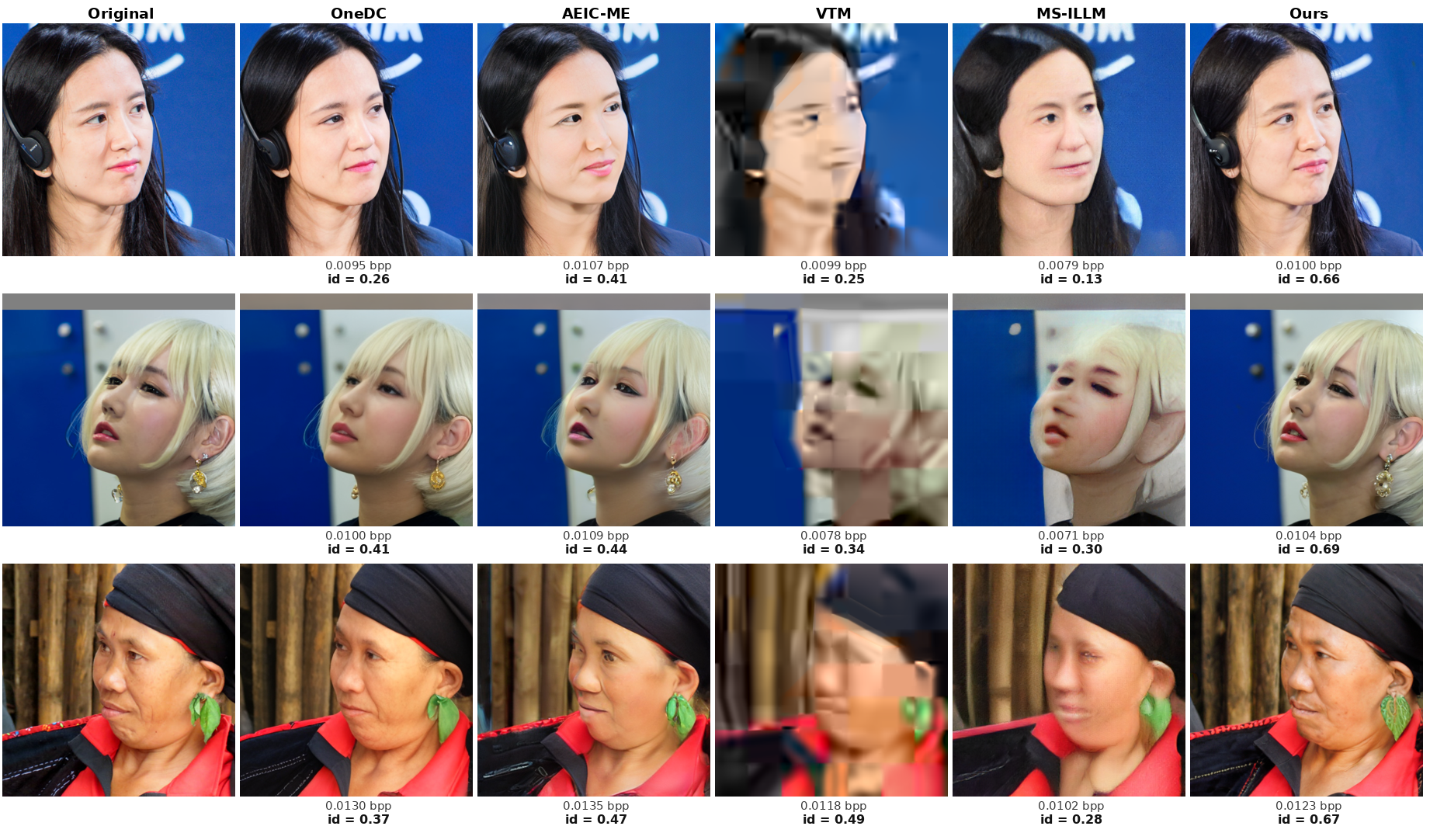}
\caption{\textbf{In-the-wild side-view examples.} Three large unaligned faces (rows); each column is a
codec at comparable ultra-low bitrate (${\approx}0.01$~bpp). Our codec preserves the side-view
identity-bearing structure (eyes, nose bridge, jawline), whereas OneDC and AEIC-ME re-frontalise the
head into a plausible but \emph{different} person, VTM collapses into blocking, and MS-ILLM blurs the
face away. GLC is omitted from this visual comparison because its lowest available rate is more than
$2\times$ that of the other codecs, which precludes a rate-matched panel. The per-image bitrate and
orig-vs-recon ArcFace cosine (norm\_crop) are printed below each cell; Ours has the highest identity in
every row.}
\label{fig:inthewild-visual}
\end{figure}

\textbf{Result.} Our resolution-agnostic model --- with no in-the-wild finetuning --- leads on identity
at every matched bitrate (Fig.~\ref{fig:inthewild-rd}). With our model as the BD-rate anchor and integrating
over the measured overlap (PCHIP, App.~\ref{app:competitors}), OneDC needs
$32.3\%$ (norm\_crop) and $19.7\%$ (margin-$0.6$) more bits to match our identity; AEIC-ME needs $40.4\%$ and $54.2\%$ more, and
the margins over GLC ($47.6\%$/$73.9\%$), MS-ILLM ($61.7\%$/$97.8\%$) and VTM ($95.3\%$/$194.2\%$;
norm\_crop/margin-$0.6$) are larger still. The gap is largest precisely in this
large-unaligned regime --- wider than on the small aligned CPLFW/CFP crops --- indicating that the
identity advantage is not an artifact of aligned evaluation but survives, and grows, under
in-the-wild pose and scale. Figure~\ref{fig:inthewild-visual} shows side-view cases where our
reconstruction preserves the person's identity at ultra-low rate while OneDC and the other baselines
drift to a plausible but visibly \emph{different} person. The identity gain is \emph{near-free} in this
in-the-wild regime as well: the same model trained without the loss ($\lambda_{\mathrm{id}}{=}0$) traces
the \emph{same} PSNR/MS-SSIM/LPIPS/DISTS rate--distortion curves (Fig.~\ref{fig:inthewild-nearfree};
$|\Delta\mathrm{PSNR}|{\le}0.17$~dB, the perceptual axes indistinguishable), so identity is the only
axis that moves. \rev{The comparison is at equal rate weight $\lambda_{\mathrm{rate}}$, where the
identity-loss model spends a few percent more bits; we did not repeat the matched-bitrate control of
Table~\ref{tab:isobpp-global} here, so the small cost it shows on the non-identity axes may well
apply in this regime too.}

% =========================================================================
\section{\texorpdfstring{\rev{Small aligned faces: CPLFW and CFP}}{Small aligned faces: CPLFW and CFP}}
\label{app:smallface}
\rev{The in-the-wild set of App.~\ref{app:inthewild} is a deliberately \emph{large}-face
regime. At the opposite extreme are the small aligned crops of CPLFW and CFP, whose faces
span a median of $54$ (CPLFW) and $134$ (CFP) native pixels against $274$ on FFHQ --- five times
and twice less signal to reconstruct.\rev{} We compare against the \rev{five} competitors that ingest mixed native resolutions in one
pass (\rev{AEIC-ME,} OneDC, MS-ILLM, GLC, VTM; RDVQ and DiffC are excluded for the reason given in
App.~\ref{app:inthewild}), \rev{each decoded with the backbone it was trained on (SD-Turbo for
AEIC-ME),} scoring
identity on the dataset-provided five-point alignment for every codec alike, because the tight crops
make face detection unreliable. With our model as the BD-rate anchor on the held-out identity mean,
matching our identity costs OneDC $+8.5\%$ / $+8.7\%$, \rev{AEIC-ME $+47.3\%$ / $+40.3\%$,}
MS-ILLM $+60.2\%$ / $+80.7\%$, GLC $+67.0\%$
/ $+65.3\%$ and VTM $+188.0\%$ / $+185.3\%$ more bitrate on CPLFW ($n{=}3{,}000$) / CFP
($n{=}2{,}136$). The margin is honest about its size: against the strongest competitor, OneDC, it is
small and, over our five operating points ($\lambda_{\mathrm{rate}}$ $32$--$2$) against OneDC's six,
the two curves cross at the ends of the ladder (rate-matched differences range from
$-0.016$ to $+0.032$), consistent with the observation in App.~\ref{app:inthewild} that our
advantage is widest on large unaligned faces and narrows as the face shrinks. The identity loss itself still
pays off in this regime: measuring the $\lambda_{\mathrm{id}}{=}0$ arm at the same five operating
points, it needs $+12.9\%$ (CPLFW) and $+18.0\%$ (CFP) more bitrate to match our identity.}

% =========================================================================
\section{\texorpdfstring{\rev{Out-of-domain behaviour on natural images}}{Out-of-domain behaviour on natural images}}
\label{app:natural}
\rev{A codec finetuned on faces is not expected to be competitive on arbitrary photographs, but the
size of that gap --- and how much of it the identity objective is responsible for --- is worth
measuring. We encode Kodak24 with three arms at five rate points each under one identical flag set:
AEIC-ME~\citep{zhang2025ultra} as the natural-image reference, our model without the identity loss,
and our model with it (Table~\ref{tab:natural}). Each arm is decoded with the diffusion backbone it was trained on (SD-Turbo
for AEIC-ME, Stable-Diffusion-2.1 for ours); bitrates are payload bytes of the measured rANS
bitstream, averaged per image, and patch-FID uses $256\times256$ patches with an exact low-rank
trace. BD-rate follows the same PCHIP convention as the rest of the paper.}

\begin{table}[t]
\centering
\caption{\textbf{\rev{Kodak24, out of domain.}} \rev{Five rate points per arm. Lower is better for
every column except PSNR.}}
\label{tab:natural}
\small
\setlength{\tabcolsep}{6pt}
\begin{tabular}{@{}llccccc@{}}
\toprule
Codec & $\lambda_{\mathrm{rate}}$ & bpp & PSNR & LPIPS & DISTS & patch-FID \\
\midrule
AEIC-ME (natural) & $32$ & $0.00592$ & $20.01$ & $0.311$ & $0.140$ & $95.7$ \\
 & $16$ & $0.01042$ & $21.07$ & $0.244$ & $0.116$ & $73.5$ \\
 & $8$ & $0.01718$ & $22.04$ & $0.198$ & $0.101$ & $61.2$ \\
 & $4$ & $0.02635$ & $22.77$ & $0.164$ & $0.088$ & $51.6$ \\
 & $2$ & $0.03792$ & $23.30$ & $0.143$ & $0.082$ & $47.6$ \\
\midrule
Ours ($\lambda_{\mathrm{id}}{=}0$) & $32$ & $0.00520$ & $19.61$ & $0.354$ & $0.163$ & $105.9$ \\
 & $16$ & $0.00994$ & $20.76$ & $0.268$ & $0.131$ & $85.9$ \\
 & $8$ & $0.01721$ & $21.82$ & $0.208$ & $0.108$ & $65.8$ \\
 & $4$ & $0.02761$ & $22.59$ & $0.171$ & $0.093$ & $55.9$ \\
 & $2$ & $0.03994$ & $23.10$ & $0.148$ & $0.087$ & $51.5$ \\
\midrule
Ours ($\lambda_{\mathrm{id}}{=}0.05$) & $32$ & $0.00546$ & $19.64$ & $0.349$ & $0.164$ & $106.9$ \\
 & $16$ & $0.01028$ & $20.81$ & $0.266$ & $0.129$ & $83.7$ \\
 & $8$ & $0.01777$ & $21.87$ & $0.208$ & $0.106$ & $67.1$ \\
 & $4$ & $0.02817$ & $22.65$ & $0.172$ & $0.096$ & $56.4$ \\
 & $2$ & $0.04038$ & $23.12$ & $0.147$ & $0.086$ & $50.5$ \\
\bottomrule
\end{tabular}
\vspace{4pt}

\begin{tabular}{@{}lcccc@{}}
\toprule
BD-rate ($\%$, lower is better) & PSNR & LPIPS & DISTS & patch-FID \\
\midrule
Ours ($\lambda_{\mathrm{id}}{=}0.05$) vs.\ Ours ($\lambda_{\mathrm{id}}{=}0$) & $+0.3$ & $+1.9$ & $+2.5$ & $+2.4$ \\
Ours ($\lambda_{\mathrm{id}}{=}0$) vs.\ AEIC-ME & $+13.9$ & $+16.6$ & $+31.8$ & $+30.4$ \\
Ours ($\lambda_{\mathrm{id}}{=}0.05$) vs.\ AEIC-ME & $+14.0$ & $+18.8$ & $+34.8$ & $+33.5$ \\
\bottomrule
\end{tabular}
\end{table}

\rev{The decomposition is the informative part. Relative to the natural-image codec our model needs
$14$--$35\%$ more rate for the same quality, but almost all of that is the price of having learned a
face distribution: switching the identity loss on adds only $0.3$--$2.5\%$ on top of the
identity-free model. The identity objective is therefore not what makes the codec domain-specific.
This measurement is on Kodak24 only; we did not extend it to CLIC or DIV2K.}

% =========================================================================
\section{\texorpdfstring{\rev{Photographs with several faces}}{Photographs with several faces}}
\label{app:multiface}
\rev{The identity term is defined on one aligned crop, which raises the question of what it does to
the other faces in a group photograph. We take the images the single-face in-the-wild benchmark
\emph{excluded} for holding more than one detected face: $500$ Flickr-2W photographs with $2$--$5$
faces, long side capped at $1024$, both sides rounded to a multiple of $64$ so every codec sees the
same pixels. Crowd scenes ($>5$ faces) are left out because their faces are too small for a
recognition network to score meaningfully. Faces are detected once on the \emph{original} and every
reconstruction is cropped at those same landmarks, so no codec can gain or lose by moving a face;
$1{,}670$ faces are scored, split into the dominant one per image (the largest bounding box, the one
the identity term is defined on) and the $1{,}170$ that are never supervised. The set is not
curated for equal-sized faces: a non-dominant face covers a median $0.34$ of the dominant face's
area, and only $38\%$ reach half of it. Identity is ArcFace
cosine between original and reconstruction, per face; bitrates are payload bytes of the measured
rANS bitstream; BD-rate uses the paper-wide PCHIP convention with our model as the anchor.}

\begin{table}[t]
\centering
\caption{\textbf{\rev{Multi-face photographs}} \rev{($500$ images, $1{,}670$ faces, five rate points
per arm). BD-rate (\%) with our $\lambda_{\mathrm{id}}{=}0.05$ model as the anchor: positive $=$ the
arm needs that much more bitrate to reach our quality. The identity columns separate the supervised
face from the unsupervised ones.}}
\label{tab:multiface}
\small
\setlength{\tabcolsep}{6pt}
\begin{tabular}{@{}lrrrrr@{}}
\toprule
 & \multicolumn{3}{c}{Identity BD-rate} & \multicolumn{2}{c}{Quality BD-rate} \\
\cmidrule(lr){2-4}\cmidrule(lr){5-6}
Arm & all faces & dominant & others & PSNR & LPIPS \\
\midrule
Ours ($\lambda_{\mathrm{id}}{=}0$)  & $+20.5$ & $+26.5$ & $+16.9$ & $-0.8$ & $-2.1$ \\
AEIC-ME                             & $+32.4$ & $+43.4$ & $+26.0$ & $-2.0$ & $-0.5$ \\
\bottomrule
\end{tabular}
\end{table}

\rev{The gain does not stop at the supervised face: the $\lambda_{\mathrm{id}}{=}0$ model needs
$16.9\%$ more bitrate to match our identity on the faces the loss never saw, and AEIC-ME $26.0\%$.
The supervised face gains more ($+26.5\%$ / $+43.4\%$), as expected. Two caveats belong with this
result. The negative PSNR and LPIPS entries mean the other two arms reach those metrics with
slightly fewer bits than we do --- within $2\%$, the same small global cost the matched-bitrate
comparison shows on single faces (Table~\ref{tab:isobpp-global}) --- and the absolute identity of the
non-dominant faces is low for every codec ($0.16$--$0.52$ ArcFace across the ladder) --- unsurprising
given their size, since a face spanning few pixels leaves little identity to reconstruct. We also do not allocate bits per face:
the rate is spent by the entropy model as it sees fit, and a group photograph where one face matters
more than the others would need an allocation mechanism we have not built (Sec.~\ref{sec:limits}).}

% =========================================================================
\section{Demographic subgroup fairness}
\label{app:fairness}
Recognition networks carry known demographic biases, so we check whether the near-free identity gain
is \emph{uniform} across subgroups or concentrated in some of them. We stratify the full
$3{,}500$-image FFHQ test set by three attributes derived from the ground-truth image only (the label
is shared by every codec): \textbf{gender} and \textbf{age}, predicted by the InsightFace
buffalo\_l gender/age head, and \textbf{skin tone}, summarized by the Individual Typology Angle
(ITA)~\citep{chardon1991ita}, the model-free CIELab descriptor $\mathrm{ITA}=\arctan\!\big((L^{*}-50)/b^{*}\big)$
standard in skin-tone fairness audits. Skin pixels are isolated with a face-parsing mask and ITA is
taken from the median $L^{*}$, $b^{*}$ after removing specular, shadow, and low-chroma pixels; we
deliberately avoid a race/ethnicity classifier. ITA is a \emph{photometric} descriptor confounded by
illumination, so its bins index skin brightness in the capture, not ethnicity. For each image we
compute the identity gain $\Delta=\cos(\hat{\vx}_{\text{on}},\vx)-\cos(\hat{\vx}_{\text{off}},\vx)$
averaged over the five rate points, using \rev{the held-out MagFace and, as a secondary check, the training network
CurricularFace}, and report per-subgroup means with $95\%$ bootstrap confidence intervals.

\begin{table}[t]
\centering
\caption{\textbf{The near-free identity gain is uniform across demographic subgroups} (FFHQ,
held-out MagFace, mean over the five rates). $\Delta$ is the id-on minus id-off cosine; ``id-off''
and ``id-on'' are the absolute identities of the $\lambda_{\mathrm{id}}{=}0$ anchor and our model.
The gain varies by at most $0.005$ across subgroups within each attribute, and the between-subgroup
identity spread does not grow with the loss (it \emph{shrinks} for gender and age). CurricularFace
gives the same picture ($\Delta$ in $[0.098,0.105]$ across all subgroups).}
\label{tab:fairness}
\small
\begin{tabular}{llrrrr}
\toprule
Attribute & Subgroup & $n$ & $\Delta$ MagFace & id-off & id-on \\
\midrule
Gender & M & 1611 & $+0.089$ & $0.731$ & $0.820$ \\
       & F & 1889 & $+0.096$ & $0.719$ & $0.816$ \\
\midrule
Age & $<$30    &  991 & $+0.091$ & $0.734$ & $0.826$ \\
    & 30--45   & 1244 & $+0.094$ & $0.722$ & $0.816$ \\
    & $>$45    & 1265 & $+0.093$ & $0.720$ & $0.814$ \\
\midrule
Skin tone (ITA) & Light        & 1162 & $+0.095$ & $0.725$ & $0.820$ \\
                & Intermediate &  637 & $+0.093$ & $0.726$ & $0.819$ \\
                & Tan--Dark    & 1689 & $+0.091$ & $0.724$ & $0.815$ \\
\midrule
Overall & --- & 3500 & $+0.093$ & $0.725$ & $0.818$ \\
\bottomrule
\end{tabular}
\end{table}

\begin{figure}[t]
\centering
\includegraphics[width=\textwidth]{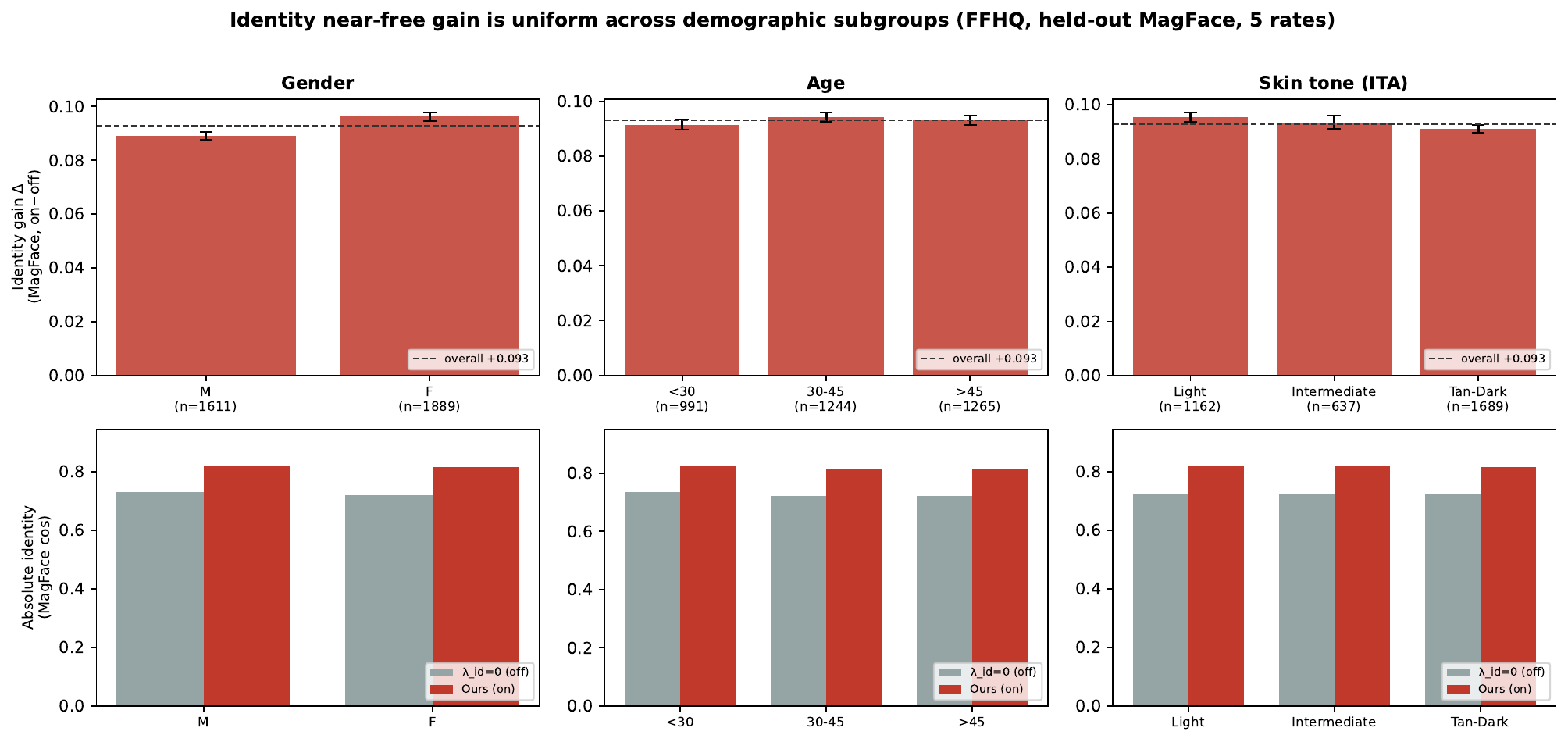}
\caption{\textbf{Per-subgroup identity gain and absolute identity} (held-out MagFace).
\emph{Top:} the gain $\Delta$ (on$-$off, averaged over five rates) with $95\%$ bootstrap CIs; every
subgroup sits at the overall $+0.093$ (dashed) within $0.005$. \emph{Bottom:} absolute identity of
the $\lambda_{\mathrm{id}}{=}0$ anchor (grey) and our model (red); the loss lifts every subgroup by
$\approx\!0.09$ and leaves no subgroup behind.}
\label{fig:fairness}
\end{figure}

Table~\ref{tab:fairness} and Fig.~\ref{fig:fairness} show the gain is essentially constant:
$\Delta$ lies in $[+0.089,+0.096]$ (MagFace) across all eight subgroups, within $0.005$ of the
overall $+0.093$, and every $95\%$ interval excludes zero by a wide margin. The loss also does not
amplify pre-existing disparities: the between-subgroup spread of absolute identity is small to begin
with ($\le 0.014$ cosine) and does not increase with the loss --- it \emph{shrinks} for gender
($0.012\!\to\!0.005$) and age ($0.014\!\to\!0.012$) and stays negligible for skin tone
($\le 0.005$ either way). We therefore find no evidence of bias amplification: the near-free identity
benefit is delivered uniformly across the gender, age, and skin-tone strata we can measure. The main
caveat is inherited from the evaluation networks and the ITA proxy, both of which are photometric and
demographically imperfect; a study with self-reported attributes and human raters is future work.

% =========================================================================
\section{Complexity: latency, model size, and identity efficiency}
\label{app:complexity}

\textbf{Protocol.} We report per-image wall-clock encode/decode latency at $256^2$, $512^2$, and
$1024^2$, plus parameter counts, on a single Quadro RTX~8000 (the App.~\ref{app:arch} hardware), fp32.
Neural codecs are timed
with \texttt{torch.cuda.synchronize()} around \texttt{compress}/\texttt{decompress}; the first four
images are discarded as warm-up and we average the next twenty. VTM (VVC intra, QP\,60) is timed on
CPU via the reference binary's reported total time. Latency is essentially rate-independent for the
neural codecs (fixed architecture); parameter count is the size metric (peak GPU memory is dominated
by the fp32 caching allocator and is not comparable across environments). The reference row is the
\emph{multi-step} diffusion codec DiffEIC, included only to contrast sampling cost; DiffC is a
\emph{multi-step} diffusion competitor and is timed on the same footing. Cross-environment
absolute milliseconds are indicative; the robust quantities are the ratios within one harness and the
number of U-Net forward passes.

\begin{table}[t]
\centering
\caption{\textbf{Inference complexity} (RTX~8000, per-image, warm-up$=4$, mean of $20$; latencies in
ms). Enc./Dec.\ $=$ encode/decode; diff.\ $=$ diffusion; the parenthesised count is the number
of U-Net forward passes per image (for DiffC, encode\,$+$\,decode). Our one-step decoder is a single
forward; the DiffC competitor and the DiffEIC
reference row are multi-step. Competitors: AEIC-ME, OneDC,
MS-ILLM, VTM, DiffC, DiT-IC. The identity loss is training-only,
so ``Ours ($\lambda_{\mathrm{id}}{=}0$)'' and IdentiCodec share parameters and latency exactly; the
multi-resolution model adds $5.2$M FiLM parameters ($0.47\%$) at a few-ms latency overhead. At
$1024^2$ our models and AEIC-ME run the single-forward (non-tiled) decoder.}
\label{tab:complexity}
\footnotesize
\setlength{\tabcolsep}{4pt}
\resizebox{\textwidth}{!}{%
\begin{tabular}{llc cc cc cc}
\toprule
& & & \multicolumn{2}{c}{$256^2$} & \multicolumn{2}{c}{$512^2$} & \multicolumn{2}{c}{$1024^2$} \\
\cmidrule(lr){4-5}\cmidrule(lr){6-7}\cmidrule(lr){8-9}
Codec & Type (U-Net fwd.) & Params & Enc. & Dec. & Enc. & Dec. & Enc. & Dec. \\
\midrule
\textbf{IdentiCodec (ours)}          & 1-step & ${\sim}1.10$B & 15.2 & 69.5 & 18.7 & 167.6 & 65.6 & 793 \\
Ours ($\lambda_{\mathrm{id}}{=}0$)   & 1-step & ${\sim}1.10$B & 15.2 & 69.5 & 18.7 & 167.6 & 65.6 & 793 \\
Ours (multi-res.)           & 1-step & ${\sim}1.10$B & 18.4 & 74.1 & 21.6 & 171.2 & 68.6 & 799 \\
AEIC-ME                              & 1-step & ${\sim}1.08$B & 16.5 & 70.0 & 19.7 & 168.0 & 65.3 & 793.8 \\
OneDC                                & 1-step & ${\sim}1.32$B & 81.9 & 250.0 & 182.5 & 520.3 & 672 & 1929 \\
DiT-IC                               & 1-step & ${\sim}1.07$B & 56.4 & 106.1 & 145.5 & 243.8 & 508 & 870 \\
MS-ILLM                              & N/A (GAN)               & $181.5$M & 29.2 & 35.7 & 53.3 & 78.9 & 154 & 242 \\
VTM                                  & N/A     & --- & ${\sim}601$ & ${\sim}46$ & ${\sim}1012$ & ${\sim}53$ & ${\sim}2190$ & ${\sim}75$ \\
DiffC                                & multi-step\ (24$+$27) & ${\sim}1.07$B & 704 & 707 & 1074 & 1037 & 5092 & 4965 \\
\midrule
DiffEIC \emph{(ref.)}                & multi-step\ (50)    & ${\sim}1.38$B & 81.0 & 3134 & 233.8 & 7146 & 607 & 28881 \\
\bottomrule
\end{tabular}%
}
\end{table}

\begin{figure}[t]
\centering
\includegraphics[width=\textwidth]{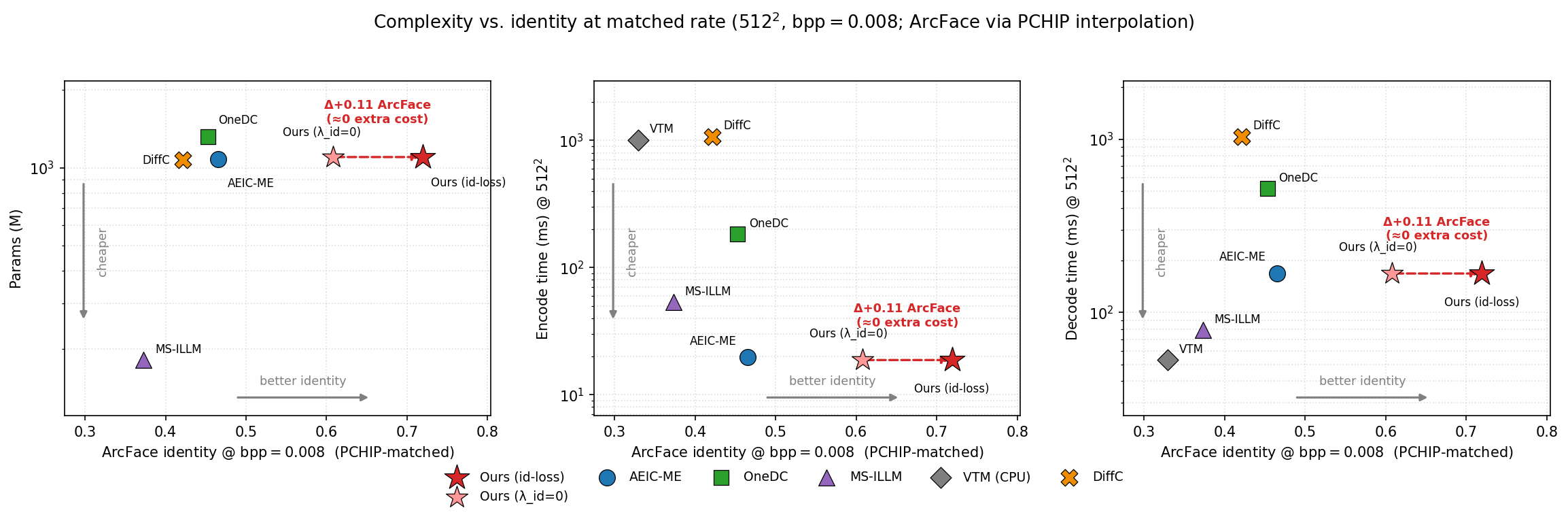}
\caption{\textbf{Complexity vs.\ identity at a matched rate ($512^2$).} For each codec we read
ArcFace off its rate--distortion curve at a common bitrate ($0.008$~bpp) by shape-preserving PCHIP
interpolation (exact bitrate matching is impossible across codecs), then plot it against parameters,
encode time, and decode time. Up-and-to-the-right is worse; the ideal codec is low (cheap) and right
(high identity). Our model attains the highest identity at low latency; the red arrow marks the
identity loss lifting ArcFace by $+0.11$ at \emph{identical} parameters and latency
($\lambda_{\mathrm{id}}{=}0\!\to\!0.05$).}
\label{fig:complexity}
\end{figure}

\textbf{Findings.} (i) \emph{One step beats multi-step.} As a single-forward decoder, IdentiCodec decodes
in $167.6$~ms, versus $7.1$~s for DiffEIC ($50$ forwards, ${\sim}43\times$) and ${\sim}1$~s for DiffC
($24{+}27$ forwards, ${\sim}6\times$); cost tracks the number of U-Net forwards, not model size. (ii) \emph{Best among
one-step diffusion codecs.} At matched rate (Fig.~\ref{fig:complexity}) our decode is $3.1\times$
faster than OneDC and our encode ${\sim}10\times$ faster, at markedly higher identity -- OneDC's
heavier cross-attention U-Net and full-size VAE cost more per forward. (iii) \emph{The identity loss
is free.} It is training-only, so IdentiCodec is the very same network as its identity-off anchor
(Ours, $\lambda_{\mathrm{id}}{=}0$) -- identical parameters and latency -- while gaining $+0.11$
ArcFace at a matched ultra-low bitrate. Finally, the resolution-agnostic model of Sec.~\ref{sec:ext} adds only the
per-block resolution-FiLM heads -- $5.2$M parameters ($0.47\%$ of the model) and a few milliseconds of
latency -- so one scale-invariant model replaces a per-resolution codec family at little cost.

\end{document}